\documentclass[aps,pre,reprint,superscriptaddress,nofootinbib,floatfix]{revtex4-2}

\usepackage{graphicx}  % For figures
\usepackage{dcolumn}   % Align table columns
\usepackage{bm}        % Bold math
\usepackage{amsmath}   % Math features
\usepackage{amssymb}   % Math symbols
\usepackage{hyperref}  % Hyperlinks
\hypersetup{
    colorlinks=true,
    linkcolor=blue,
    citecolor=blue,
    urlcolor=blue
}

\begin{document}

% =========================================
% Title & Authors
% =========================================
\title{Coupling-induced suppression of superdiffusion and timescale separation in the momentum-conserving compressible XY model}

\author{Zhiwen Chen}
\affiliation{Faculty of Science, Kunming University of Science and Technology, Kunming 650500, People’s Republic of China}

\author{Zhufei Xiao}
\affiliation{Yunnan Key Laboratory of Complex Systems and Brain-Inspired Intelligence, Kunming University of Science and Technology, Kunming 650500, People’s Republic of China}
\affiliation{Faculty of Science, Kunming University of Science and Technology, Kunming 650500, People’s Republic of China}

\author{Tao Huang}
\email{taohonker@gmail.com}
\affiliation{Yunnan Key Laboratory of Complex Systems and Brain-Inspired Intelligence, Kunming University of Science and Technology, Kunming 650500, People’s Republic of China}
\affiliation{Faculty of Science, Kunming University of Science and Technology, Kunming 650500, People’s Republic of China}

\author{Chunhua Zeng}
\email{zchh2009@126.com}
\affiliation{Yunnan Key Laboratory of Complex Systems and Brain-Inspired Intelligence, Kunming University of Science and Technology, Kunming 650500, People’s Republic of China}
\affiliation{Faculty of Science, Kunming University of Science and Technology, Kunming 650500, People’s Republic of China}

% =========================================
% Abstract
% =========================================
\begin{abstract}
Momentum conservation is widely regarded as a primary determinant of anomalous transport in low-dimensional lattices, though coupled-rotor models are a notable exception. We investigate energy diffusion in the compressible XY model, which under strict momentum conservation couples an inherently superdiffusive translational channel to a rotational one (diffusive at high temperature, near-ballistic in the low-temperature ordered phase) through a single bond-stiffness factor $f=1-J\cos(\Delta\theta)$. We show that this factor governs transport through two statistically distinct moments: its thermal mean $\langle f\rangle$ sets the sound velocity as a thermodynamic, mean-field quantity, reproduced by replacing the rotors with their static average and carrying no dynamical information about the coupling, while its fluctuation $\mathrm{Var}[f]$ is the genuine dynamical effect, a parametric modulation of the spring constant that scatters the carriers. Continuous scans in temperature and coupling strength show that this decomposition unifies the low- and high-temperature behavior. In the low-temperature ordered phase, weak but resonant stiffness fluctuations produce a finite-time, sign-robust suppression of the transport exponent below either decoupled component, together with a rise of the wavefront-decay exponent measured against stiffness-matched references, so that the carriers spread more slowly overall and lose coherence faster in both channels. In the high-temperature disordered phase, strong stiffness fluctuations drive the momentum wavefront-decay scaling to its diffusive limit well before the uncoupled reference reaches it, an effect we interpret as a stochastic viscosity, and a separation of timescales leaves the system in a weak-coupling, decoupled-evolution regime in which the translational and rotational transport exponents remain distinct within the accessible window. The coupling acts with a functional asymmetry: coherent translational modes entrain and de-trap the rotors, driving the spin packet toward clean Gaussian diffusion, while the disordered rotational background scatters the translational carriers. These results identify internal position-orientation coupling as a tunable phase-scattering mechanism for transport in momentum-conserving lattices.
\end{abstract}


\maketitle

% =========================================
% I. Introduction
% =========================================
\section{Introduction}
\label{sec:intro}

Low-dimensional lattice heat conduction is a central topic in non-equilibrium statistical physics. Since the discovery of anomalous heat conduction in the Fermi-Pasta-Ulam-Tsingou (FPUT) lattice~\cite{Lepri1997}, momentum conservation has been identified as a primary determinant leading to hydrodynamic long-time tails and anomalous transport~\cite{Lepri2003,Dhar2008,Liu2012}. This view is supported by theoretical studies~\cite{Prosen2000,Narayan2002} and experimental evidence in nanotubes and graphene~\cite{Chang2008,Lee2017,Xu2014}. Conversely, systems lacking momentum conservation, such as the $\phi^4$ lattice, typically exhibit normal Fourier heat conduction~\cite{Hu1998,Hu2000,Aoki2000}. However, studies on one-dimensional coupled rotor lattices have reported normal heat conduction in the high-temperature regime despite the conservation of momentum~\cite{Giardina2000,Gendelman2000}. This suggests that while momentum conservation is necessary, it is not sufficient for anomalous transport; the specific form of the interaction potential governs the resulting transport regime. Therefore, exploring models that incorporate complex transport mechanisms within a momentum-conserving framework is crucial for understanding the microscopic origins of anomalous versus normal transport.

We address this using the compressible XY model. Unlike pure FPUT or rotor models, this system couples two degrees of freedom with contrasting transport characteristics: translational motion (FPUT-like, favoring superdiffusion) and rotational motion (XY-like, tending toward normal transport at high temperature). This setup mimics the position-orientation coupling found in spin-lattice systems~\cite{Kittel1958,Pocs2020,Zhang2019,Wu2021} and magnetoelastic materials~\cite{Brinzari2013,Bossini2021}. Although the thermodynamic phase diagrams of this model have been mapped~\cite{Wan2023,Xiao2024}, the microscopic mechanism by which energy is exchanged between these dynamically distinct channels is not fully understood. Specifically, a fundamental question arises: How is the transport behavior of the translational mode modified when its inherently superdiffusive dynamics are continuously perturbed by a diffusive rotational background?

To characterize these transport properties, we employ the mean square displacement (MSD) of energy diffusion as the main observable. Established theories have demonstrated a correspondence between the asymptotic behavior of energy diffusion $\langle \Delta x^2(t) \rangle_E \sim t^\beta$ and the size dependence of thermal conductivity $\kappa(N) \sim N^\alpha$, given, for single-component momentum-conserving lattices, by the relation $\alpha = \beta - 1$~\cite{Denisov2003,Zhao2006,Liu2014}; how that relation is to be applied in the present two-channel system is set out in Appendix~\ref{app:scaling}. For momentum-conserving systems, energy diffusion serves as a classifier for hydrodynamic universality classes, revealing how energy redistribution among degrees of freedom modifies the relaxation dynamics of wave packets~\cite{Li2010,Li2015,Xu2017}.

In this paper, we numerically investigate energy diffusion in the compressible XY model and trace its transport behavior to a single bond-stiffness factor, $f=1-J\cos(\Delta\theta)$, that the spin configuration imposes on the lattice. Three results follow. (i)~The two statistical moments of $f$ carry different physics: its thermal mean $\langle f\rangle$ is a thermodynamic, mean-field quantity that fixes the sound velocity through $v_{\mathrm{CXY}}/v_{\mathrm{FPUT}}\simeq\sqrt{\langle f\rangle}$ --- this is the softening one would obtain by replacing the rotors with their static average, and it carries no dynamical information about the coupling --- whereas its fluctuation $\mathrm{Var}[f]$ is the genuine dynamical effect, a time-dependent parametric modulation of the spring constant that scatters the carriers. (ii)~In the low-temperature ordered phase ($T=0.025$) the fluctuations are weak but resonant, and the energy-diffusion exponent is suppressed below both decoupled limits, the wavefront-decay exponent moving the opposite way as an independent real-space signature of the same scattering. (iii)~In the high-temperature disordered phase ($T=0.5$) the fluctuations are strong, the rotational and translational carriers relax on widely separated timescales, and the two channels retain distinct transport exponents within the accessible window ($t\le t_c$); we call this the weak-coupling, decoupled-evolution regime in the operational sense defined in Sec.~\ref{subsec:scale_separation}, and make no claim about the asymptotic state. The coupling acts with a functional asymmetry: coherent translational modes entrain and de-trap the rotors, while the disordered rotors scatter the translational carriers. A continuous scan in temperature and coupling strength shows that these two regimes are endpoints of a single, mean-field-controlled crossover.

The remainder of this paper is organized as follows. Section~\ref{sec:model} introduces the Hamiltonian and the two simulation protocols. The transport analysis is presented in two parts: Section~\ref{sec:lowT} treats the low-temperature regime, and Section~\ref{sec:highT} the high-temperature regime. Section~\ref{sec:crossover} connects the two through continuous scans in $T$ and $J$. A summary is provided in Sec.~\ref{sec:conclusion}. Appendix~\ref{app:dispersion} derives the mean-field dispersion and the U-shaped energy profile, and Appendix~\ref{app:scaling} sets out how the scaling relation $\alpha=\beta-1$ is applied in the coupled system.

% =========================================
% II. Model and Method
% =========================================
\section{Model and Method}
\label{sec:model}

\subsection{The Compressible XY Model}
\label{subsec:model_def}

We consider a one-dimensional chain of $N$ coupled rotators described by the compressible XY model~\cite{Wan2023}. This model integrates translational ($x_i$) and rotational ($\theta_i$) degrees of freedom, allowing for the investigation of the interplay between lattice dynamics and spin dynamics. The Hamiltonian is given by:
\begin{equation}
  H = \sum_{i=1}^N \left( \frac{p_i^2}{2m} + \frac{L_i^2}{2I} \right) + \sum_{i=1}^{N} \Phi(x_{i+1}-x_i,\; \theta_{i+1}-\theta_i),
  \label{eq:hamiltonian}
\end{equation}
where $p_i=m\dot x_i$ and $L_i=I\dot\theta_i$ denote the linear and angular momenta of the $i$-th particle, respectively. $m$ and $I$ represent the mass and moment of inertia. We set dimensionless units such that $m=1$, $I=1$, and the Boltzmann constant $k_B=1$.

The nearest-neighbor interaction potential $\Phi$ is given by:
\begin{equation}
  \Phi(\Delta x,\Delta\theta) = \bigl[1-J\cos(\Delta\theta)\bigr]
  \left[\frac{(\Delta x)^2}{2}+\frac{(\Delta x)^4}{4}+V_0\right].
  \label{eq:potential}
\end{equation}
Here, $\Delta x = x_{i+1}-x_i$ is the bond stretch and $\Delta\theta=\theta_{i+1}-\theta_i$ is the relative angle. The parameter $V_0=0.5$ determines the baseline strength of the magnetic interaction when the lattice is at its equilibrium configuration ($\Delta x = 0$), ensuring a non-vanishing spin-lattice coupling even in the absence of lattice strain. The parameter $J$ controls the coupling strength between the rotational and translational sectors. Equation~(\ref{eq:potential}) describes a bidirectional modulation: the spin-configuration factor $f\equiv1-J\cos(\Delta\theta)$ dynamically modulates the effective lattice stiffness, while the lattice deformation modulates the effective exchange interaction between spins.

The spin-configuration factor sets the effective stiffness of the bond-stretch potential; its minimum over all relative angles is $1-J$, attained for aligned neighbors ($\Delta\theta=0$). The prefactor is therefore strictly positive, and the translational potential $(\Delta x)^2/2+(\Delta x)^4/4+V_0$ confining, for every spin configuration whenever $J<1$; for $J\ge1$ aligned bonds acquire a non-positive stiffness and the potential is unbounded below. We restrict attention to the open interval $0<J<1$, the upper bound being this stability requirement and the lower bound selecting a genuine spin-lattice coupling. The criterion is configuration-based, fixed by the worst case $\Delta\theta=0$, and therefore holds at all temperatures. A coupling-strength scan at $J=0.05$, $0.30$, $0.50$, $0.70$ and $0.95$ is consistent with bounded, normalized transport across the interval, and the stability argument is given in full in the Supplemental Material, Sec.~S1. We fix $J=0.5$.

\begin{figure*}[t]
    \centering
    \includegraphics[width=0.9\textwidth]{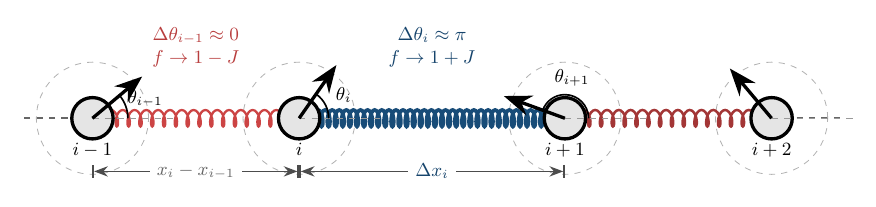}
    \caption{\label{fig:schematic}
    (Color online) Schematic of the one-dimensional compressible XY chain. Point masses carry local planar rotors with orientations $\theta_i$, interacting through both the bond stretch $\Delta x_i = x_{i+1}-x_i$ and the relative angle $\Delta\theta_i=\theta_{i+1}-\theta_i$. The color and thickness of each spring encode the instantaneous effective stiffness $f=1-J\cos\Delta\theta$: a structurally aligned bond ($\Delta\theta\to0$) gives a softened spring $f\to1-J$, whereas an anti-aligned bond ($\Delta\theta\to\pi$) gives a stiffened spring $f\to1+J$. This makes the two-way modulation of Eq.~(\ref{eq:potential}) explicit.}
\end{figure*}

A schematic of the model is shown in Fig.~\ref{fig:schematic}. The equations of motion for particle $i$ in the bulk follow from Eqs.~(\ref{eq:hamiltonian})--(\ref{eq:potential}):
\begin{subequations}
\begin{align}
  m\ddot x_i &= -\frac{\partial\Phi(\Delta x_i,\Delta\theta_i)}{\partial x_i}
              -\frac{\partial\Phi(\Delta x_{i-1},\Delta\theta_{i-1})}{\partial x_i}, \\
  I\ddot\theta_i &= -\frac{\partial\Phi(\Delta x_i,\Delta\theta_i)}{\partial\theta_i}
                  -\frac{\partial\Phi(\Delta x_{i-1},\Delta\theta_{i-1})}{\partial\theta_i}.
\end{align}
\label{eq:eom}
\end{subequations}
This mutual modulation drives the coupled transport dynamics discussed in the following sections; the explicit discrete-divergence form of Eq.~(\ref{eq:eom}) is given in Appendix~\ref{app:dispersion}.

\subsection{Simulation Details and Observables}
\label{subsec:method}

Molecular dynamics (MD) simulations are performed in a one-dimensional lattice. The equations of motion are integrated using the symplectic velocity Verlet algorithm~\cite{Swope1982} with a time step $\Delta t = 0.005$, ensuring energy conservation in the microcanonical (NVE) ensemble.

We employ two complementary simulation protocols. (i)~Equilibrium simulations with periodic boundary conditions in the microcanonical (NVE) ensemble underlie all correlation-based analyses reported below: the spatiotemporal diffusion of conserved quantities and the associated mean-squared displacements (Figs.~\ref{fig:energy_diff}, \ref{fig:energy_diff_0.5}, \ref{fig:diffusion_stats}), the velocity power spectra (Figs.~\ref{fig:low_T_spectra}, \ref{fig:spectra_0.5}), and the Green-Kubo heat-current autocorrelations (Fig.~\ref{fig:autocorrelation_0.5}). (ii)~Nonequilibrium molecular dynamics (NEMD) with fixed, non-periodic boundaries, used exclusively for the steady-state temperature profiles and size-dependent conductivity of Fig.~\ref{fig:thermal_conductivity}, is described in Sec.~\ref{sec:nemd}. The three correlation-based data sets of Figs.~\ref{fig:energy_diff}, \ref{fig:energy_diff_0.5} and~\ref{fig:diffusion_stats} share one ensemble protocol at both temperatures: $350$ independent trajectories per model, each thermalized for $1.0\times10^{7}$ steps, after which the correlations are accumulated over $1.2\times10^{7}$ sampling events taken every $120$ steps. Uncertainties quoted below as obtained from the trajectory ensemble are $95\%$ intervals from leave-one-trajectory-out resampling over that ensemble. The remaining data sets have their own sampling: the velocity spectra of Figs.~\ref{fig:low_T_spectra} and~\ref{fig:spectra_0.5} are averaged over $600$ independent trajectories and the Green-Kubo correlations of Fig.~\ref{fig:autocorrelation_0.5} over $250$, as stated in the corresponding subsubsections below, while the NEMD data of Fig.~\ref{fig:thermal_conductivity} are single steady-state trajectories and are not ensemble-averaged. To characterize the transport properties and dynamic coupling, we employ three approaches: equilibrium spatiotemporal diffusion analysis, frequency-domain spectral analysis, and Green-Kubo heat current calculations.

\subsubsection{Spatiotemporal Diffusion of Conserved Quantities}

We investigate the transport properties by analyzing the spreading of equilibrium fluctuations for the system's conserved quantities: total energy ($E$), translational momentum ($p$), and angular momentum ($L$). Following the equilibrium diffusion method~\cite{Zhao2006, Li2019}, we calculate the normalized spatiotemporal correlation function $C_A(i,t)$ for a conserved quantity $A$:
\begin{equation}
   C_A(i,t) = \frac{\langle \Delta A_i(t) \Delta A_0(0) \rangle}{\langle \Delta A_0(0) \Delta A_0(0) \rangle} + \frac{1}{N-1},
   \label{eq:CE}
\end{equation}
where $\Delta A_i(t) = A_i(t) - \langle A \rangle$ represents the local fluctuation of quantity $A$ at site $i$ and time $t$.

For the conserved momentum, the additive constant in Eq.~(\ref{eq:CE}) is induced by the zero-total-momentum constraint rather than being optional. With $\sum_i p_i = 0$ enforced exactly, squaring the constraint and using translational invariance (all sites equivalent) gives, for the fluctuations $\Delta p_i$,
\begin{equation}
   0 = \Big\langle \Big( \sum_i \Delta p_i \Big)\Delta p_0 \Big\rangle = \langle \Delta p_0^2 \rangle + (N-1)\langle \Delta p_i \Delta p_0 \rangle_{i\neq 0},
   \label{eq:Cp_constraint}
\end{equation}
so the normalized momentum correlator tends to $-1/(N-1)$ at large separation, a uniform neutralizing background imposed by the constraint, rather than to zero. Adding the constant $+1/(N-1)$ in Eq.~(\ref{eq:CE}) then (i)~makes the correlator decay to zero at the boundary of the periodic cell, (ii)~restores the conserved sum rule $\sum_i C_P(i,t)=N/(N-1)\simeq 1$, and (iii)~removes a spurious $-\frac{1}{N-1}\sum_i i^2 \sim -\mathcal{O}(N^2)$ contribution that would otherwise corrupt the momentum MSD and its extracted exponent. The constant is a pure finite-size counterterm that vanishes as $N\to\infty$, consistent with Ref.~\cite{Li2019}.

The counterterm is not peculiar to the linear momentum. It requires only $\sum_i\Delta A_i\equiv0$, which holds whenever the total of $A$ is fixed in the ensemble, irrespective of the value at which it is fixed; in the NVE ensemble it therefore applies to $E$, $P$ and $L$ alike, the angular momentum being conserved under periodic boundaries exactly as the linear momentum is, and for the local energy it holds snapshot by snapshot, the subtracted baseline being the instantaneous spatial average. Its magnitude is not optional: at $N=12001$ the contribution that would otherwise be omitted from the second moment is $\frac{1}{N-1}\sum_i i^2\approx1.20\times10^{7}$, comparable to the MSD itself at $t=4000$.

The spatial spreading of the correlation $C_A(i,t)$ is characterized by the mean square displacement (MSD):
\begin{equation}
   \langle \Delta x^2(t) \rangle_A = \sum_{i} i^2 C_A(i,t),
   \label{eq:MSD}
\end{equation}
where $i$ denotes the lattice site index relative to the correlation center. The asymptotic growth of the MSD follows a power law $\langle \Delta x^2(t) \rangle_A \sim t^{\beta}$, where $\beta=1$ indicates normal diffusion and $1 < \beta < 2$ signifies superdiffusion~\cite{Liu2014}. Throughout this work the conserved quantity is carried as a subscript and the model as a superscript: $\beta_E$, $\beta_P$ and $\beta_S$ are the MSD exponents of the energy, momentum and spin channels, so that $\beta_E^{\text{CXY}}$ is the energy-diffusion exponent of the coupled model and $\beta_S^{\text{XY}}$ the spin MSD exponent of the pure rotor chain. These are distinct observables and are never interchanged. The same convention is used for the peak-decay exponents $\gamma$.

To mitigate finite-size effects, the maximum correlation time $t_{\text{max}}$ is limited by the condition $v_{\text{max}} t_{\text{max}} < N/2$, where $v_{\text{max}}$ is the sound velocity of the fastest propagating mode. This criterion ensures that the observed diffusion dynamics are intrinsic to the bulk transport and free from boundary reflection artifacts. We extract exponents over a signal-to-noise-gated, high-confidence fitting window and report all values as $95\%$ confidence intervals. The gate uses $\mathrm{SNR}(t)\equiv\mathrm{MSD}(t)/\mathrm{SEM}(t)$, with $\mathrm{SEM}$ the standard error over the trajectory ensemble: at $T=0.025$ the three models share a window with $\mathrm{SNR}\gtrsim50$, whereas at $T=0.5$ the superdiffusive and the diffusive channels are anti-aligned in SNR, no common window at that level exists, and the upper limit is fixed instead by the onset of a noise-driven artifact in the CXY local slope (Supplemental Material, Sec.~S2). 
Because the window obeys $v_{\text{max}}t_{\text{max}}<N/2$, no boundary recurrence occurs within it, so the residual systematic uncertainty is finite-time rather than finite-size. For a ballistically spreading packet the box size and the accessible window are moreover locked together by that same inequality, so that two box sizes can be compared only over the shorter window that both of them admit (Supplemental Material, Sec.~S2), not over the primary window. What can be varied at fixed, sufficiently large $N$ is the window itself, and the ordering of exponents reported below is preserved for every fitting window and for both ordinary and weighted least-squares (OLS/WLS) estimators examined (see the Supplemental Material, Sec.~S2). All exponents are accordingly reported as finite-time effective values.

\textit{Ensemble and initial conditions.}---Each trajectory is an independent NVE run whose Mersenne-Twister generator is seeded in full from the platform entropy source, so that no two trajectories share any part of their random stream. A run is initialized by drawing displacements and angles as independent uniform deviates in $[-10^{-6},10^{-6}]$, drawing $p_i$ and $L_i$ from a Gaussian whose width is fixed by the residual kinetic energy, subtracting the mean of each momentum field so that $\sum_i p_i=\sum_i L_i=0$ holds exactly, and rescaling both fields so that the total energy equals $eN$. All trajectories therefore start on the same microcanonical energy shell and differ only in their random momentum configuration; each is then evolved for $1.0\times10^{7}$ Verlet steps before any correlation is accumulated.

\textit{Two distinct uncertainties.}---The error bar on a data point is the $95\%$ confidence interval over the trajectory ensemble, obtained by leave-one-trajectory-out resampling. The trajectory is the independent unit: within one run the correlations are sampled from time origins spaced $120$ steps apart while the correlation itself extends to $t\simeq3\times10^{3}$, so successive origins are strongly dependent and an interval computed from the number of sampled origins would be badly optimistic. The uncertainty on a \emph{fitted exponent} is a property of the regression instead, and is quoted from three estimators: the regression standard error, a Newey--West HAC standard error, and a block bootstrap in $\log t$; every significance statement about a diffusion or peak-decay exponent obtained from a correlation fit uses the widest of the three (Supplemental Material, Secs.~S2 and~S3). The Green-Kubo tail exponent $\delta_J$ and the NEMD slopes $\alpha_T,\alpha_R$ come from different data sets and carry regression standard errors only, as stated where they appear. Significance is quoted throughout as the ratio of a central value to the standard error implied by the corresponding $95\%$ interval, that is, to its half-width divided by $1.96$.

\textit{System sizes.}---Because the criterion $v_{\max}t_{\max}<N/2$ is set by the fastest propagating mode, the box size is fixed per observable and per model rather than globally. At $T=0.5$ the FPUT-$\beta$ and CXY chains carry ballistic sound fronts and are simulated at $N=8001$, so that no front re-enters the periodic cell before $t\simeq3050$; the pure XY chain supports no propagating front, its diffusive packet occupying only $|i|\lesssim350$ at the longest time reached ($t=14900$), well inside $N/2=750$, so $N=1501$ is already free of boundary contamination and is retained throughout. The energy-diffusion analysis at $T=0.025$ uses a common $N=12001$ for all three models, all of which propagate near-ballistic fronts. Observables that involve no spreading packet, or only short-time snapshots, are run in smaller cells at fixed statistical cost: the Green-Kubo heat-current correlations use a unified $N=10^{4}$ (Sec.~II\,B\,3), the velocity spectra $N=1501$ (Sec.~II\,B\,2), and the continuous $T$- and $J$-scans of Sec.~\ref{sec:crossover} use $N=801$ (wavefront velocities) and $N=1000$ (bond-resolved mechanism observables), sampled over the central half of the chain. In every case the relevant front or packet stays well inside $N/2$ over the whole fitting window.

\subsubsection{Spectral Analysis of Velocity Correlations}

To investigate the microscopic dynamics and inter-sector mode coupling, we analyze the Power Spectral Density (PSD) matrix of particle velocities. Time series of the translational velocity $v_T(t) \equiv \dot{x}(t)$ and rotational velocity $v_R(t) \equiv \dot{\theta}(t)$ are recorded for the central particle ($i=750$) in a chain of $N=1501$ sites to avoid boundary artifacts. The PSD matrix $P_{\alpha\gamma}(\omega)$ is calculated as the Fourier transform of the velocity correlation functions $S_{\alpha\gamma}(\tau) = \langle v_\alpha(t+\tau) v_\gamma(t) \rangle$, where $\alpha, \gamma \in \{T, R\}$. The diagonal elements, $P_{TT}(\omega)$ and $P_{RR}(\omega)$, represent the spectral densities for the translational and rotational degrees of freedom, respectively~\cite{Li2010}.

The cross-power spectrum $P_{TR}(\omega)$ characterizes mode coupling~\cite{Novotny2010}. Unlike the real-valued auto-spectra, $P_{TR}(\omega)$ is complex-valued. The modulus $|P_{TR}(\omega)|$ quantifies the coupling intensity, while the imaginary component $\operatorname{Im}[P_{TR}(\omega)]$ reports the relative phase. Data are averaged over 600 independent trajectories to ensure convergence, and per-branch equipartition $\int P_{TT}\,d\omega = \int P_{RR}\,d\omega = T$ is verified as an internal check. The sampling interval $\Delta t_s = 0.25$ yields a Nyquist frequency sufficient to prevent aliasing.

\subsubsection{Heat Current Correlations and Thermal Conductivity}

To investigate the heat conduction mechanism and the energy exchange between degrees of freedom, we utilize the Green-Kubo formalism. We estimate the size-dependent thermal conductivity $\kappa(N)$ via the truncated Green-Kubo integral~\cite{Wang2015,Sun2024}:
\begin{equation}
   \kappa(N) = \frac{1}{k_B T^2 N} \int_0^{t_c} \langle J(t+\tau)J(t) \rangle d\tau,
\end{equation}
where the cutoff time is set to $t_c \approx N/(2v_{\text{max}})$. Although the theoretical recurrence time is $N/v_{\text{max}}$, this stricter constraint is adopted to eliminate finite-size effects arising from periodic boundary conditions, capturing the finite-size scaling of thermal conductivity in low-dimensional lattices~\cite{Wang2015}.

For the compressible XY model with nearest-neighbor interactions, the total heat current $J(t)$ is obtained from the energy continuity equation~\cite{Lepri2003, Wan2023}. It decomposes into translational ($J_T$) and rotational ($J_R$) components:
\begin{equation}
   J(t) = \sum_{i=1}^N \left[ -\dot{x}_i \frac{\partial \Phi_{i,i-1}}{\partial x_i} - \dot{\theta}_i \frac{\partial \Phi_{i,i-1}}{\partial \theta_i} \right] \equiv J_T(t) + J_R(t).
   \label{eq:heat_current_def}
\end{equation}
Physically, $J_T$ represents the energy flux driven by lattice vibrations (modulated by spin orientation), while $J_R$ represents the flux driven by rotational dynamics (modulated by lattice stretching). We further decompose the total heat current autocorrelation function (HCACF) to isolate self-transport from cross-mode coupling:
\begin{equation}
   C_{\text{tot}}(\tau) = C_{TT}(\tau) + C_{RR}(\tau) + C_{TR}(\tau) + C_{RT}(\tau),
   \label{eq:HCACF_decomp}
\end{equation}
where $C_{\alpha\gamma}(\tau) = \langle J_\alpha(t+\tau)J_\gamma(t) \rangle$. In the stationary equilibrium state the two cross terms coincide, $C_{TR}(\tau)=C_{RT}(\tau)\equiv C_{\text{cross}}(\tau)$, and it is this common cross-correlation that is reported below and in Fig.~\ref{fig:autocorrelation_0.5}(b). Non-zero cross-correlation indicates energy exchange driven by position-orientation coupling.

Equilibrium HCACF simulations employ a unified system size of $N=10^{4}$. Finite-size scaling analysis confirms convergence between $N=4096$ and $N=10^{4}$, so that finite-size correlation loss is effectively minimized~\cite{Wang2015}. The results are averaged over 250 independent realizations, and a causality constraint restricts the integration to $t < t_c$, before the fastest sound modes traverse half the system length.

\subsubsection{Nonequilibrium Molecular Dynamics Protocol}\label{sec:nemd}

For the direct conductivity measurements of Fig.~\ref{fig:thermal_conductivity} the periodic boundary conditions are replaced by fixed ones: the chain is terminated at either end by one additional particle pinned at zero displacement, which acts as a rigid wall and at the same time removes any center-of-mass drift. The two outermost mobile particles are coupled to Langevin thermostats at temperatures $T_{L,R}=0.5\pm0.05$ (thermostat coupling constant $\lambda=1.0$). After discarding an initial transient of $1.75\times10^{8}$ (i.e.\ $3.5\times10^{10}$ steps at $\Delta t=0.005$) to establish a nonequilibrium steady state, the local temperature profile $T(i)$ and the stationary heat flux $J$ are accumulated over a further $1.25\times10^{8}$. The thermal conductivity $\kappa=J/\langle\nabla T\rangle$ is extracted from the linear-response (bulk) region of $T(i)$ for system sizes up to $N\le 10600$. This direct NEMD estimate is complementary to, and consistent with, the equilibrium Green-Kubo analysis. Unlike the equilibrium measurements, these runs are not ensemble-averaged: each system size is represented by a single steady-state trajectory, and every quantity entering Fig.~\ref{fig:thermal_conductivity} is a time average over the accumulation window. The uncertainties quoted for $\alpha_T$ and $\alpha_R$ are therefore not trajectory-ensemble intervals but the standard errors of the least-squares slope in the linear regression of $\log\kappa$ on $\log N$ over the simulated sizes.

% =========================================
% III. Results A: Low-Temperature Regime
% =========================================
\section{Results: Low-Temperature Regime ($T=0.025$)}
\label{sec:lowT}

\subsection{Suppressed Superdiffusion and Mean-Field Velocities}

\begin{figure*}[t]
    \centering
    \includegraphics[width=\textwidth]{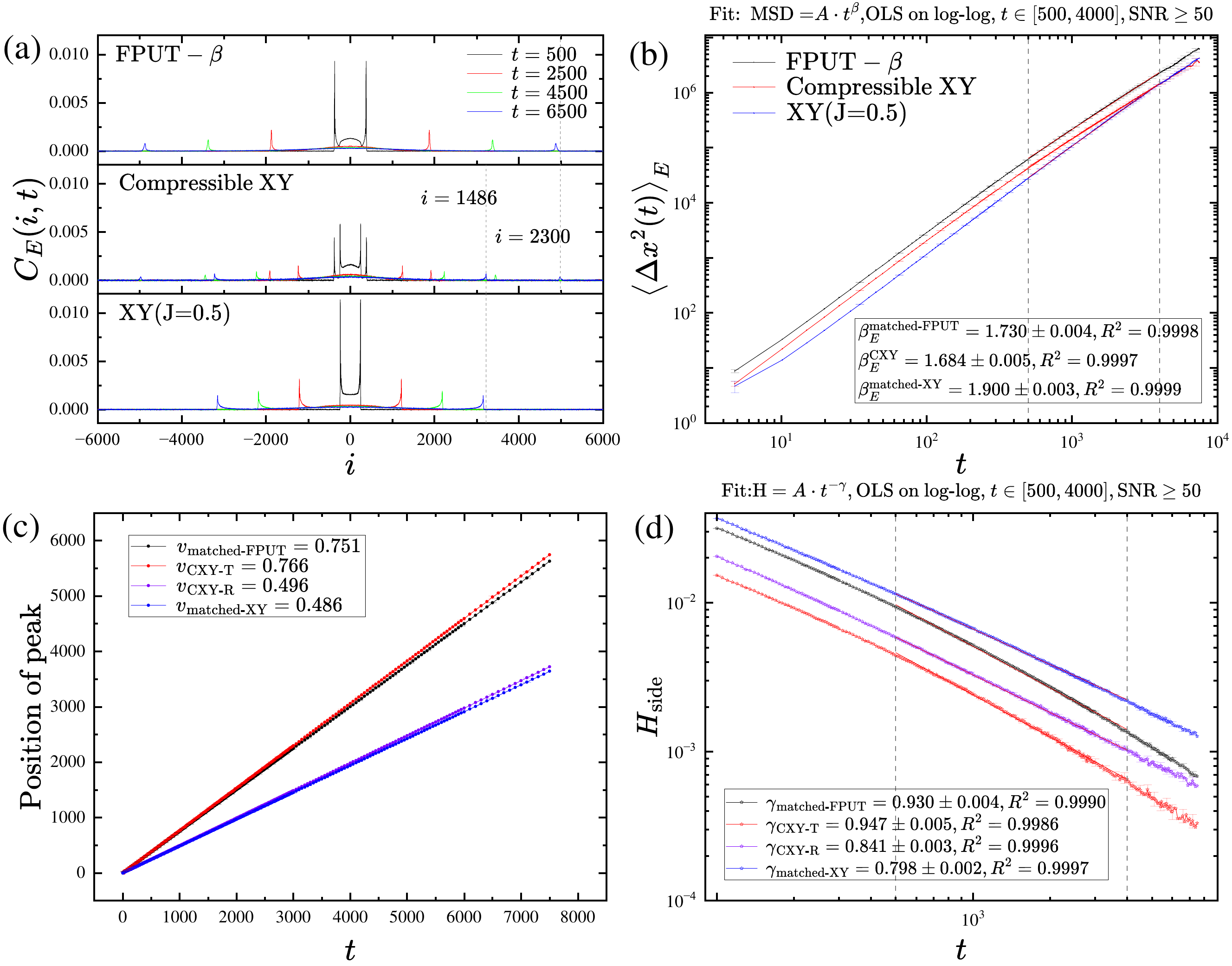}
    \caption{\label{fig:energy_diff}
    (Color online) Energy diffusion at low temperature $T=0.025$ ($N=12001$).
    (a) Spatiotemporal energy correlation profiles $C_E(i,t)$ for the compressible XY (CXY) model and its stiffness-matched references.
    (b) Mean square displacement (MSD) $\langle \Delta x^2(t) \rangle_E$ vs.\ time. Solid lines indicate power-law fits $\sim t^\beta$ over $t\in[500,4000]$.
    (c) Wavefront peak position vs.\ time. Solid lines are linear fits used to extract the sound velocities.
    (d) Wavefront peak-height decay $H_{\text{side}}(t)$ vs.\ time. Solid lines are power-law fits $\sim t^{-\gamma}$. At this temperature the channel gaps are defined as \emph{coupled minus parent}, $\Delta\gamma_{T}\equiv\gamma_{\text{CXY-T}}-\gamma_{\text{matched-FPUT}}$ and $\Delta\gamma_{R}\equiv\gamma_{\text{CXY-R}}-\gamma_{\text{matched-XY}}$; this is the opposite convention to Fig.~\ref{fig:diffusion_stats}(c,d), for the reason given at the end of Sec.~\ref{sec:highT}\,B\,1.
    In panels (b)--(d), error bars represent $95\%$ confidence intervals obtained from the trajectory ensemble, drawn at every fifth point for legibility. Detailed fit parameters and scaling exponents are discussed in the text.}
\end{figure*}

To probe the microscopic mechanism of heat transport in the low-temperature regime, we analyze the spatiotemporal energy correlation function $C_E(i,t)$ and the MSD at $T=0.025$. In this limit the decoupled parent models reside in a quasi-integrable regime characterized by extremely weak anharmonic scattering and near-ballistic transport, so the energy profiles in Fig.~\ref{fig:energy_diff}(a) display distinct, outward-propagating wavefronts rather than the Gaussian profiles typical of high-temperature hydrodynamics~\cite{Mendl2013}. The oscillatory, nested double-U morphology of these profiles (the U-shaped envelope, the four wavefront positions and the interference fringes beneath them) is the harmonic quasi-particle-velocity form obtained in Ref.~\cite{Xiong2017}; it is evaluated with the mean-field speeds of the present model in Appendix~\ref{app:dispersion}.

To place the velocity comparison on a common harmonic footing, we compare each CXY sector against a stiffness-matched reference whose harmonic stiffness equals that of the corresponding CXY sector (matched-FPUT, $\Phi=(1-J)U$, translational stiffness $1-J$; matched-XY, $\Phi=V_0[1-J\cos\Delta\theta]$, rotational stiffness $V_0 J$), realized as the frozen-degree-of-freedom controls. As quantified in Fig.~\ref{fig:energy_diff}(c), the translational front of the coupled system propagates at $v_{\text{CXY-T}}=0.7661\pm0.0001$, matching matched-FPUT ($0.7507\pm0.0001$) to $2.0\%$, while the rotational front at $v_{\text{CXY-R}}=0.4962\pm0.0001$ matches matched-XY ($0.4855\pm0.0001$) to $2.2\%$ ($95\%$ CIs from linear fits of the peak position over the same window, $R^2\ge0.999999$). Each CXY sector therefore reproduces the front speed of its frozen-degree-of-freedom parent to about $2\%$, and that residual is itself mean-field: with $\langle\cos\Delta\theta\rangle=0.95$ the coupled translational stiffness is $\langle f\rangle=0.525$ against the bare $1-J=0.5$ of the reference, so the mean-field prescription predicts a front-speed ratio $\sqrt{\langle f\rangle/(1-J)}=1.025$ against the measured $1.0205$, while in the rotational sector the effective exchange $J\langle U\rangle$ against $V_0J$ predicts $\sqrt{\langle U\rangle/V_0}=1.024$ against the measured $1.0220$. Predicted and measured ratios thus agree to a few parts in $10^{3}$, so the velocity is fixed by the mean-field stiffness at that level, the small remainder having the sign and size of the differential quartic hardening quantified along the $T$-scan [Fig.~\ref{fig:crossover_vel}(b)]; the coupling adds no renormalization of the acoustic branches beyond $\langle f\rangle$, and the mean-field and bare prescriptions, numerically close here, separate at high temperature (Secs.~\ref{sec:highT} and~\ref{sec:crossover}). Both translational channels lie a few percent above the harmonic value $\sqrt{1-J}\approx0.707$ because of the finite-amplitude (quartic) hardening of the potential, an effect of the translational sector alone that is present in the matched reference as well.

Figure~\ref{fig:energy_diff}(b) presents the MSD scaling. Over the high-confidence window $t\in[500,4000]$, defined by a signal-to-noise gate and verified by local-slope, fit-window and estimator diagnostics, we obtain $\beta_E^{\text{matched-FPUT}}=1.730\pm0.004$, $\beta_E^{\text{CXY}}=1.684\pm0.005$ and $\beta_E^{\text{matched-XY}}=1.900\pm0.003$, the superscripts naming the stiffness-matched references just defined. The coupled system is closer to normal diffusion than either constituent, $\beta_E^{\text{CXY}}<\beta_E^{\text{matched-FPUT}}<\beta_E^{\text{matched-XY}}$, with a suppression gap $\Delta\beta=\beta_E^{\text{matched-FPUT}}-\beta_E^{\text{CXY}}=+0.046\pm0.006$. The individual exponents still drift slowly with the fitting window, as expected for one-dimensional anomalous transport; we therefore report them as finite-time effective values and rest no claim on any single fitted exponent. The robust result is the ordering itself, which holds in every window--estimator combination reported in the Supplemental Material (Table~S1) and at every fit-start of the continuous scan of Fig.~S5. Because the output grid resolves the residual structure without adding independent trajectories, the regression CIs quoted here are optimistic; under autocorrelation-consistent intervals (a Newey--West HAC standard error and a block bootstrap, applied to every exponent of this work) the interval on the gap widens to $\pm0.016$ (HAC) and $\pm0.021$ (bootstrap) while its central value $+0.046$ is unchanged, so the gap remains positive at $4\sigma$ (Supplemental Material, Sec.~S2).

The position of $\beta_E^{\text{CXY}}$ within this hierarchy is the informative part. Because the total-energy correlation is a weighted superposition of the two channels, a coupling that merely juxtaposed the two decoupled dynamics would place $\beta_E^{\text{CXY}}$ between the two parent values; the measured exponent instead lies below both. The coupling therefore supplies a scattering channel that is absent from either decoupled limit.

The wavefront peak-height decay supplies a second, independent dynamical observable over the same window. Here and throughout Sec.~\ref{sec:lowT} the decay exponent is measured on the wavefront of the \emph{energy} correlation, $H_{\text{side}}(t)\sim t^{-\gamma}$, and is not to be confused with the momentum and spin peak-decay exponents $\gamma_P$, $\gamma_S$ of Sec.~\ref{sec:highT}. Fitting the four channels, all recorded on one common dense time grid [Fig.~\ref{fig:energy_diff}(d)], gives $\gamma_{\text{CXY-T}}=0.947\pm0.005$ against $\gamma_{\text{matched-FPUT}}=0.930\pm0.004$ and $\gamma_{\text{CXY-R}}=0.841\pm0.003$ against $\gamma_{\text{matched-XY}}=0.798\pm0.002$ ($95\%$ regression CIs, $R^2\ge0.9986$): the decay exponent rises in both channels while the total-energy spreading exponent falls. We interpret this as the real-space signature of an additional, coupling-induced scattering channel; what is measured is the pair of exponent gaps below, and the attribution of that channel to the stiffness fluctuation $\mathrm{Var}[f]$ is developed separately in Sec.~\ref{subsec:spectrum}. Writing the two gaps explicitly as coupled minus parent,
\[
\begin{aligned}
  \Delta\gamma_T &\equiv \gamma_{\text{CXY-T}}-\gamma_{\text{matched-FPUT}} = +0.017,\\
  \Delta\gamma_R &\equiv \gamma_{\text{CXY-R}}-\gamma_{\text{matched-XY}} = +0.044,
\end{aligned}
\]
the effect is asymmetric and the two gaps are not equally significant. Under the same autocorrelation-consistent intervals $\Delta\gamma_R$ is significant at $\gtrsim8\sigma$ while $\Delta\gamma_T$ reaches only $1$--$2\sigma$. Both gaps are nevertheless positive in all twelve window--estimator combinations tested, and $\Delta\gamma_R$ at every one of the eighty fit-start$\,\times\,t_{\max}\,\times\,$estimator combinations of the scan; we therefore rest the conclusion on the rotational-channel gap together with the sign consistency across both channels (Supplemental Material, Sec.~S3). At high temperature the same observable is defined with the opposite sign convention, for the reason set out in Sec.~\ref{sec:highT}.

\subsection{Spectral Signatures and the Stiffness-Fluctuation Mechanism}
\label{subsec:spectrum}

\begin{figure}[t]
    \centering
    \includegraphics[width=1.0\columnwidth]{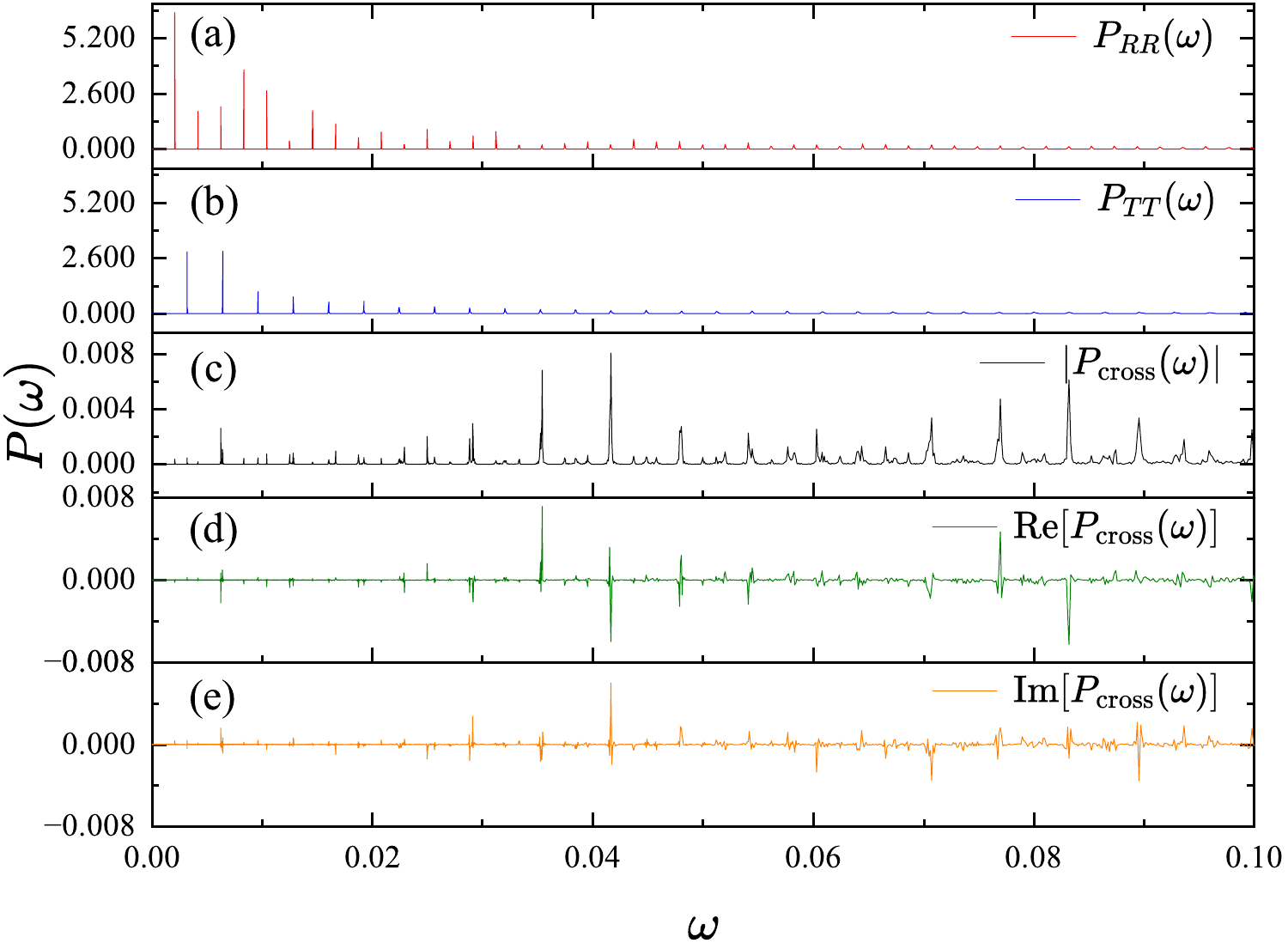}
    \caption{\label{fig:low_T_spectra}
    (Color online) Spectral signatures of resonant mode overlap at $T=0.025$ ($N=1501$).
    (a, b) Power spectra of rotational ($P_{RR}$) and translational ($P_{TT}$) degrees of freedom.
    (c) Modulus of the cross-spectrum $|P_{\text{cross}}|$.
    (d, e) Real and imaginary parts of the cross-spectrum.}
\end{figure}

To identify the microscopic origin of the suppression, we examine the velocity power spectra and the cross-power spectral density (CPSD). The modulus $|P_{TR}(\omega)|$ overlaps the auto-spectra [Fig.~\ref{fig:low_T_spectra}(c)], with significant peaks coinciding with those of both $P_{TT}$ and $P_{RR}$; this spectral locking indicates that the two sectors share overlapping eigenfrequencies in the resonant band ($\omega_T\approx\omega_R$), so that the translational acoustic modes leave a coherent imprint on the rotational response~\cite{Kikkawa2016}. Because the two sectors decouple at strict harmonic order (Appendix~\ref{app:dispersion}), this overlap is a resonance rather than a normal-mode hybridization.

The two statistical roles of the bond-stiffness factor $f=1-J\cos\Delta\theta$ organize the interpretation. Its thermal mean enters the real, in-phase part of the cross-spectrum: this is the reactive piece that sets the (mean-field) sound velocity, as established above, and it carries no dynamical information about the coupling. Its fluctuation is the dissipative piece. The words \emph{reactive} and \emph{dissipative} are used here, and in Sec.~\ref{sec:highT}, in the network-theoretic sense of an in-phase versus a quadrature response, as an analogy for the frequency-domain appearance of the decomposition of $f$ into its mean and its variance; no fluctuation-dissipation identity is invoked. Expanding $f$ for the small librations of the ordered phase,
\begin{equation}
  \mathrm{Var}[f] = \frac{J^2}{4}\,\mathrm{Var}[\Delta\theta^2]
  = \frac{J^2}{2}\,\langle\Delta\theta^2\rangle^2 = \frac{T^2}{2V_0^2},
  \label{eq:varf_lowT}
\end{equation}
using the Gaussian closure $\mathrm{Var}[\Delta\theta^2]=2\langle\Delta\theta^2\rangle^2$ and equipartition $\langle\Delta\theta^2\rangle=T/(V_0 J)$ for the rotational stiffness $k_R=V_0J$. This is the $T\to0$ limit of the effective rotational stiffness $k_R=J\langle U\rangle$ used elsewhere in this work, since $\langle U\rangle\to V_0$ as $\langle\Delta x^2\rangle\to0$; the validity of the Gaussian closure at this temperature is quantified in the Supplemental Material, Sec.~S1. The coupling strength cancels between the two factors: as long as the rotors stay in the ordered, small-libration regime, the low-temperature stiffness noise is fixed by $V_0$ and $T$ alone and is independent of $J$. The condition is $\kappa\equiv J\langle U\rangle/T\gg1$, that is $J\gg T/V_0$ ($\approx0.05$ at $T=0.025$); the coupling scan of the Supplemental Material, Sec.~S7, shows the librational description failing for $J\lesssim0.1$, where thermal phase slips destroy the local orientational order and the rotational front dissolves into a diffusive peak. At $V_0=0.5$ this is $\mathrm{Var}[f]=2T^2$, i.e.\ $1.25\times10^{-3}$ at $T=0.025$, matching the measured $1.22\times10^{-3}$. This time-dependent, parametric modulation of the spring constant is the genuine effect of the coupling: it is an extra scattering channel that exists only in the fully coupled model, since $\mathrm{Var}[f]\equiv0$ in any static or stiffness-matched reference. The modulation is small but becomes resonant where the two acoustic branches overlap ($\omega_T\approx\omega_R$). To order of magnitude, the relative frequency modulation $\delta\omega/\omega=\tfrac12\,\delta f/\langle f\rangle$ yields a scattering rate $\Gamma_x\propto\mathrm{Var}[f]\propto T^2$ that controls the crossover time and the wavefront-decay (coherence-loss) rate rather than the asymptotic exponent; the finite-time suppression $\Delta\beta\approx0.046$ is consistent with this picture. The magnitude of this suppression is not predicted from first principles; the role of the small but resonant $\mathrm{Var}[f]$ is qualitative, in that it sets the scattering rate and hence the crossover and coherence-loss scales, while the result the conclusion rests on is the ordering $\beta_E^{\text{CXY}}<\beta_E^{\text{FPUT}}<\beta_E^{\text{XY}}$, documented for every fitting window and estimator examined in the Supplemental Material (Sec.~S2). The integrated coupling measure remains small, $C_{\mathrm{global}}\approx0.034$ at this temperature, yet it is comparable to the high-temperature value despite the much smaller absolute fluctuations, because the sharp, frequency-overlapping branches concentrate the cross-spectral weight at resonance.

A remark on the phase of the cross-spectrum. At the individual acoustic resonances, $|\mathrm{Im}\,P_{TR}|$ is comparable in magnitude to $|\mathrm{Re}\,P_{TR}|$ and locked to the $P_{TT}/P_{RR}$ peak positions, indicating an out-of-phase component at the propagating modes. The frequency-integrated quadrature fraction, by contrast, carries no such information: $\int|\mathrm{Im}\,P_{TR}|\,d\omega/\int|P_{TR}|\,d\omega\approx0.63$ is statistically indistinguishable from $2/\pi\approx0.637$, the value expected for a phase distributed uniformly on $[0,2\pi)$, and the amplitude-weighted phase coherence $\bar{R}=|\langle e^{i\phi(\omega)}\rangle|_{|P_{TR}|}\approx0$ shows no preferred phase direction. We therefore quote $2/\pi$ only as this random-phase null and rest the out-of-phase statement entirely on the peak-locked structure (the full phase statistics along the coupling scan are given in the Supplemental Material, Sec.~S5).

\subsection{Time-Domain Verification}

The time-domain heat-current autocorrelation functions (HCACFs) corroborate this picture (Supplemental Material, Sec.~S8). First, the velocities track the mean-field stiffness: across the translational channel the redshift of the oscillation frequency, the macroscopic sound velocity, and the suppression of the initial current amplitude move together, $\omega_T/\omega_{\text{FPUT}}\approx v_{\text{trans}}/v_{\text{FPUT}}\approx\sqrt{C_{TT}(0)/C_{\text{FPUT}}(0)}$, all three ratios being taken against the uncoupled ($J=0$) chain, consistent with the relation $\langle J(0)J(0)\rangle\propto v_s^2$~\cite{Lepri2003} and with a velocity fixed by the (mean-field) bond stiffness rather than by a coupling-induced renormalization. Second, relative to the stiffness-matched (frozen-degree-of-freedom) references the coupled envelopes of $C_{TT}$ and $C_{RR}$ are nearly unchanged, showing only a slight additional damping consistent with the small stiffness fluctuation $\mathrm{Var}[f]=2T^2$; this residual is weak in the translational channel and somewhat stronger in the rotational one (Supplemental Material, Sec.~S8). It is the low-temperature precursor of the high-temperature behavior, in which the translational lattice acts as an intrinsic, time-dependent noise source that de-traps the rotational degrees of freedom (Sec.~\ref{sec:highT}). The wavefront-decay exponents of Fig.~\ref{fig:energy_diff}(d) give the same picture in real space, with the sector asymmetry already quoted above.

% =========================================
% IV. Results B: High-Temperature Regime
% =========================================
\section{Results: High-Temperature Regime ($T=0.5$)}
\label{sec:highT}

\subsection{Effective Scale Separation}
\label{subsec:scale_separation}

In contrast to the low-temperature regime ($T=0.025$), where rotational excitations are confined to small-amplitude librations, the system at $T=0.5$ transitions into a disordered phase characterized by unbounded rotational diffusion. This shift from a quasi-ordered to a disordered background fundamentally alters the coupling dynamics, as detailed below.

\subsubsection{Energy Diffusion and Mean Square Displacement}

\begin{figure}[htbp]
    \centering
    \includegraphics[width=\linewidth]{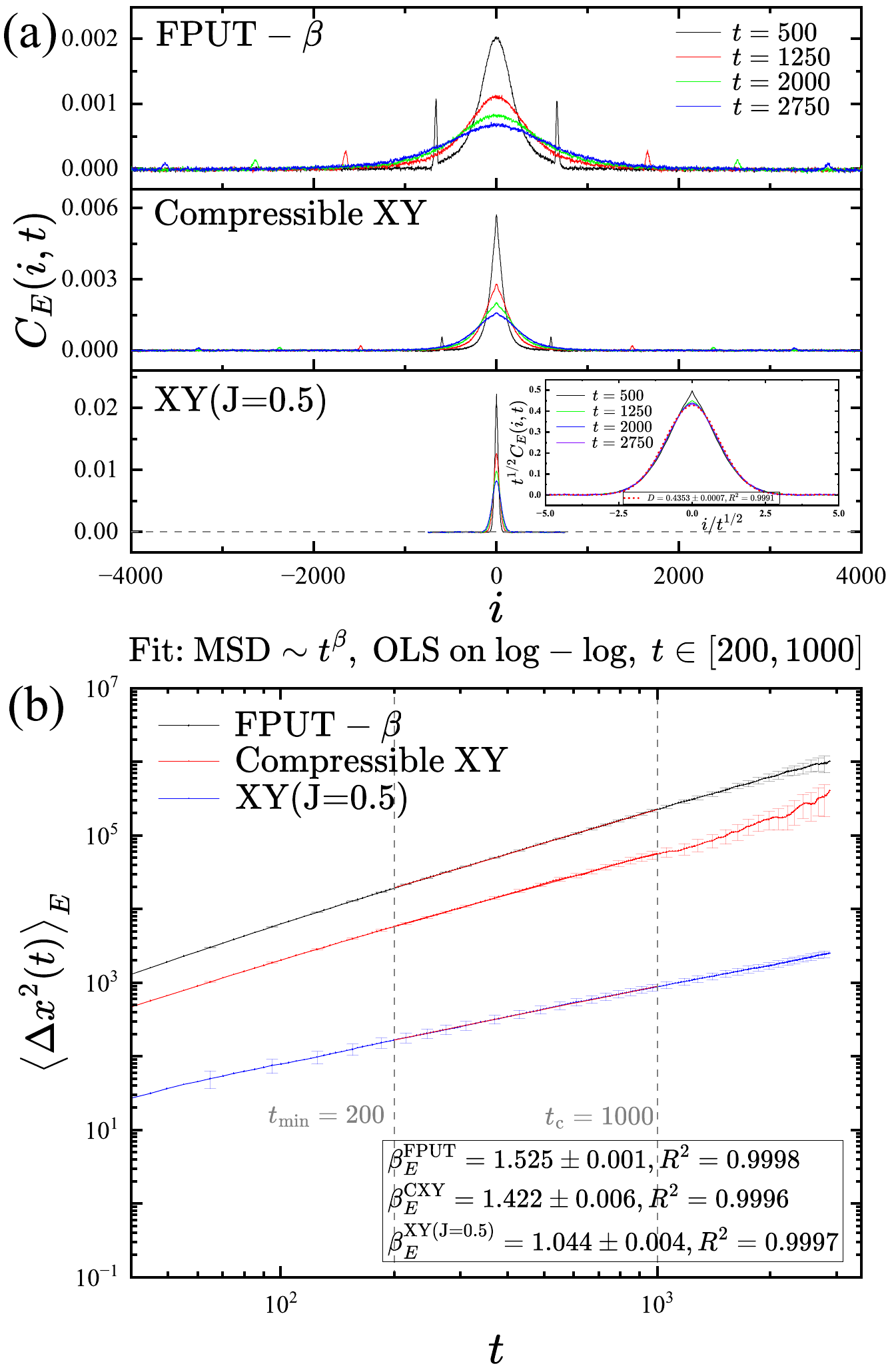}
    \caption{(Color online) Energy diffusion at high temperature $T=0.5$. 
    (a) Spatiotemporal correlation functions $C_E(i,t)$ for the FPUT-$\beta$ ($N=8001$), compressible XY (CXY, $N=8001$), and pure XY ($J=0.5$, $N=1501$) models. The horizontal dashed line in the lower panel marks $C_E=0$ outside the $N=1501$ cell. Inset: Rescaled profiles $t^{1/2}C_E(i,t)$ vs.\ $i/t^{1/2}$ for the pure XY model; the dashed line indicates a Gaussian fit at late times ($t \ge 1250$). 
    (b) Mean square displacement $\langle \Delta x^2(t) \rangle_E$ vs.\ time on a log-log scale. Solid lines indicate power-law fits $\sim t^\beta$ over $t\in[200,1000]$. Error bars represent $95\%$ confidence intervals from the trajectory ensemble, drawn at every fifth point.}
    \label{fig:energy_diff_0.5}
\end{figure}

We compute the spatiotemporal correlation function of energy fluctuations, $C_E(i,t)$ [Fig.~\ref{fig:energy_diff_0.5}(a)], following the methodology in Ref.~\cite{Zhao2006}. The reference models establish the baseline behaviors for the decoupled channels, and they are not those of Sec.~\ref{sec:lowT}, hence the different superscripts: each temperature is compared against the decoupling limit that the coupled model actually reduces to there. At $T=0.025$ the rotors are librational, $\langle\cos\Delta\theta\rangle\to1$ and $\langle f\rangle\to1-J$, so the coupled sectors reduce to bare-stiffness-matched harmonic chains and the matched references used above are the relevant limit. At $T=0.5$ the relevant limit is the opposite one, $\langle\cos\Delta\theta\rangle\to0$ and $1-J\cos\Delta\theta\to1$, in which the translational sector reduces exactly to the pure FPUT-$\beta$ potential and the rotational sector to the pure XY interaction; with $\langle f\rangle=0.831$ the disordered phase already lies within $17\%$ of that limit, and the pure models are in addition the canonical representatives of the two relevant classes, an even-potential chain at zero pressure for FPUT-$\beta$ and normal diffusion for the rotor chain. Matching the bare stiffness here would mis-state the translational sector, predicting $\sqrt{1-J}\,v_{\text{FPUT}}\approx0.93$ against the measured $1.18$, while a frozen-rotor reference at $\langle\cos\Delta\theta\rangle\approx0.34$ would amount to a quenched bond disorder and would conflate static disorder with the dynamical effect of the coupling. 
One residual mismatch remains: the high-temperature rotational reference is matched in interaction form but not in stiffness, the rotational sector of the coupled chain carrying an effective exchange $J\langle U\rangle=0.38$ against $V_0J=0.25$ in the decoupled rotor chain. It cannot account for what we report, on two counts. It compresses the rotational time scale by only $\sqrt{0.38/0.25}=1.23$, against a difference in the transient that is qualitative (the coupled spin packet is self-similar from the earliest snapshot while the decoupled one is still relaxing at the end of the record [Fig.~\ref{fig:diffusion_stats}(b,d)]), and it acts on the spin diffusivity in the wrong direction, a stiffer exchange raising $D$ whereas the measured value falls by half ($0.20\to0.10$).

The two reference chains set the baselines. The FPUT-$\beta$ lattice is strongly superdiffusive; over the window $t\in[200,1000]$ we extract $\beta_E^{\text{FPUT}}=1.525\pm0.001$. For a generic momentum-conserving chain the heat mode is the L\'evy-$5/3$ function, and with $\beta=3-\nu$ and $\alpha=\beta-1$ this gives $\beta=4/3$ and $\alpha=1/3$, the value $3/2$ usually quoted alongside KPZ being the \emph{dynamical} exponent $z$ and not an MSD exponent. The potential used here is even, and the periodic geometry fixes $\sum_i\Delta x_i=0$, so the stretch distribution is symmetric and the pressure $\langle\Phi'(\Delta x)\rangle$ vanishes. That places the reference chain in the second universality class of nonlinear fluctuating hydrodynamics: there the heat mode is the L\'evy-$3/2$ function and the same two relations give $\beta=3/2$ and $\alpha=1/2$~\cite{Spohn2014,Das2014}. Our value sits at that prediction. We still quote it as a finite-time effective exponent, since the numerical literature on FPUT-$\beta$ has not settled on a single $\alpha$ and the local slope is still drifting slowly downward inside the window. The pure XY lattice ($J=0.5$) shows a localized central distribution with $\beta_E^{\text{XY}}=1.044\pm0.004$, a finite-time effective value on $t\in[200,1000]$: the quoted interval is statistical, the dominant systematic is the choice of window, and the value falls monotonically to $1.028$ as $t_{\max}$ is extended to $1500$ (Supplemental Material, Table~S4), while the rescaled profiles collapse onto a single Gaussian master curve for $t\ge1250$ ($D=0.4353\pm0.0007$, $R^2=0.9991$). We do not quote $1.044$ as being consistent with unity; we quote it as a pre-asymptotic value whose drift is toward it. The pure rotor chain is thus asymptotically diffusive~\cite{Giardina2000} (Supplemental Material, Sec.~S9), and the rotational subsystem functions as an incoherent, diffusive bath.

In the coupled CXY model the energy profile retains the broad acoustic wavefronts of the FPUT lattice rather than collapsing to the localized XY shape, with $\beta_E^{\text{CXY}}=1.422\pm0.006$. Despite coupling to a diffusive bath, the global transport does not degenerate into simple diffusion: the system exhibits hindered superdiffusion, with the ordering $\beta_E^{\text{XY}}<\beta_E^{\text{CXY}}<\beta_E^{\text{FPUT}}$ preserved in all five window--estimator combinations of Table~S4 and at every fit-start of Fig.~S11; extending the window past the point at which the CXY local slope becomes unreliable ($t_{\text{max}}=1200$ and $1500$ in Table~S4, $t_{\text{max}}=1400$ in Fig.~S11) widens the gap rather than closing it (Supplemental Material, Sec.~S2). Under the autocorrelation-consistent intervals introduced in Sec.~\ref{sec:lowT} the gap is $\Delta\beta=\beta_E^{\text{FPUT}}-\beta_E^{\text{CXY}}=+0.103\pm0.011$ (HAC) and $\pm0.016$ (block bootstrap), more than ten standard errors from zero.

\subsubsection{Nonequilibrium Heat Conductivity}

\begin{figure}[htbp]
    \centering
    \includegraphics[width=\linewidth]{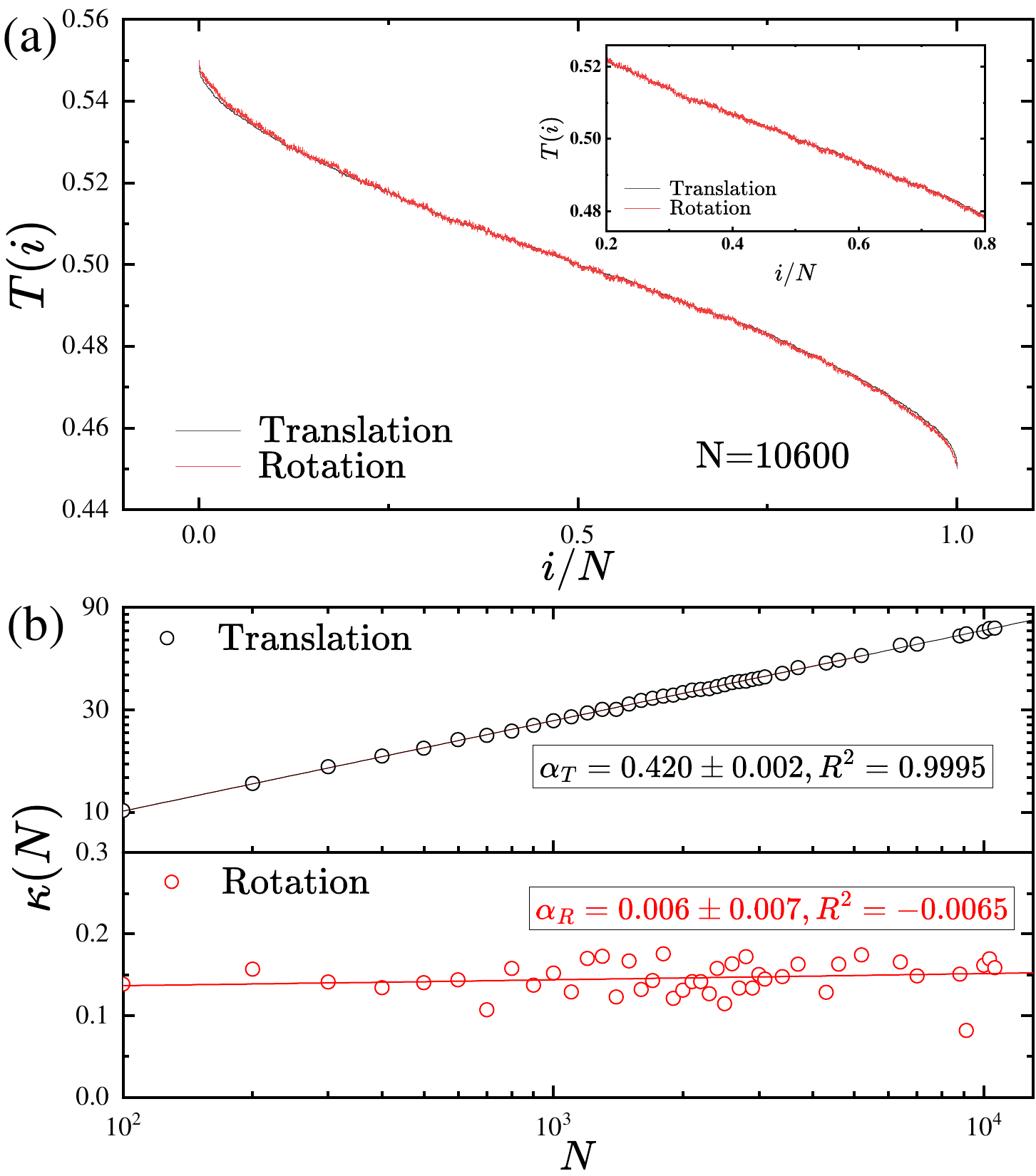}
    \caption{(Color online) Nonequilibrium heat transport at $T=0.5$.
    (a) Steady-state temperature profiles $T(i)$ for the translational (black) and rotational (red) degrees of freedom with thermostats set at $T_{L,R} = 0.5 \pm 0.05$. Inset: Enlarged view of the linear fitting region used to extract the temperature gradient $\nabla T$.
    (b) Size dependence of the thermal conductivity $\kappa(N)$. Solid lines represent power-law fits $\kappa \sim N^\alpha$ over the range $N\in[100,10600]$. Each point is a single steady-state trajectory; the uncertainties quoted for $\alpha$ in the text are the standard errors of the least-squares slope of $\log\kappa$ against $\log N$.}
    \label{fig:thermal_conductivity}
\end{figure}

The robustness of this anomalous transport is further supported by the size-dependent thermal conductivity scaling, $\kappa(N) \sim N^\alpha$, obtained via NEMD. As shown in Fig.~\ref{fig:thermal_conductivity}(b), the scaling exponents differ within the accessible simulation range ($N \le 10600$). The rotational conductivity is size-independent, $\alpha_R = 0.006\pm0.007$, statistically consistent with zero; the fitted power law explains none of the variance ($R^2=-0.0065$, i.e.\ marginally worse than a constant), which is the quantitative statement that the rotational conductivity carries no significant size dependence and is that of a normal diffusive bath~\cite{Giardina2000}. In contrast, the translational degrees of freedom maintain anomalous scaling, $\alpha_T = 0.420\pm0.002$ ($R^2=0.9995$). The two independent routes agree, $\beta_E^{\text{CXY}}-1=0.422\pm0.006$ against $\alpha_T=0.420\pm0.002$. Both entries of that comparison are totals: $\beta$ is the exponent of the second moment of the total energy correlation and $\alpha_T$ that of the measured conductivity, so $\alpha=\beta-1$ is used here exactly as it is derived, for the total conserved energy field, and no channel-by-channel decomposition of the scaling relation is required. What does require justification is the identification of the total with the translational channel, $\kappa\simeq\kappa_{TT}$, and that identification is established by measurement (Appendix~\ref{app:scaling}). The two lie $0.103\pm0.007$ and $0.105\pm0.002$ below the corresponding quantity for the pure FPUT-$\beta$ reference, $\beta_E^{\text{FPUT}}-1=0.525\pm0.001$, which is itself at the even-potential, zero-pressure prediction $\alpha=1/2$.

The disparity $\alpha_T \neq \alpha_R$ (and $\beta_E^{\text{CXY}} > 1$) does not imply a violation of energy equipartition but signifies an effective scale separation: the energy exchange between the two sectors is weak, so the two channels retain distinct transport exponents over the accessible window. This is what we call the weak-coupling, decoupled-evolution regime, and the term is used throughout in this operational sense only: within the accessible window ($t\le t_c$) the two channels retain distinct transport exponents and have not mixed. We make no claim about the ultimate asymptotic state. We attribute the separation to a timescale hierarchy between the coherent translational modes and the diffusive rotational background, which we verify next through the conserved-quantity dynamics, the spectra, and the time-domain correlations.

\subsection{Spectral Mirroring and Driven Response}

\subsubsection{Dynamics of Conserved Quantities: Momentum and Spin}

\begin{figure*}[t]
    \centering
    \includegraphics[width=\linewidth]{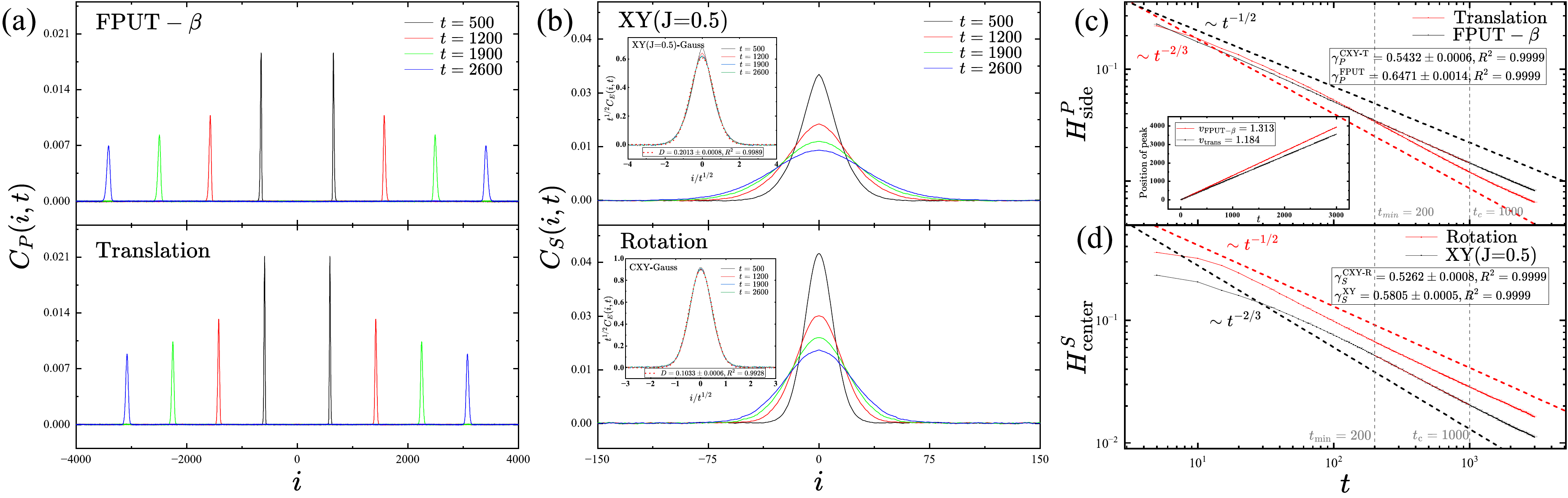}
    \caption{\label{fig:diffusion_stats}%
    (Color online) Momentum and spin diffusion at $T=0.5$. 
    (a) Spatiotemporal momentum cross-sections $C_P(i,t)$ for the pure FPUT (top) and coupled CXY (bottom) models at selected times.
    (b) Spatiotemporal spin cross-sections $C_S(i,t)$ for the pure XY (top) and coupled CXY (bottom) models. Inset: Gaussian rescaling $\sqrt{t}\,C_S$ vs.\ $i/\sqrt{t}$ at $t=2600$; dashed lines indicate Gaussian fits.
    (c) Momentum side-peak decay $H_{\text{side}}^P(t)$ vs.\ time. Solid lines are power-law fits $\sim t^{-\gamma_P}$; dashed lines mark the superdiffusive ($t^{-2/3}$) and diffusive ($t^{-1/2}$) broadening guides, the latter being the asymptotic sound-mode prediction of nonlinear fluctuating hydrodynamics for an even potential at zero pressure. Inset: Wavefront peak position vs.\ time. At this temperature the gaps of panels (c) and (d) are defined as \emph{parent minus coupled}, $\Delta\gamma_{P}\equiv\gamma_P^{\text{FPUT}}-\gamma_P^{\text{CXY-T}}$ and $\Delta\gamma_{S}\equiv\gamma_S^{\text{XY}}-\gamma_S^{\text{CXY-R}}$, the opposite convention to Fig.~\ref{fig:energy_diff}(d); each convention is chosen so that a positive gap means that the coupling scatters more.
    (d) Spin center-peak decay $H_{\text{center}}^S(t)$ vs.\ time with power-law fits $\sim t^{-\gamma_S}$. 
    Error bars in panels (c) and (d), and in the inset of panel (c), represent $95\%$ confidence intervals obtained from the trajectory ensemble, drawn at every fifth point. Detailed fit parameters, scaling exponents, and the robustness of the fits are discussed in the text and Supplemental Material.}
\end{figure*}

In the compressible XY model under periodic boundary conditions, both
the linear momentum and the angular momentum (spin) are conserved. To
investigate the microscopic origin of the effective isolation, we
analyze the spatiotemporal spreading of these conserved correlations
[Fig.~\ref{fig:diffusion_stats}], extracted at $N=8001$ for the CXY and
FPUT-$\beta$ chains and at $N=1501$ for the pure XY chain, in each case with the
relevant front or packet kept well inside $N/2$ throughout the fitting window
$t\in[200,1000]$.
In both the coupled and the decoupled systems the momentum front is a
propagating (ballistic) sound mode and the rotor sector a diffusive
bath; the coupling therefore leaves no imprint on the spreading
exponents $\beta_P$ and $\beta_S$ of these two channels, and its
dynamical fingerprint is carried entirely by two first-order
observables: the mean-field sound speed and the peak-height decay
$\gamma$. Both are extracted with the same
$\log$--$\log$ OLS protocol used for the energy-diffusion exponent
$\beta_E$ [Fig.~\ref{fig:energy_diff_0.5}], and the full
window/estimator robustness is deferred to the Supplemental Material,
Sec.~S9. Accordingly, Fig.~\ref{fig:diffusion_stats} shows only these
first-order observables: the cross-sections, the sound speed, and the
peak-height decay. A low-temperature companion ($T=0.025$) of these
momentum and spin correlations, together with the (non-discriminating)
momentum and spin MSD exponents themselves, which are kinematically
pinned at the ballistic and diffusive endpoints ($\beta_P\to2$, fixed
by the propagating sound front; $\beta_S\to1$, by asymptotic normal
spin diffusion) for both the coupled and the decoupled systems, is
provided in the Supplemental Material, Sec.~S9.

\textit{Translational degrees of freedom: viscosity-suppressed
superdiffusion.}---
For the translational subsystem
[Figs.~\ref{fig:diffusion_stats}(a) and \ref{fig:diffusion_stats}(c)],
the coupling shortens the transient that separates superdiffusive from
viscous broadening of the sound peak. We observe a reduction of the sound speed from
$v_{\text{FPUT}}=1.313$ to $v_{\text{trans}}=1.184$
[Fig.~\ref{fig:diffusion_stats}(c), inset]. These full-record values agree
with the earlier $N=1501$ measurement to $0.1\%$ once the fitting windows are
matched, and with an independent equilibrium acoustic-comb extraction to the
same accuracy, a direct demonstration that the front velocity is a
fast-converging ballistic observable (the window-matched numbers are collected
in the Supplemental Material, Table~S8; Secs.~S4 and~S9). As at low temperature, this reduction is a
mean-field effect: with the measured bond order parameter
$\langle\cos\Delta\theta\rangle=0.338$ it follows the same law
$v_{\text{CXY}}/v_{\text{FPUT}}\simeq\sqrt{\langle f\rangle}
=\sqrt{1-J\langle\cos\Delta\theta\rangle}=0.912$, in agreement with the
measured $1.184/1.313=0.902$, and carries no independent dynamical
information.

The decay kinetics of the sound-mode peak height,
$H_{\text{side}}^P(t)\sim t^{-\gamma_P}$
[Fig.~\ref{fig:diffusion_stats}(c)], reveal the genuine dynamical
effect. In the pure FPUT-$\beta$ limit, $\gamma_P\approx0.647$ sits near
the superdiffusive broadening value $2/3$, characteristic of a
near-inviscid fluid. Upon coupling, $\gamma_P$ falls to $0.543$, close to
the diffusive value $1/2$. Nonlinear fluctuating hydrodynamics places
the asymptotic sound-mode broadening of an even-potential chain at zero
pressure at the diffusive value~\cite{Spohn2014,Das2014}, so the two
numbers do not separate two asymptotes but two transients: within one
window the coupled chain has reached the predicted limit while the
reference has not. Here and below the momentum and spin gaps
are written as parent minus coupled,
\[
  \Delta\gamma_P \equiv \gamma_P^{\text{FPUT}}-\gamma_P^{\text{CXY-T}},
  \qquad
  \Delta\gamma_S \equiv \gamma_S^{\text{XY}}-\gamma_S^{\text{CXY-R}},
\]
the opposite convention to the low-temperature definition of Sec.~\ref{sec:lowT}, so that in both regimes a
positive gap means that the coupling scatters more; the reason the underlying
shift reverses direction is given in the last paragraph of this subsubsection. The
downward shift does not depend on the fit:
$\Delta\gamma_P>0$ in every fitting window and under both OLS and
$\mathrm{SNR}^2$-weighted least squares (ten window--estimator
combinations, Supplemental Material, Sec.~S9), with main-window value
$\Delta\gamma_P=+0.104\pm0.002$ and a late-window value
$\Delta\gamma_P=+0.042\pm0.003$ over $t\in[1000,2880]$. Physically, this
slower decay arises from total momentum conservation: the conserved weight
stays in the two sound peaks, so peak height and peak width are tied by
$H_{\text{side}}^P\,w\simeq\text{const}$, and the coupling-induced scattering
acts as a viscous damping that limits the superdiffusive broadening of $w$ and
therefore also slows the decay of $H_{\text{side}}^P$. The induced viscosity thus
shortens the transient that precedes diffusive peak broadening, as
measured by $\gamma_P$, without altering the
ballistic propagation of the wavefronts themselves: the front position
grows linearly at the mean-field sound speed
[Fig.~\ref{fig:diffusion_stats}(c), inset], unchanged in character by
the coupling.

\textit{Rotational degrees of freedom: coupling-induced
homogenization.}---
In the rotational sector
[Figs.~\ref{fig:diffusion_stats}(b) and \ref{fig:diffusion_stats}(d)],
the coupling plays the opposite role: it regularizes transport, and the
signature is the self-similarity of the spin packet. The pure XY packet
over-decays: its central-peak exponent $\gamma_S\approx0.58$
[Fig.~\ref{fig:diffusion_stats}(d)] exceeds the Gaussian value $1/2$
expected for a clean self-similar diffusive packet~\cite{Zhao2006}, and
a $t^{1/2}$ Gaussian rescaling of $C_S(i,t)$ collapses only slowly: the
rescaled peak still drifts by $\approx10\%$ across the observation times
(equivalently, $\sqrt{t}\,H_{\text{center}}^S\propto t^{1/2-\gamma_S}$,
so the drift and the over-decay are two readouts of the same residual
scaling), the signature of long-lived local kinetic traps. The coupled
packet, in contrast, is a clean self-similar Gaussian from the earliest
snapshot: $\gamma_S\approx0.53$, essentially at the Gaussian value, and
the same rescaling is stationary to within $\approx1\%$, collapsing onto
a single Gaussian with $D=0.1033\pm0.0006$ ($95\%$ CI, $R^2=0.9928$)
[Fig.~\ref{fig:diffusion_stats}(b), inset]. The deviation of $\gamma_S$
from the Gaussian value thus drops from $\approx0.08$ (pure XY) to
$\approx0.03$ (coupled), a size-robust measure of the coupling-induced
homogenization, and in the late window $t\in[1000,2880]$ the coupled
exponent has already reached the Gaussian value
($\gamma_S=0.502\pm0.002$) while the pure rotor packet is still relaxing
($\gamma_S=0.544\pm0.003$). That $D$ decreases, rather than increases, is
itself diagnostic: coupling roughly halves the spin diffusion constant
(from $0.20$ to $0.10$ in the Gaussian fits and from $0.21$ to $0.12$ in
the second moments) while accelerating the Gaussianization. A
barrier-activated escape would do the opposite, since easier escape over
rotor barriers raises the mobility and hence $D$, so the data select
noise-induced homogenization: the translational lattice fluctuations act
as an intrinsic, time-dependent noise source whose frequent, weak
scattering replaces the trap-and-free-flight motion of the pure rotor
chain, cutting the long correlated excursions that both inflate $D$ and
distort the packet shape. Consistently, the rotor confinement, set by
the effective stiffness $JU(\Delta x)\ge JV_0$, never collapses (since
$U=\tfrac12\Delta x^2+\tfrac14\Delta x^4+V_0\ge V_0$), and at $T=0.5$ the
rotors already explore the disordered, near-free regime. The coupling
therefore leaves the diffusive universality class of the spin channel
untouched, since pure and coupled rotors alike become asymptotically
normal ($\beta_S\to1$; the pure XY chain at $N=1501$, followed to
$t=14900$, reaches $\beta_S=1.009\pm0.013$; Supplemental Material,
Sec.~S9). It acts only on the transient, accelerating the relaxation of
the pure XY chain's anomalous finite-time regime.

\textit{Why the two regimes shift in opposite directions.}---%
Coupling raises the wavefront-decay exponent at $T=0.025$ (Sec.~\ref{sec:lowT}) but lowers $\gamma_P$ here, and both follow from stronger scattering, because the two peaks obey different bookkeeping. The low-temperature wavefront is an Airy-truncated coherent ballistic peak whose weight is not conserved within the peak but leaks into the interior of the U, giving $H_{\text{side}}\propto t^{-2/3}$ already in the pure-harmonic limit (Appendix~\ref{app:dispersion}); there $\gamma$ measures the rate of coherence loss, which additional scattering increases. The momentum peak here carries a conserved field, and momentum conservation locks essentially the whole weight into the two sound peaks, the same fact that pins $\beta_P\to2$, so $H^P_{\text{side}}w\simeq\text{const}$ and $\gamma_P$ coincides with the broadening exponent, which additional scattering reduces from the superdiffusive value $2/3$ toward the diffusive value $1/2$. The two sign conventions above follow this reversal, and each table and figure states which difference it reports.

\subsubsection{Origin of the Functional Asymmetry}

The opposite roles of the coupling in the two sectors have a transparent origin in the equations of motion. Writing $U(\Delta x)=\tfrac12\Delta x^2+\tfrac14\Delta x^4+V_0$ and $f=1-J\cos\Delta\theta$, the bulk dynamics of Eq.~(\ref{eq:eom}) take the discrete-divergence form
\begin{subequations}
\begin{align}
  m\ddot{x}_i &= f_i\,U'(\Delta x_i) - f_{i-1}\,U'(\Delta x_{i-1}), \\
  I\ddot{\theta}_i &= J\bigl[\sin(\Delta\theta_i)\,U(\Delta x_i) - \sin(\Delta\theta_{i-1})\,U(\Delta x_{i-1})\bigr],
\end{align}
\label{eq:eom_divergence}
\end{subequations}
so each sector carries an intrinsic harmonic backbone (translational stiffness $k_T=1-J$, and rotational stiffness $k_R=V_0 J$ supplied by the $V_0$ term) that the other degree of freedom modulates multiplicatively. The asymmetry between the channels is therefore not in the form of the coupling but in the dynamics, and it has two origins. (i)~The translational channel is a coherent, propagating acoustic channel, whereas the rotational one is incoherent and diffusive. This character is robust to the stiffness ordering: the resolved $P_{TT}$ acoustic comb and the broadband, non-propagating $P_{RR}$ survive even where the rotational sector is several times stiffer (Sec.~\ref{sec:crossover}). (ii)~The hierarchy $\tau_{\text{Trans}}\gg\tau_{\text{Rot}}$ leaves the fast rotor fluctuations motionally averaged by the slow phonons, a scattering so weak that at the baseline coupling the residual velocity deficit is only $11\%$ of the static (quenched) bound [Sec.~\ref{subsec:mechanism_highT}; Supplemental Material, Sec.~S4], while the slow translational strain fluctuations act as a colored-noise source that de-traps the rotors. The two channels are thus affected oppositely: destructively for translation, whose superdiffusion is damped toward the viscous Gaussian value, and constructively for rotation, whose diffusive packet is cleaned toward self-similar Gaussian form.

\subsubsection{Frequency-Domain Spectral Analysis}
\begin{figure}[htbp]
    \centering
    \includegraphics[width=\linewidth]{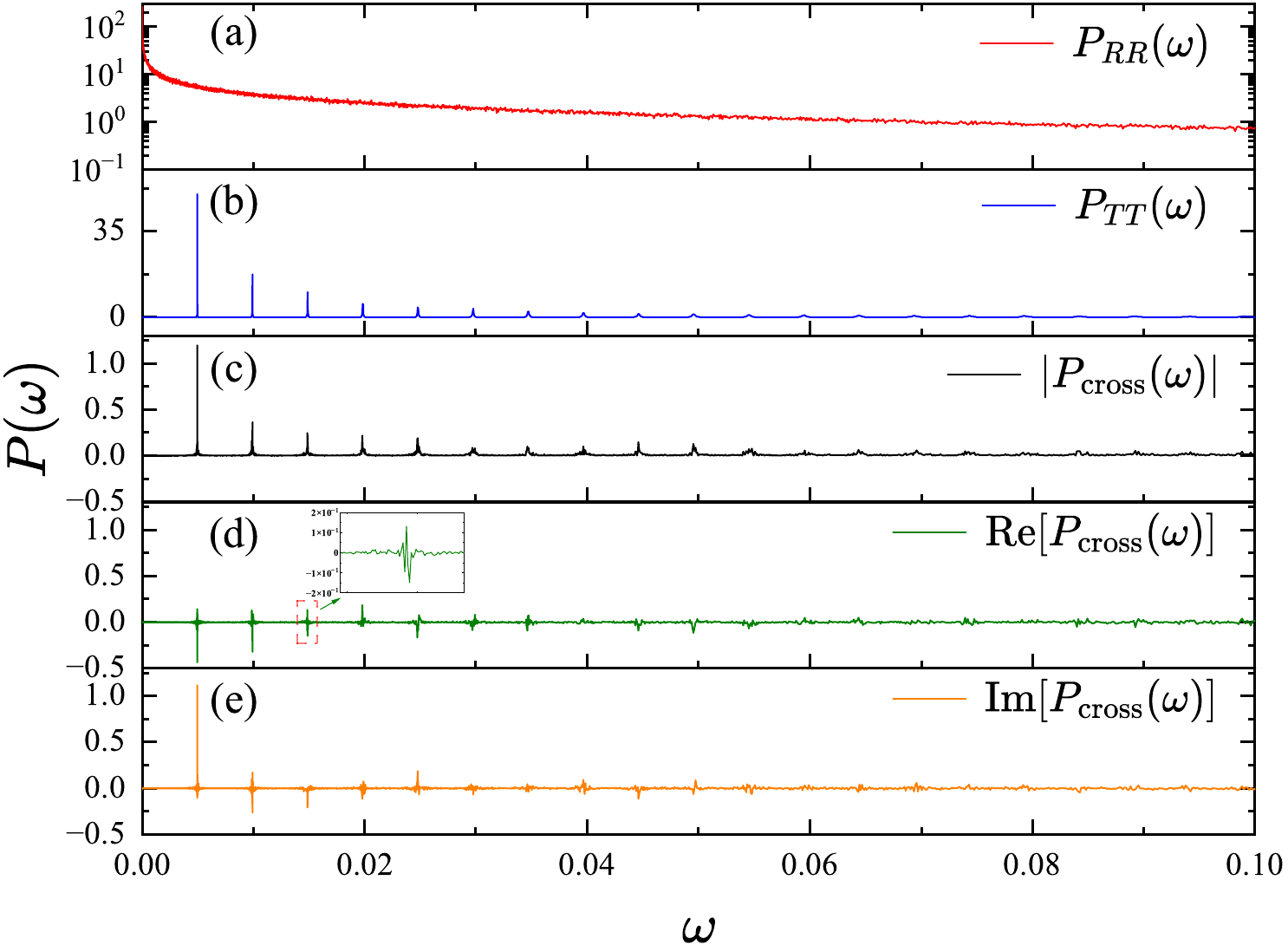}
\caption{(Color online) Spectral characteristics of parametric coupling at $T=0.5$ ($N=1501$).
(a) Rotational spectrum $P_{RR}(\omega)$ (red), a broadband profile.
(b) Translational spectrum $P_{TT}(\omega)$ (blue), exhibiting phonon peaks.
(c)--(e) Cross-spectrum $P_{\text{cross}}(\omega)$: (c) modulus, (d) real part, and (e) imaginary part [panels (d) and (e) share the same vertical scale].
Peaks in $|P_{\text{cross}}|$ align with the phonon modes of $P_{TT}$, demonstrating frequency locking.}
    \label{fig:spectra_0.5}
\end{figure}

The frequency-domain analysis links the microscopic response to the macroscopic behavior [Fig.~\ref{fig:spectra_0.5}]. The translational spectrum $P_{TT}(\omega)$ retains distinct, sharp phonon peaks, indicating that the translational carriers preserve long-range dynamic order and bear the superdiffusion. In contrast, $P_{RR}(\omega)$ is featureless and broadband, signaling a non-coherent fluctuating state. The cross-spectrum modulus $|P_{\text{cross}}(\omega)|$ displays peaks aligned with the translational modes, a feature absent from the autonomous rotational spectrum, confirming that the observed rotational oscillations are not intrinsic eigenmodes but are dynamically entrained by the translational carriers. This does not conflict with the exchange of energy between the sectors: coherence characterizes the eigenmode structure of a channel, not its capacity to receive energy, and the fact that the cross-spectrum peaks at the $P_{TT}$ comb positions while those same peaks are absent from the autonomous $P_{RR}$ is itself the direct signature of a coherent field driving an incoherent bath.

This entrainment carries the functional asymmetry already identified. The real (in-phase) part of the cross-spectrum is the reactive piece tied to $\langle f\rangle$ that fixes the mean-field velocity (from $1.31$ to $1.18$); the imaginary (quadrature, out-of-phase) part is the dissipative piece tied to the stiffness fluctuations. \emph{Reactive} and \emph{dissipative} are used here in the network-theoretic sense fixed in Sec.~\ref{subsec:spectrum}, as an analogy and with no fluctuation-dissipation identity implied. In the translation-to-rotation direction the ordered modes transfer energy to the random spin field, de-trapping the rotors and accelerating the spin packet toward clean Gaussian self-similarity ($\gamma_S\to0.5$, reached by the coupled packet while the pure rotor bath retains a residual over-decay). In the rotation-to-translation direction the disordered spin background scatters the translational carriers, which we interpret as a stochastic viscosity: the strong stiffness fluctuations $\mathrm{Var}[f]=J^2\,\mathrm{Var}[\cos\Delta\theta]\approx0.105$ (near the disorder ceiling $J^2/2=0.125$) carry $\gamma_P$ from the near-inviscid value $2/3$ to the diffusive value $1/2$ well before the reference chain gets there, an acceleration that a constant stiffness cannot produce~\cite{Spohn2014,Das2014}. We present this stochastic-viscosity picture as a proposed interpretation, supported by the $\gamma_P$ shift, and keep it distinct from the directly measured exponents. Consistent with the low-temperature analysis, we report the frequency-integrated quadrature fraction only against its random-phase baseline $2/\pi$; the amplitude-weighted phase coherence $\bar{R}\approx0$ shows that no globally preferred phase direction exists, and the out-of-phase statement is therefore restricted to the individual resonances.

The global energy-diffusion exponent at $T=0.5$ ($\beta_E^{\text{CXY}}\approx1.42$) therefore tracks the translational channel, which carries $99.6\%$ of the truncated Green-Kubo integral (Sec.~\ref{subsec:mechanism_highT}): the intermediate value measures the viscous suppression of that channel rather than an average over the two.

\subsection{Time-Domain Verification: Timescale Separation and Channel Decoupling}
\label{subsec:mechanism_highT}

\begin{figure}[htbp]
    \centering
    \includegraphics[width=\linewidth]{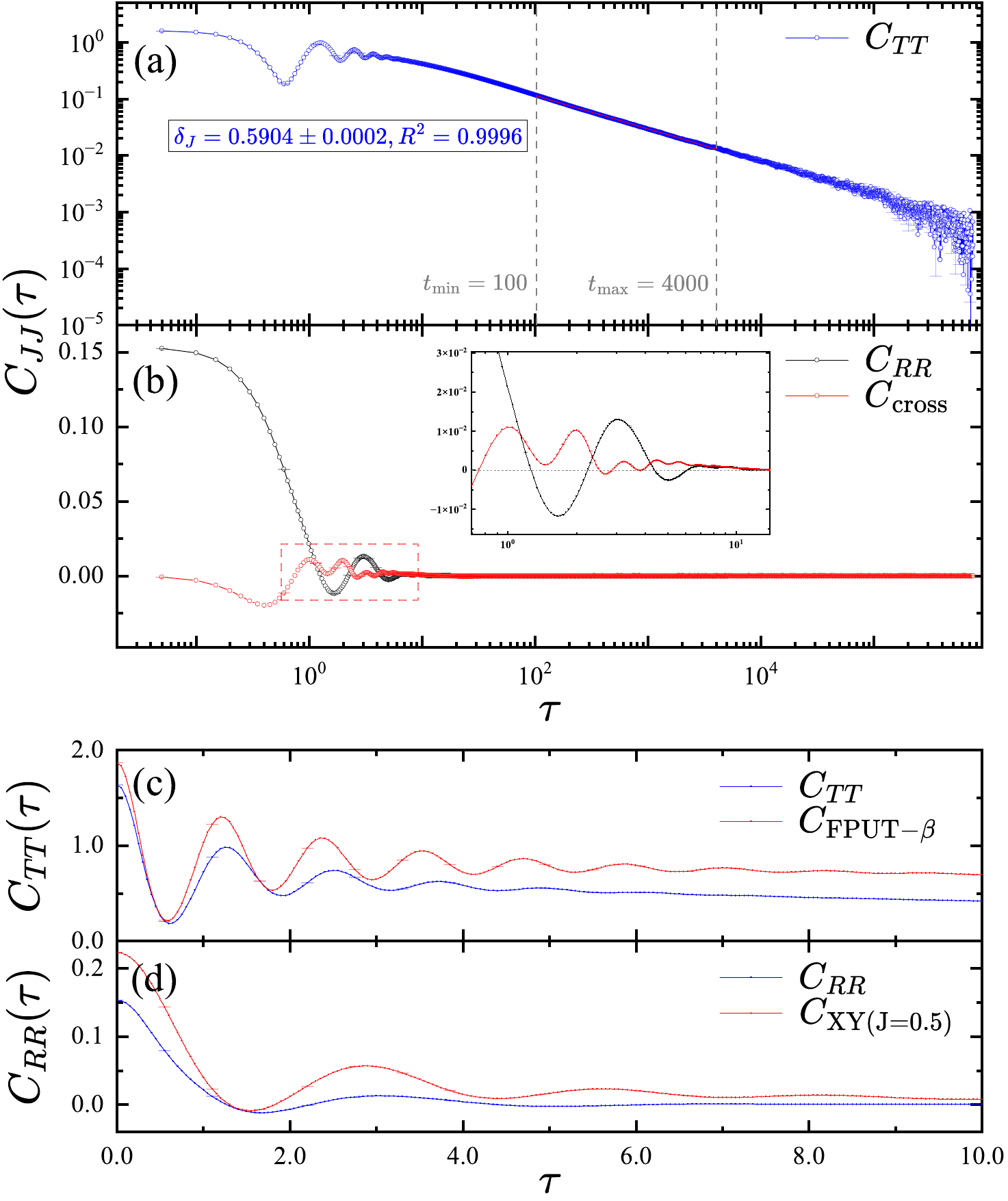}
    \caption{\label{fig:autocorrelation_0.5}
    (Color online) Time-domain energy current autocorrelation functions (HCACFs) at $T=0.5$ ($N=10^4$).
    (a) Translational autocorrelation $C_{TT}(\tau)$ on a log-log scale. The solid line indicates a power-law fit $C_{TT}\sim\tau^{-\delta_J}$, with vertical dashed lines marking the fitting window ($\tau_{\min}=100$, $\tau_{\max}=4000$).
    (b) Rotational autocorrelation $C_{RR}(\tau)$ (black) and cross-correlation $C_{\text{cross}}(\tau)$ (red) on a linear-log scale.
    (c)-(d) Short-time dynamics ($\tau < 10$): (c) coupled translational component (blue) vs.\ pure FPUT-$\beta$ (red); (d) coupled rotational component (blue) vs.\ pure XY ($J=0.5$, red). 
    Error bars in all panels represent $95\%$ confidence intervals, drawn at every tenth point. Detailed fit parameters are discussed in the text.}
\end{figure}

\begin{figure*}[htbp]
    \centering
    \includegraphics[width=\textwidth]{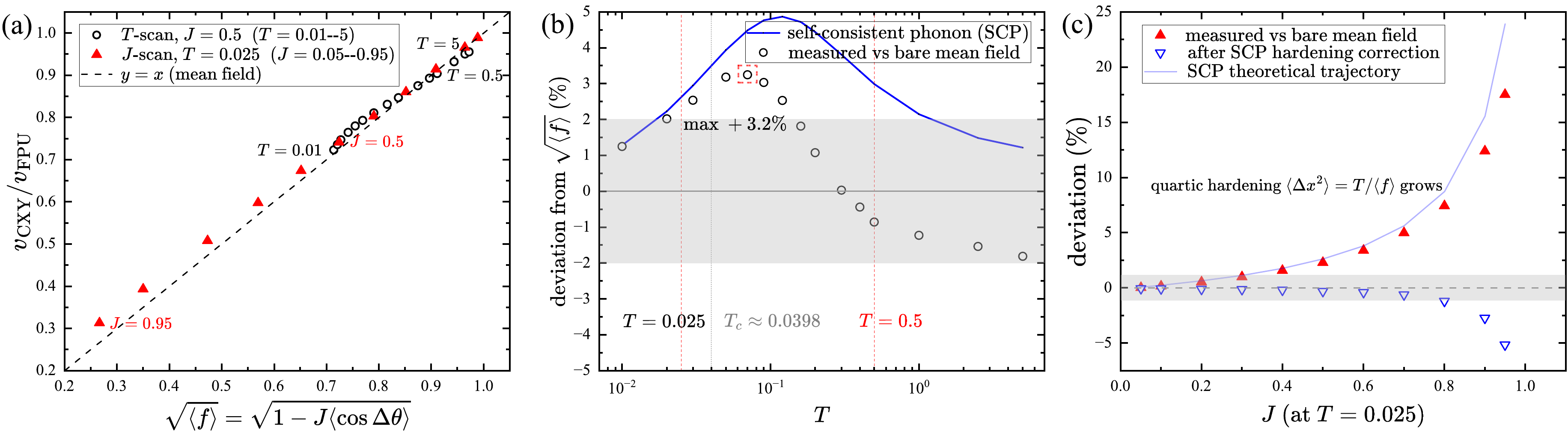}
    \caption{\label{fig:crossover_vel}
    (Color online) Continuous parameter scans of the relative sound velocity. 
    (a) Master collapse of $v_{\text{CXY}}/v_{\text{FPUT}}$ vs.\ $\sqrt{\langle f\rangle}$ for the $T$-scan ($J=0.5$, black open circles) and $J$-scan ($T=0.025$, red filled triangles); the dashed line is the mean-field law $y=x$. 
    (b) Residual from the mean-field law along the $T$-scan; black circles are MD results, and the blue solid line is a parameter-free self-consistent-phonon (SCP) prediction, whose closure is given in the Supplemental Material, Sec.~S4. Vertical lines mark the anchors and the crossover $T_c\approx0.04$. 
    (c) Residual along the $J$-scan, before and after the SCP hardening correction.}
\end{figure*}

\begin{figure*}[t]
    \centering
    \includegraphics[width=\textwidth]{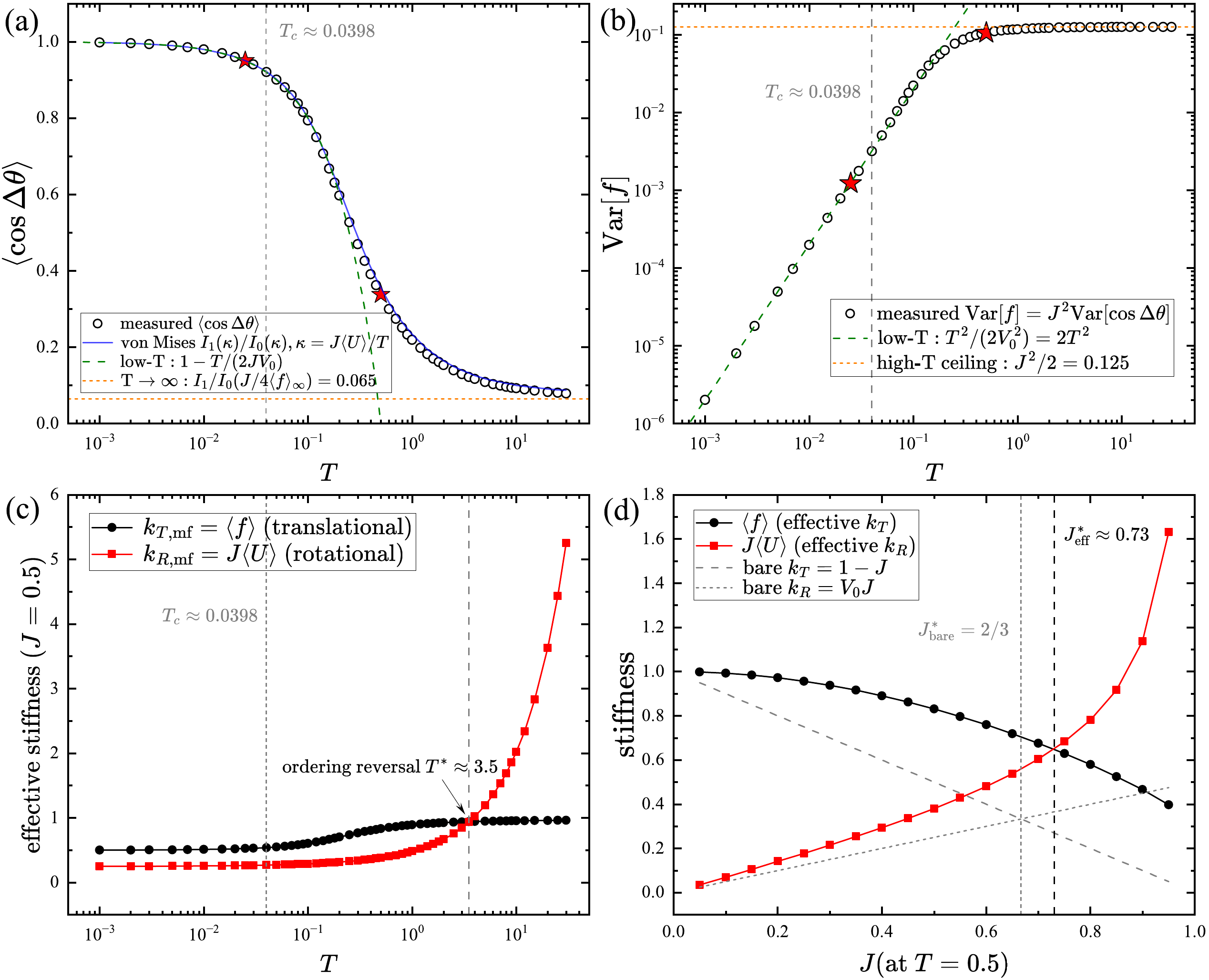}
    \caption{\label{fig:crossover_mech}
    (Color online) Continuous scans of the mechanism observables ($N=1000$).
    (a) Orientational order $\langle\cos\Delta\theta\rangle(T)$: MD (black circles), self-consistent von Mises (blue solid line), low-$T$ expansion (green dashed line), high-$T$ asymptote (yellow dotted line).
    (b) Stiffness noise $\mathrm{Var}[f](T)$: low-$T$ law $2T^2$ (green dashed line), disorder ceiling $J^2/2=0.125$ (yellow dotted line), knee at $T_c\approx0.04$.
    (c,d) Effective stiffnesses $k_T=\langle f\rangle$ and $k_R=J\langle U\rangle$ vs.\ $T$ (at $J=0.5$) and vs.\ $J$ (at $T=0.5$); stars in (c) mark the two anchor temperatures. The effective ordering reverses where the two curves cross, at $T^{*}\approx3.5$ and at $J^{*}_{\text{eff}}\approx0.73$ (defined by $\langle f\rangle=J\langle U\rangle$), against the bare crossing $J=2/3$.}
\end{figure*}

The macroscopic decoupling of transport behaviors persists despite the internal coupling, which is typically expected to induce thermalization. We explain this by linking the time-domain correlations to the macroscopic separation through a timescale separation.

\textit{Hierarchy of transport scales.}---
The observed long-time tails are robust against boundary recurrences, and we determine a cutoff time $t_c \approx N/(2v_s)\approx 4237$ for the integration. The translational autocorrelation $C_{TT}(\tau)$ dominates the transport [Fig.~\ref{fig:autocorrelation_0.5}(a)]; an OLS power-law fit over the high-confidence window $100\le\tau\le 4000$ (well inside $t_c$) gives a decay exponent $\delta_J = 0.5904\pm 0.0002$ ($R^2=0.9996$) in the intermediate asymptotic regime~\cite{Lepri2003}. Because the truncated integral of a $\tau^{-\delta_J}$ tail grows as $t_c^{1-\delta_J}$ with $t_c\propto N$, this exponent implies $\alpha=1-\delta_J=0.410$, to be set beside the two independent determinations $\alpha_T=0.420\pm0.002$ from the fixed-boundary NEMD conductivity [Fig.~\ref{fig:thermal_conductivity}(b)] and $\beta_E^{\text{CXY}}-1=0.422\pm0.006$ from the equilibrium MSD: the Green-Kubo tail, the nonequilibrium conductivity and the energy diffusion agree to within $0.012$, the small residual being the expected finite-$t_c$ bias of the truncated integral. The three intervals compared here are regression intervals; the autocorrelation-consistent intervals of Sec.~\ref{subsec:method} are defined for the correlation-fit diffusion exponents and are not available for $\delta_J$ or for the NEMD slopes. Quantitatively, the integrated area of the translational mode ($A_{TT} = \int_0^{t_c} C_{TT}\,d\tau \approx 485.93$) accounts for the dominant portion of the conductivity, whereas the rotational component is an overdamped oscillator with negligible memory ($A_{RR} \approx 2.13$), and the cross-correlation $C_{\text{cross}}(\tau)$ is non-zero only within a transient window ($\tau < 10$) [Fig.~\ref{fig:autocorrelation_0.5}(b)].

\textit{Short-time dynamics.}---
The short-time evolution [Figs.~\ref{fig:autocorrelation_0.5}(c) and (d)] confirms the spectral analysis. The envelope of $C_{TT}(\tau)$ decays faster than the pure FPUT model, confirming the enhanced scattering, while $C_{RR}(\tau)$ decays faster than the pure XY ($J=0.5$) model, confirming the noise-induced de-trapping in which the coherent lattice drive erases local memory.

\textit{Macroscopic separation: the weak-coupling decoupled regime.}---
Scaling up, three independent quantities characterize the separation. The translational current carries $99.6\%$ of the truncated Green-Kubo integral ($A_{RR}/A_{TT} \approx 4.4\times10^{-3}$), the global coupling is weak, and the cross-correlation is transient with a negligible integral ($\sim 10^{-4}$):
\begin{equation}
C_{\text{global}} = \frac{\int |P_{TR}(\omega)| d\omega}{\sqrt{\int P_{TT}(\omega) d\omega \cdot \int P_{RR}(\omega) d\omega}} \approx 0.025.
\label{eq:coupling_coeff}
\end{equation}
The measure is bounded in two steps. The spectral matrix is positive semi-definite, so pointwise $|P_{TR}(\omega)|\le\sqrt{P_{TT}(\omega)P_{RR}(\omega)}$; a second Cauchy--Schwarz inequality, now in $L^2(d\omega)$, converts this into the integrated statement
\[
  \int|P_{TR}|\,d\omega \le \int\!\sqrt{P_{TT}P_{RR}}\,d\omega
  \le \sqrt{\int P_{TT}\,d\omega\int P_{RR}\,d\omega},
\]
hence $0\le C_{\text{global}}\le1$, with equality in the second step only if $P_{TT}\propto P_{RR}$ and in the first only for full coherence at every frequency. $C_{\text{global}}$ is therefore a normalized weight and not an arbitrary scale. The measured values remain below $0.05$ over the whole region scanned ($0.006$--$0.048$ along the $J$-scan at $T=0.5$, and $0.034$ at $T=0.025$; Supplemental Material, Sec.~S5), so the weak-coupling statement is quantitative.
Within this hierarchy the fast, disordered rotors are statistically averaged into a quasi-constant background over the propagation time of a translational wave packet, and the carriers sample a time-averaged effective potential~\cite{Liu2015}; this motional averaging preserves the nonlinear translational structure. It is also measured directly. Comparing the equilibrium acoustic-comb velocity with its mean-field value, the residual velocity deficit is $11\%$ of the static (quenched) bound at the baseline $J=0.5$ and lies between $3\%$ and $37\%$ over the scan $J=0.05$--$0.95$; the upper end is reached only where the relative stiffness fluctuation $\mathrm{Var}[f]/\langle f\rangle^{2}$ approaches unity and the second-order expansion behind the bound ceases to be controlled, so that there the ratio is a trend rather than a clean timescale measure (Supplemental Material, Sec.~S4). The separation is characterized by the timescale hierarchy, the dominant translational Green-Kubo weight, the weak global coupling and the transient cross-correlation, and the two subsystems retain distinct diffusion exponents on the accessible hydrodynamic scale~\cite{Li2015,Berges2004,Rajak2018,Mori2018}.

This interpretation is supported by two observations. (1)~Consistency of transport regimes: the decoupling observed in thermal conductivity mirrors the conserved-quantity dynamics. The translational channel is anomalous in the conductivity ($\alpha_T \approx 0.42$) and carries a coherent, ballistic sound front (the viscous scattering appearing in its peak-decay $\gamma_P$), while the rotational channel is diffusive in the conductivity ($\alpha_R \approx 0$) and relaxes as a clean Gaussian packet ($\gamma_S$ at the Gaussian value). (2)~Microscopic contrast: $P_{TT}(\omega)$ retains phonon peaks (strong coherence), whereas $P_{RR}(\omega)$ is broadband (incoherent disorder), and $C_{TT}(\tau)$ follows a power-law decay while $C_{RR}(\tau)$ shows rapid oscillatory decay. Consequently, on the hydrodynamic scales accessible here, the two subsystems do not achieve effective mixing, producing the observed separation of diffusion exponents.

% =========================================
% V. Continuous crossover
% =========================================
\section{Continuous Crossover in Temperature and Coupling Strength}
\label{sec:crossover}

The two regimes analyzed above are not isolated operating points but endpoints of a single, mean-field-controlled crossover. To establish this, we performed continuous scans in temperature (at $J=0.5$) and in coupling strength, the latter at $T=0.025$ for the front velocities and at $T=0.5$ for the stiffness ledger and the spectral control, each at the temperature where the corresponding observable is defined.

Figure~\ref{fig:crossover_vel} shows that all velocity data obey the single mean-field law $v_{\text{CXY}}/v_{\text{FPUT}} \simeq \sqrt{\langle f\rangle} = \sqrt{1-J\langle\cos\Delta\theta\rangle}$, in which $v_{\text{FPUT}}$ is the front speed of the uncoupled ($J=0$) chain at the same temperature, so that the ratio is unity by construction as $J\to0$: the $T$-scan, which covers a $500$-fold range in temperature, and the $J$-scan both collapse onto $y=x$ with residuals below $2\%$. The small systematic structure of the residual is itself physical: a positive bump just above the ordered phase from differential quartic (finite-amplitude) hardening, reproduced parameter-free by a self-consistent-phonon estimate, and a small negative drift at high $T$ that is the genuine dynamical correction from the stiffness noise. The velocity therefore carries no independent dynamical information beyond the orientational order parameter at any temperature; the two-sector front velocities along the $J$-scan and the self-consistent-phonon correction are detailed in the Supplemental Material, Sec.~S7.

Figure~\ref{fig:crossover_mech} traces the driver of the dynamics. The orientational order $\langle\cos\Delta\theta\rangle(T)$ follows the self-consistent von Mises form and is bracketed by two parameter-free limits, the low-$T$ expansion $1-T/(2JV_0)$ and the finite high-$T$ asymptote $\langle\cos\Delta\theta\rangle_\infty\approx0.065$ of the same estimate. The measured coherence does not vanish over the four decades in $T$ scanned and is still approaching that value from above at the top of the scan; we state this as a property of the self-consistent (Gaussian-closure) estimate over the measured range rather than as an exact asymptotic result. The stiffness noise $\mathrm{Var}[f]$ spans about five orders of magnitude across the full scan, from the low-$T$ law $\mathrm{Var}[f]=T^2/2V_0^2=2T^2$ to the disorder ceiling $J^2/2=0.125$, with the knee between the two laws at the order-disorder crossover $T_c\approx0.04$. Between the two anchor temperatures alone, $\mathrm{Var}[f]$ changes by two orders of magnitude while the mean-field velocity law continues to hold. The two anchors thus sit on opposite sides of one smooth crossover whose location and both asymptotes are fixed by data plus two analytic limits, so that the division of labour between the mean of $f$, which fixes the velocity, and its variance, which drives the dynamics, holds continuously across the crossover and not only at the two anchors.

Finally, the qualitative spectral asymmetry, a propagating and coherent translational channel versus a non-propagating diffusive rotational background, does not follow the harmonic stiffness ordering. Sweeping $J$ across both the bare and the effective stiffness reversals, $P_{TT}(\omega)$ retains a resolved acoustic comb at every $J$ while $P_{RR}(\omega)$ stays broadband, even where the rotational sector is several times stiffer (Supplemental Material, Sec.~S6). The asymmetry tracks the orientational coherence of the rotor phase space, not the stiffness: a rotor in a disordered background has no long-lived acoustic eigenmode irrespective of its stiffness.

% =========================================
% VI. Discussion and Conclusion
% =========================================
\section{Discussion and Conclusion}
\label{sec:conclusion}

We have investigated energy transport in the compressible XY model and shown that position-orientation coupling modifies heat conduction in a momentum-conserving lattice through a single bond-stiffness factor acting in two statistically distinct ways. Its thermal mean fixes the sound velocity as a thermodynamic, mean-field quantity, reproduced by the stiffness-matched (frozen-degree-of-freedom) references and carrying no dynamical information about the coupling, while its fluctuation $\mathrm{Var}[f]$ is the genuine dynamical effect, a parametric modulation of the spring constant that scatters the carriers. Continuous scans in temperature and coupling strength show that this decomposition holds throughout, with the two studied temperatures as endpoints of one crossover.

In the low-temperature ordered phase the stiffness fluctuations are weak but resonant ($\mathrm{Var}[f]=2T^2$), and the energy-diffusion exponent is suppressed below both decoupled limits ($\beta_E^{\text{CXY}}<\beta_E^{\text{matched-FPUT}}<\beta_E^{\text{matched-XY}}$). What is established is the finite-time, sign-robust ordering, not an asymptotic value. The wavefront-decay exponent corroborates it independently and in real space, moving opposite to the spreading exponent: robustly in the rotational channel, and with consistent sign but only marginal significance in the translational one. The velocity reduction itself is the mean-field shift already contained in $\langle f\rangle$; the genuine effect of the coupling is the fluctuation-driven scattering.

In the high-temperature disordered phase the system resides in a weak-coupling, decoupled-evolution regime: within the accessible window, and for that window only, the translational and rotational channels retain distinct transport exponents and have not mixed. The separation rests on the translational dominance of the truncated Green-Kubo integral, the weak global coupling and a transient cross-correlation, supported by a timescale hierarchy $\tau_{\text{Trans}}\gg\tau_{\text{Rot}}$ that motionally averages the fast rotors. The coupling then acts with a functional asymmetry: the coherent translational modes entrain and de-trap the rotors, a noise-induced homogenization that drives the spin packet to clean, self-similar Gaussian diffusion while roughly halving its diffusion constant, the fingerprint of homogenizing noise rather than of barrier-activated escape, and leaving the diffusive universality class untouched; in the opposite direction the disordered rotational background scatters the translational carriers, an effect we interpret as a stochastic viscosity, a proposed interpretation supported by the shift of the wavefront-decay exponent toward the Gaussian value and kept distinct from the measured exponents.

Read together, the two regimes locate the control parameter of the effect. The form of the coupling is the same at both temperatures and the coupling strength is fixed; what changes is the dynamical state of the rotor background, ordered and narrow-band at low temperature, disordered and broadband at high temperature, and with it both the spectral distribution of $\mathrm{Var}[f]$ and the direction in which the coupling acts on each channel.

Finally, momentum conservation provides a hydrodynamic background for anomalous transport but is not a sufficient condition~\cite{Giardina2000,Gendelman2000,Li2015}: suppressing superdiffusion requires the nonlinearity, here supplied by the inter-mode coupling, to scatter the carriers strongly enough to erode the long-time tails of the current autocorrelation and broaden the spectral peaks. In the weak-coupling regime studied here, internal position-orientation coupling functions as a tunable phase-scattering mechanism that suppresses superdiffusion without restoring normal heat conduction. This identifies internal degrees of freedom as a route to modulating thermal conductivity in momentum-conserving lattices.

% =========================================
% Acknowledgments
% =========================================
\begin{acknowledgments}
This work was funded by the National Natural Science Foundation of China (Grants No.~12565006, No. 12265017 and No. 12247205), Yunnan Province Ten Thousand Talents Plan Young and Elite Talents Project and Yunnan Province Computational Physics and Applied Science and Technology Innovation Team.

Zhiwen Chen and Zhufei Xiao contributed equally to this work.
\end{acknowledgments}

% =========================================
% Appendices
% =========================================
\appendix

\begin{figure*}[t]
    \centering
    \includegraphics[width=\textwidth]{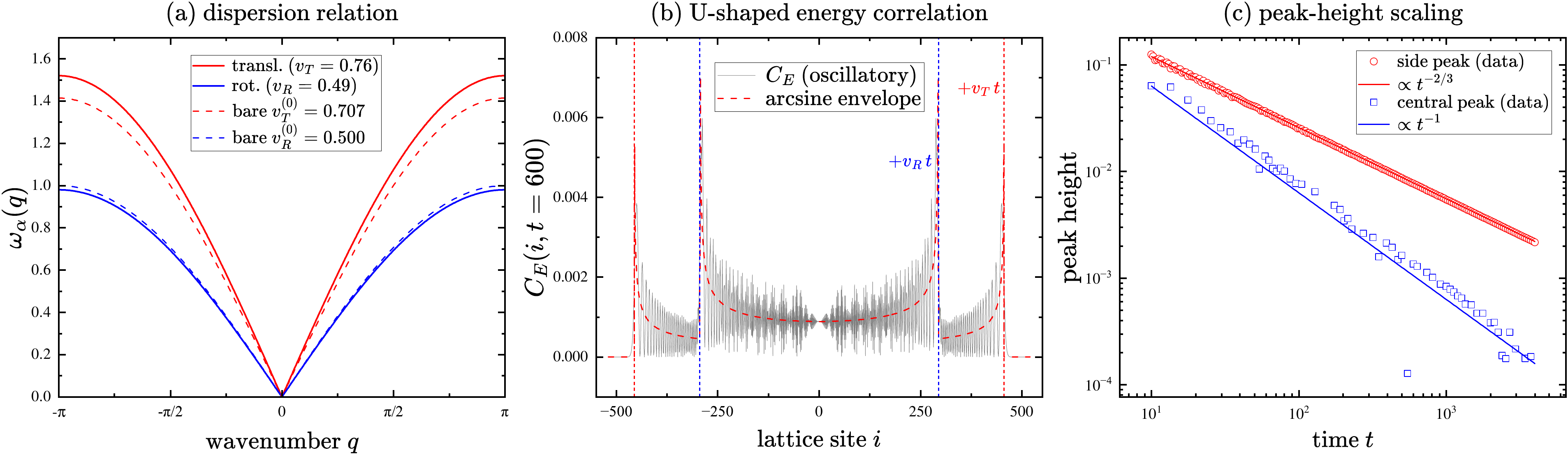}
    \caption{\label{fig:dispersion}
    (Color online) (a) Dispersion of the translational and rotational branches, $\omega_\alpha(q)=2v_\alpha|\sin(q/2)|$; the $q\to0$ slope gives the sound speed. Bare speeds ($0.707/0.500$) and mean-field speeds ($0.766/0.496$) are indicated; the mean-field values carry $\langle f\rangle$ and $J\langle U\rangle$ together with the finite-amplitude hardening, as set out in the text.
    (b) Oscillatory energy correlation $C_E(i,t)$ computed with the mean-field speeds; the arcsine envelope is the red dashed line. The nested double-U, the four wavefronts (outer $\pm v_{\text{trans}} t$, inner $\pm v_{\text{rot}} t$), and the interference fringes reproduce the morphology of Fig.~\ref{fig:energy_diff}(a).
    (c) Log-log decay of the peaks: central peak $\propto t^{-1}$ and side peaks $\propto t^{-2/3}$.}
\end{figure*}

\section{Mean-field dispersion and the U-shaped energy distribution}
\label{app:dispersion}

\textit{Dispersion.}---Expanding the potential of Eq.~(\ref{eq:potential}) about the ordered ground state $(\Delta x,\Delta\theta)=(0,0)$ with $\cos\Delta\theta\simeq1-\tfrac12\Delta\theta^2$, the bilinear coupling vanishes and the two sectors decouple at quadratic order,
\begin{equation}
  \Phi_{\text{har}} \simeq \tfrac12(1-J)(\Delta x)^2 + \tfrac12 V_0 J(\Delta\theta)^2,
\end{equation}
with bare harmonic stiffnesses $k_T=1-J$ and $k_R=V_0 J$. The bulk equations of motion take the discrete-divergence form of Eq.~(\ref{eq:eom_divergence}); in the harmonic limit the rotational equation reduces to $I\ddot\theta_i \simeq JV_0(\theta_{i+1}-2\theta_i+\theta_{i-1})$, a stable discrete wave equation with $c^2=JV_0/I>0$. Both branches obey
\begin{equation}
  \omega_\alpha(q) = 2 v_\alpha \left|\sin\tfrac{q}{2}\right|, \qquad \alpha=T,R,
\end{equation}
with bare speeds $v_{\text{trans}}^{(0)}=\sqrt{(1-J)/m}=0.707$ and $v_{\text{rot}}^{(0)}=\sqrt{V_0 J/I}=0.500$. Here $v_{\text{trans}}$ and $v_{\text{rot}}$ denote the two sector sound speeds, not to be confused with the velocity time series $v_T(t)\equiv\dot x$, $v_R(t)\equiv\dot\theta$ of Sec.~\ref{subsec:method}. At the low-temperature anchor the wavefront speeds are the mean-field values $v_{\text{trans}}\simeq0.766$ and $v_{\text{rot}}\simeq0.496$, the former carrying both the mean-field stiffness $\langle f\rangle=0.525$ and the finite-amplitude (quartic) hardening of the translational sector, the latter the orientational-order factor together with the thermally enlarged exchange $J\langle U\rangle$; these are single-component mean-field corrections, not a coupling-induced renormalization, and the functional form $\omega_\alpha\propto|\sin(q/2)|$ is unchanged [Fig.~\ref{fig:dispersion}(a)].

\textit{U-shaped profile.}---Following the quasi-particle-velocity approach of Ref.~\cite{Xiong2017}, a localized thermal pulse corresponds to a near-uniform distribution of wavenumbers over the Brillouin zone, each quasiparticle propagating ballistically at the group velocity $v_g(q)=v_\alpha\cos(q/2)\,\mathrm{sgn}(q)$. The single-branch velocity PDF is the arcsine law $h_\alpha(v)=[\pi\sqrt{v_\alpha^2-v^2}]^{-1}$ for $|v|<v_\alpha$, and ballistic rescaling gives $\rho_\alpha(i,t)=t^{-1}h_\alpha(i/t)$, which diverges integrably at the band-edge velocities $i=\pm v_\alpha t$. The total energy correlation is the energy-weighted (equal-weight) superposition $C_E(i,t)\simeq\sum_{\alpha=T,R}w_\alpha\rho_\alpha(i,t)$ with $w_T=w_R\simeq\tfrac12$. Because $v_{\text{trans}}>v_{\text{rot}}$, this is a nested double-U with four wavefronts: the outer pair at $\pm v_{\text{trans}} t$ and the inner pair at $\pm v_{\text{rot}} t$ [Fig.~\ref{fig:dispersion}(b)]. The arcsine law is the long-time smooth envelope; the full lattice density superposes Bessel-type interference oscillations beneath it, which are the fringes visible in Fig.~\ref{fig:energy_diff}(a).

\textit{Peak scaling.}---Lattice discreteness renders the peak heights finite. At the band edge $q\to\pi$ the group velocity vanishes and an Airy-function asymptotics applies, giving a wavefront (side-peak) height $H_{\text{side}}(t)\propto t^{-2/3}$ with width $\propto t^{1/3}$, while weight conservation gives a central peak $C_E(0,t)\propto t^{-1}$ [Fig.~\ref{fig:dispersion}(c)]. The pure-harmonic Airy decay $\gamma=2/3$ is an idealized limit; the measured exponents (Sec.~\ref{sec:lowT}) lie $\approx20$--$42\%$ above it. That offset is carried already by the stiffness-matched references, for which $\mathrm{Var}[f]\equiv0$: it is their own quartic anharmonicity, the same effect that places their MSD exponents below the ballistic value $2$. What the coupling adds is the residual gap to each reference, $\Delta\gamma_T$ and $\Delta\gamma_R$ of Sec.~\ref{sec:lowT}, and it is that gap alone that the stiffness fluctuation accounts for.

\section{Application of the scaling relation $\alpha=\beta-1$ in the coupled system}
\label{app:scaling}

\emph{Definitions.}---Throughout this Appendix we write
\begin{equation}
  A_{\alpha\gamma}(t_c)\equiv\int_0^{t_c}\!C_{\alpha\gamma}(\tau)\,d\tau ,
  \qquad C_{\alpha\gamma}(\tau)=\langle J_\alpha(t+\tau)J_\gamma(t)\rangle ,
  \label{eq:Adef}
\end{equation}
so that $A_{\alpha\gamma}$ is a \emph{truncated Green-Kubo integral} and not an equal-time correlation. The sector conductivities are $\kappa_{\alpha\gamma}=A_{\alpha\gamma}(t_c)/(k_BT^2N)$, with one and the same prefactor $1/(k_BT^2N)$ for every pair $(\alpha,\gamma)$; ratios of the $A$'s are therefore ratios of conductivities identically, and no assumption about the relative decay rates of $C_{TT}$ and $C_{RR}$ enters anywhere below.

\emph{Bound on the cross term.}---With the total current $J=J_T+J_R$ the conductivity decomposes as $\kappa=\kappa_{TT}+\kappa_{RR}+2\kappa_{TR}$, the cross term being the symmetrized combination $\kappa_{TR}\equiv[A_{TR}(t_c)+A_{RT}(t_c)]/(2k_BT^2N)$. The matrix of zero-frequency spectral densities $S_{\alpha\gamma}(\omega\!\to\!0)$ is positive semi-definite, whence $|\kappa_{TR}|\le\sqrt{\kappa_{TT}\kappa_{RR}}$. At finite $t_c$ this property is inherited by the estimator provided the integral is taken with a non-negative-definite lag window; we therefore evaluate it with the Bartlett (triangular) window, the same kernel used for the HAC intervals of Sec.~\ref{subsec:method}, for which the truncated matrix is positive semi-definite by construction, and we have verified that rectangular and Bartlett truncation leave $A_{RR}/A_{TT}$, and hence the bound, unchanged at the precision quoted. With $A_{TT}=485.93$ and $A_{RR}=2.13$ at $T=0.5$,
\begin{equation}
  \frac{|\kappa_{TR}|}{\kappa_{TT}}\;\le\;\sqrt{\frac{A_{RR}}{A_{TT}}}
  =\sqrt{4.383\times10^{-3}}=0.066 ,
  \label{eq:cross_bound}
\end{equation}
whereas the directly measured cross integral gives $|A_{TR}|/A_{TT}\approx10^{-4}$, nearly three orders of magnitude below the bound. (A heuristic estimate $|\kappa_{TR}|/\kappa_{TT}\sim C_{\text{global}}^{2}\sqrt{A_{RR}/A_{TT}}\sim4\times10^{-5}$ is consistent with the measurement but is not relied upon.)

\emph{The bound tightens with the observation window.}---The translational autocorrelation decays as $C_{TT}\sim\tau^{-\delta_J}$ with $\delta_J=0.5904$, so $A_{TT}(t_c)\propto t_c^{\,0.410}$ grows without saturating, while $C_{RR}$ is that of an overdamped oscillator with negligible memory and $A_{RR}(t_c)$ saturates already for $t_c\gtrsim10$. Hence $A_{RR}/A_{TT}\propto t_c^{-0.410}$ decreases monotonically in $t_c$: the bound is not an artifact of the truncation, and since $t_c\propto N$ it becomes tighter, not looser, as the system size is increased.

\emph{Order of the argument.}---The relation $\alpha=\beta-1$ is a statement about the \emph{total} conserved energy field: $\beta$ is the exponent of the second moment of $C_E$ and $\alpha$ that of the total conductivity $\kappa(N)$, and both are measured here as totals. No assumption that the relation may be decomposed channel by channel is therefore required. What does require justification is the identification of the total with the translational channel, $\kappa\simeq\kappa_{TT}$, and it is established by three measurements: the translational current carries $99.6\%$ of the truncated Green-Kubo integral ($A_{RR}/A_{TT}=4.383\times10^{-3}$), the cross term is bounded by $6.6\%$ and measured nearly three orders of magnitude below that bound, and the NEMD conductivity of the rotational sector carries no size dependence at all ($\alpha_R=0.006\pm0.007$). Accordingly the measured total-energy exponent of the coupled model is that of its translational channel, $\beta_E^{\text{CXY}}=1.422$, and $\beta_E^{\text{CXY}}-1\approx0.42$ matches the NEMD value $\alpha_T\approx0.42$ within error bars. The correspondence is established within the accessible (weak-coupling, decoupled-evolution) window of our simulations; we make no claim about the asymptotic regime.

% --- Bibliography (arXiv build) -------------------------------------------
% The .bbl generated by BibTeX is included directly so that the arXiv build
% does not depend on a BibTeX run (the previous submission stopped at the
% bibtex step because CXY.bib was not found in the build directory).
% CXY.bib is kept here as the master database.  After editing it, regenerate
% the .bbl locally with:  pdflatex manuscript; bibtex manuscript;
% pdflatex manuscript; pdflatex manuscript  and re-upload manuscript.bbl.
% (To return to the BibTeX route, replace the line below by \bibliography{CXY}.)
%\input{manuscript.bbl}
\bibliography{reference.bib}

\end{document}

\vspace*{\fill}
\begin{center}

{\Large \bfseries Supplemental Material\\[0.5em]
Coupling-induced suppression of superdiffusion and timescale separation\\[0.5em]
in the momentum-conserving compressible XY model\\[1.5em]}

{\large Zhiwen Chen,$^1$ Zhufei Xiao,$^{2,1}$ Tao Huang,$^{2,1}$ and Chunhua Zeng$^{2,1}$\\[0.5em]}

{\small $^1$\textit{Faculty of Science, Kunming University of Science and Technology, Kunming 650500, People's Republic of China}\\[0.2em]}
{\small $^2$\textit{Yunnan Key Laboratory of Complex Systems and Brain-Inspired Intelligence, Kunming University of Science and Technology, Kunming 650500, People's Republic of China}\\[0.5em]}

\begin{minipage}{0.95\textwidth}
\textbf{Contents.} S1, dynamical stability across the coupling range and validation of the
low-temperature Gaussian closure; S2, finite-size and finite-time diagnostics of the
energy-diffusion exponents, including the common numerical and statistical protocol used
throughout; S3, the wavefront peak-height decay $\gamma$ and the two channel gaps; S4, the
independent (equilibrium-fluctuation) extraction of the sound velocity and the velocity-deficit
law; S5, the full phase statistics of the cross-spectrum; S6, the control analysis of the
spectral asymmetry across the stiffness reversal; S7, the two-sector velocities along the
coupling scan; S8, the low-temperature heat-current autocorrelations; S9, the momentum and spin
companion data behind Fig.~6.

\textbf{Statistical conventions.} All exponents are reported as $95\%$ confidence intervals
(CIs); ordinary and weighted least-squares fits are denoted OLS and WLS, the latter weighted by
$\propto\mathrm{SNR}^2(t)$ with $\mathrm{SNR}(t)\equiv\mathrm{MSD}(t)/\mathrm{SEM}(t)$.
Significance is quoted as the ratio of a central value to the standard error implied by the
corresponding $95\%$ interval, that is, to its half-width divided by $1.96$. The conclusion the
paper rests on is the ordering of the exponents, preserved in every window--estimator combination
reported below; no claim rests on a single fitted value. The full protocol (ensemble,
independent unit, windows, the three interval estimators and the rule of taking the widest) is
defined once in Sec.~\ref{sm:exponents} and used unchanged in Secs.~\ref{sm:gamma},
\ref{sec:hcacf-lowT} and~\ref{sm:sec:S8}, which state only their departures from it.

\textbf{Sign of the peak-decay gaps.} This convention differs between the two temperatures. At
$T=0.025$ the gaps are written as coupled minus parent,
$\Delta\gamma_{T,R}=\gamma_{\text{CXY}}-\gamma_{\text{matched}}$ (Sec.~\ref{sm:gamma}); at
$T=0.5$ they are written as parent minus coupled,
$\Delta\gamma_{P}=\gamma_P^{\text{FPUT}}-\gamma_P^{\text{CXY-T}}$ and
$\Delta\gamma_{S}=\gamma_S^{\text{XY}}-\gamma_S^{\text{CXY-R}}$ (Sec.~\ref{sm:sec:S8}), because
the underlying shift reverses direction between the two regimes for the reason given in
Sec.~IV\,B of the main text. Each convention is chosen so that a positive gap means that the
coupling scatters more, and every table and figure states which difference it reports.
\end{minipage}

\end{center}
\vspace*{\fill}
\clearpage

\clearpage % ==============================================
\section{Dynamical stability across the coupling range, and the low-temperature closure}
\label{sm:stability}
% =====================================================================

\begin{figure}[htbp!]
  \centering
  \includegraphics[width=0.65\textwidth]{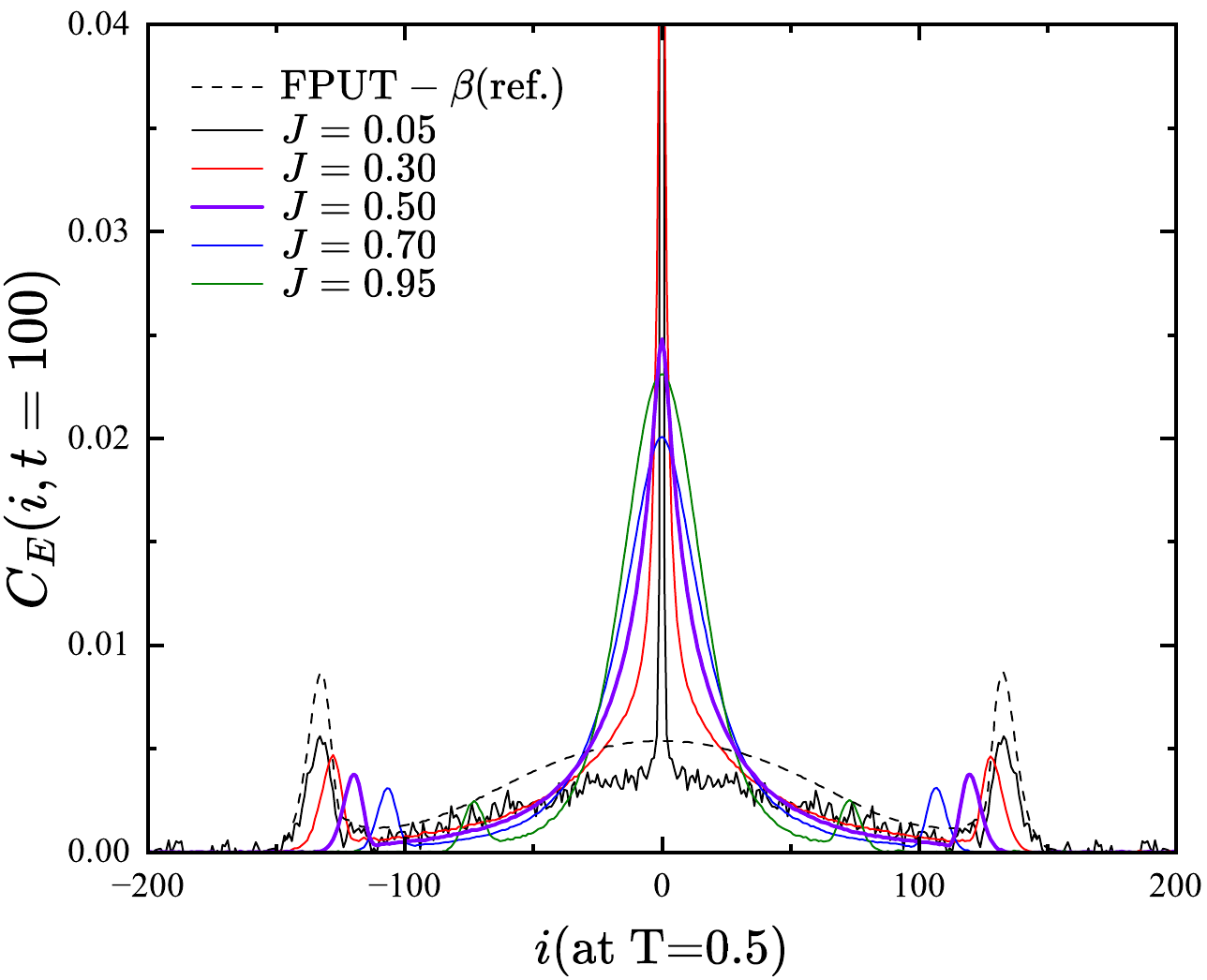}
  \caption{\label{figS:stability}
  Dynamical stability and smooth $J$-dependence of energy transport. Equilibrium energy-correlation
  profiles $C_E(i,t=100)$ at $T=0.5$ for $J=0.05,0.30,0.50,0.70,0.95$ inside the stable interval
  $0<J<1$ (energy density tuned per $J$); the pure FPUT-$\beta$ lattice (dashed) is shown for
  reference. The correlation remains bounded and normalized for all $J$, consistent with stability;
  as $J$ increases the energy spreading localizes.}
\end{figure}

The translational potential $\tfrac12(\Delta x)^2+\tfrac14(\Delta x)^4+V_0$ is multiplied by
$f=1-J\cos\Delta\theta$, whose minimum over all relative angles is $1-J$ (aligned bonds). For
$0<J<1$ the prefactor is strictly positive for every spin configuration, so the potential remains
confining and the dynamics stable; for $J\ge1$ aligned bonds acquire a non-positive stiffness and an
unbounded potential, triggering a dynamical instability. This configuration-based criterion holds at
all temperatures. The main text states only the resulting stable range $0<J<1$; the exclusion of
$J\ge1$ is argued here. To corroborate it numerically, we computed the equilibrium energy-correlation
profiles for $J=0.05,0.30,0.50,0.70,0.95$ at fixed $T=0.5$ (energy density tuned per $J$;
Fig.~\ref{figS:stability}). For all $J$ inside the stable interval the correlations remain bounded
and normalized, energy diffuses via fronts of finite velocity, and no runaway is observed; the
profile morphology evolves smoothly, the sound peaks localizing as the translational stiffness
$1-J$ softens with increasing $J$.

\subsection{Validity of the Gaussian closure at $T=0.025$}
\label{sm:closure}

Equation~(10) of the main text obtains the low-temperature stiffness noise from two steps: the
small-libration truncation $f-\langle f\rangle\simeq\tfrac{J}{2}\bigl(\Delta\theta^{2}
-\langle\Delta\theta^{2}\rangle\bigr)$, and the Gaussian closure
$\mathrm{Var}[\Delta\theta^{2}]=2\langle\Delta\theta^{2}\rangle^{2}$. Both are controlled by the single
parameter $\sigma^{2}\equiv\langle\Delta\theta^{2}\rangle=T/(V_0J)$, which equals $0.1$ at the
low-temperature anchor ($T=0.025$, $J=0.5$, $V_0=0.5$), i.e.\ $\Delta\theta\sim0.3$~rad. Keeping the
closure but \emph{not} the truncation, the Gaussian averages of the untruncated factor are available
in closed form,
\begin{equation}
  \mathrm{Var}[\cos\Delta\theta]=\frac{1+e^{-2\sigma^{2}}}{2}-e^{-\sigma^{2}},
  \qquad
  \langle\cos\Delta\theta\rangle=e^{-\sigma^{2}/2},
  \label{eq:closure_exact}
\end{equation}
and reduce for $\sigma^{2}\to0$ to $\mathrm{Var}[f]=J^{2}\sigma^{4}/2=T^{2}/2V_0^{2}=2T^{2}$, which is
Eq.~(10).

At $\sigma^{2}=0.1$ the three determinations of the stiffness noise are
$\mathrm{Var}[f]=J^{2}\,\mathrm{Var}[\cos\Delta\theta]=1.13\times10^{-3}$ from
Eq.~(\ref{eq:closure_exact}), $1.25\times10^{-3}$ from the truncated law $2T^{2}$, and
$1.22\times10^{-3}$ measured. The first moment checks independently:
$\langle\cos\Delta\theta\rangle=e^{-\sigma^{2}/2}=0.951$ against the measured $0.95$, which is the
value quoted in Sec.~III\,A of the main text.

One point should be stated plainly rather than left to be inferred. The truncated law agrees with the
measurement to $2.4\%$ while the untruncated closed form differs from it by $8\%$, so the closer
agreement of the \emph{less} complete expression is not evidence of a better approximation: it is a
partial cancellation between the quartic term that the truncation discards and the non-Gaussian
corrections that the closure discards. The accuracy of the closure at this temperature should
therefore be taken as $\approx8\%$, not $2.4\%$. Nothing in the low-temperature conclusion depends on
this margin: $\mathrm{Var}[f]$ enters as the amplitude of a scattering rate whose role is qualitative
(Sec.~III\,B of the main text), while the result the paper rests on is the ordering of the exponents
established in Sec.~\ref{sm:exponents}.

\clearpage
% =====================================================================
\section{Finite-size and finite-time analysis of the energy-diffusion exponents}
\label{sm:exponents}
% =====================================================================

We rebuilt the entire energy-diffusion exponent analysis at both temperatures with a single,
common protocol: larger systems, an SNR gate that defines the high-confidence fitting window,
local-slope diagnostics, fit-window and estimator (OLS/WLS) sensitivity, and $95\%$ CIs
throughout. For the primary window at each temperature the exponents additionally carry the two
autocorrelation-consistent intervals used for the peak-height decay exponent $\gamma$ in
Sec.~\ref{sm:gamma} (Newey--West HAC and a block bootstrap), so that $\beta$ and $\gamma$ are
reported to one and the same error standard. We report \emph{finite-time effective} exponents as
the main result and relegate any asymptotic extrapolation to a sign-consistency check only.

\emph{Common numerical and statistical protocol.}---The following applies to this section and,
unchanged, to Secs.~\ref{sm:gamma}, \ref{sec:hcacf-lowT} and~\ref{sm:sec:S8}; those sections
state only where they depart from it. (i)~\emph{Ensemble.} All energy, momentum and spin
correlation data, at both temperatures, come from ensembles of $350$ independent trajectories per
model; each trajectory is thermalized for $1.0\times10^{7}$ steps at $\Delta t=0.005$, after which
the correlations are accumulated over $1.2\times10^{7}$ sampling events taken every $120$ steps.
The \emph{trajectory} is the independent unit: successive time origins within one run are
strongly dependent and are not counted as independent samples. (ii)~\emph{Point errors.}
$\mathrm{SEM}(t)$ is the standard error of the observable over that ensemble, obtained by
leave-one-trajectory-out (jackknife) resampling; every interval reported below as obtained from
the trajectory ensemble is the corresponding $95\%$ interval. (iii)~\emph{Fits.} Exponents are
extracted by $\log$--$\log$ linear regression, with OLS as the reference estimator and WLS
(weights $\propto\mathrm{SNR}^2$) as a robustness check; local slopes are centred finite
differences of $\log$ against $\log t$ over a logarithmic window $W=11$, optionally
Savitzky--Golay smoothed. (iv)~\emph{Interval on a fitted exponent.} Three estimators are used:
the regression standard error, a Newey--West HAC standard error (Bartlett kernel, automatic lag
$L=\lfloor 4(n/100)^{2/9}\rfloor$), and a block bootstrap in $\log t$ ($12$ contiguous blocks,
$8000$ resamples of the fit residuals at fixed design matrix); every significance statement about
an exponent obtained from a correlation fit uses the widest of the three.
(v)~\emph{Exceptions.} The velocity spectra ($600$ trajectories), the Green-Kubo correlations and
the tail exponent $\delta_J$ ($250$ trajectories) and the NEMD conductivity exponents
$\alpha_T,\alpha_R$ (single steady-state trajectory per size, regression standard errors only)
come from the separate data sets specified in Sec.~II\,B of the main text.

\emph{What the window scan does, and does not, establish.}---Every fitting window used below
obeys $v_{\max}t_{\max}<N/2$, so inside it no boundary reflection has occurred and the
correlation function is that of the infinite chain up to statistical noise; the residual
systematic uncertainty is therefore finite-time, not finite-size. For the two ballistically
spreading channels the box size and the accessible window are moreover locked together by that
same inequality and are not independent controls: at $N=1501$, for instance, $v_{\text{FPUT}}
\approx1.31$ places the boundary at $t\approx570$, so the window $t\in[200,1000]$ used at
$N=8001$ does not exist in the smaller cell. A same-window size comparison is therefore confined
to the shorter interval that both cells admit, $t\in[200,500]$, and is not available on the
primary window; the restriction is one on the window, not on the observable. What can be varied independently, at fixed and sufficiently large $N$, is
the window itself, together with the estimator and the smoothing parameters; those are the
scans reported here. Statistical
resolution does depend on $N$ through the number of independent sites, and the enlargement was
made for that reason, so that the CXY local slope remains statistically reliable across the whole
fitting window (Sec.~\ref{sm:highT}).

\subsection{Low temperature ($T=0.025$, $N=12001$)}
\label{sm:lowT}

\begin{figure}[htbp!]
  \centering
  \includegraphics[width=0.65\textwidth]{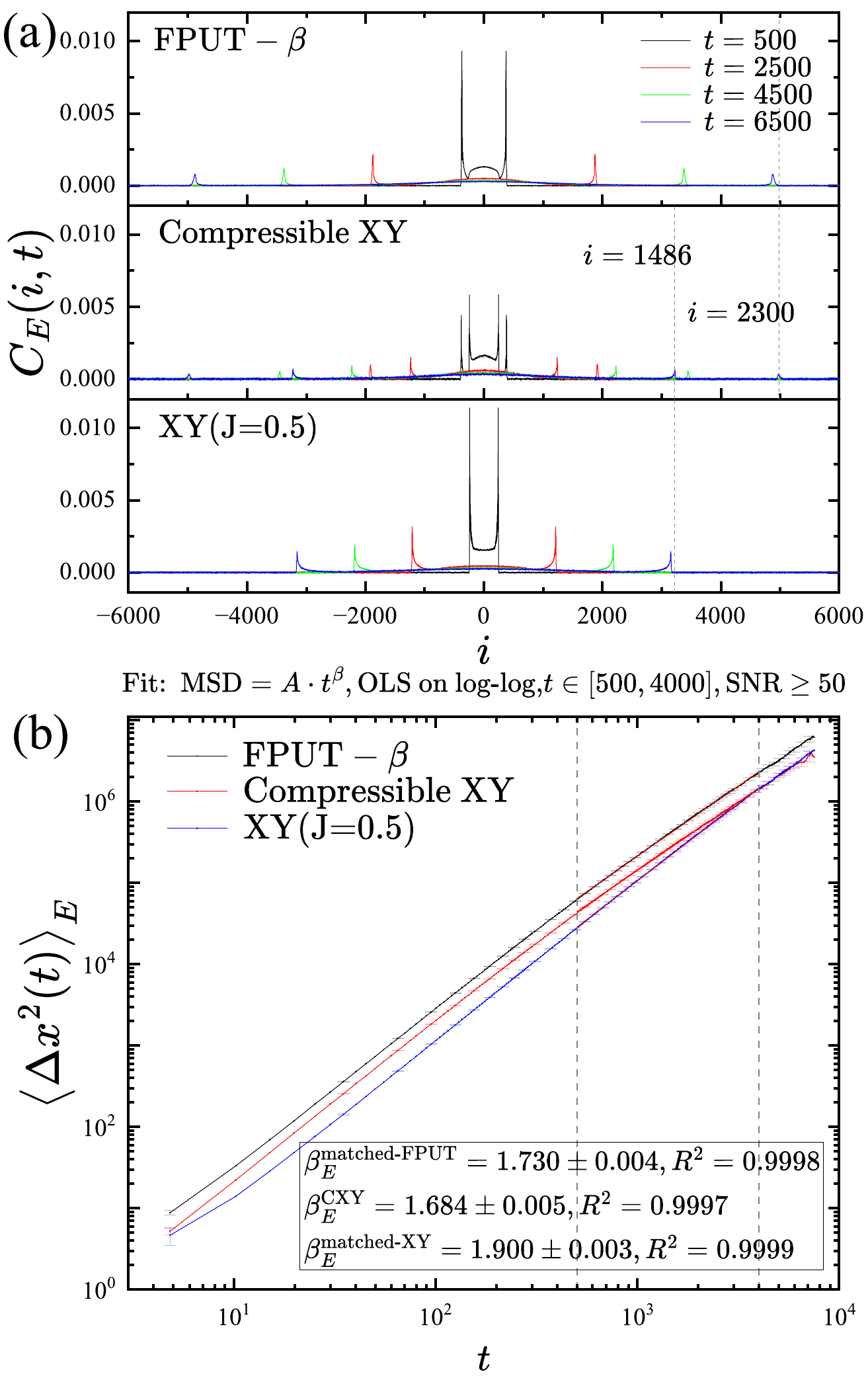}
  \caption{\label{figS:lowT_msd}
  (a)~Energy-diffusion cross-sections $C_E(i,t)$ at $T=0.025$ ($N=12001$) for representative times.
  (b)~MSD on log--log axes with the high-confidence fit window $t\in[500,4000]$ (SNR$\,\ge50$).
  OLS over this window yields $\beta_E^{\text{matched-FPUT}}=1.730\pm0.004$, $\beta_E^{\text{CXY}}=1.684\pm0.005$,
  $\beta_E^{\text{matched-XY}}=1.900\pm0.003$ ($R^2\ge0.9997$). Error bars are $95\%$ confidence intervals obtained from the trajectory ensemble; for legibility one bar is drawn at every fifth point.}
\end{figure}

\begin{figure}[htbp!]
  \centering
  \includegraphics[width=0.6\textwidth]{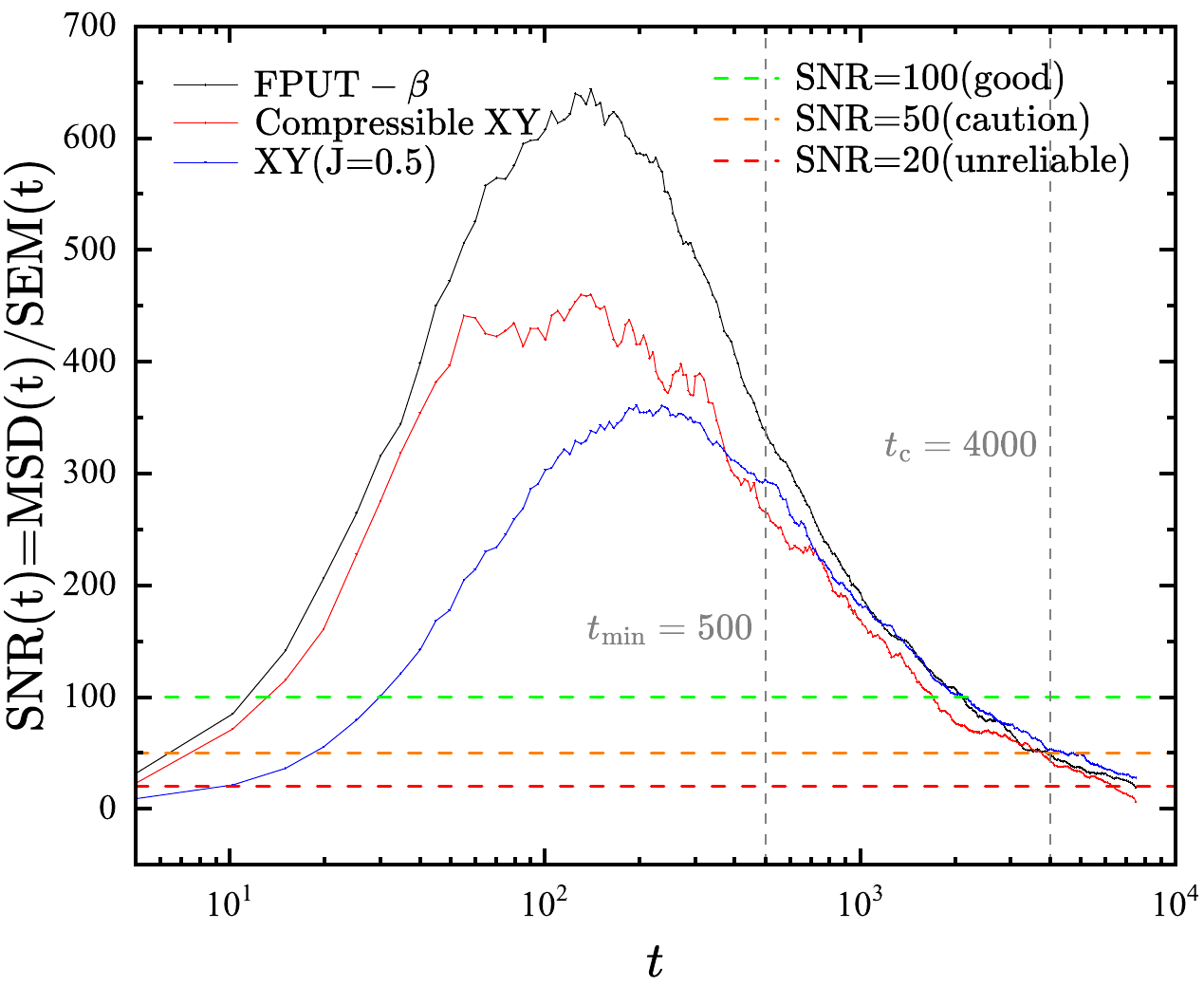}
  \caption{\label{figS:lowT_snr}
  SNR diagnostic $\mathrm{SNR}(t)=\mathrm{MSD}(t)/\mathrm{SEM}(t)$ vs.\ time at $T=0.025$, with
  reference lines at $100$ (good), $50$ (caution), $20$ (unreliable). Within $t\in[500,4000]$,
  $\mathrm{SNR}\gtrsim50$ for all three models; the curves cross $50$ near $t_c\approx4000$ (CXY
  first, XY last), so the fit is restricted to this window.}
\end{figure}

An SNR diagnostic $\mathrm{SNR}(t)=\mathrm{MSD}(t)/\mathrm{SEM}(t)$ defines a high-confidence
window $t\in[500,4000]$ (Figs.~\ref{figS:lowT_msd},~\ref{figS:lowT_snr}). The two reference chains here are the stiffness-matched, frozen-degree-of-freedom parents of the main text (matched-FPUT, $\Phi=(1-J)U$; matched-XY, $\Phi=V_0[1-J\cos\Delta\theta]$), whence the superscripts. OLS over this window gives
\begin{equation}
\begin{gathered}
  \beta_E^{\text{matched-FPUT}}=1.730\pm0.004,\quad
  \beta_E^{\text{CXY}}=1.684\pm0.005,\\
  \beta_E^{\text{matched-XY}}=1.900\pm0.003 \quad (R^2\ge0.9997),
\end{gathered}
\end{equation}
with a suppression gap $\Delta\beta=\beta_E^{\text{matched-FPUT}}-\beta_E^{\text{CXY}}=+0.046\pm0.006$
(regression CI; the autocorrelation-consistent intervals are $\pm0.016$ and $\pm0.021$, see below).

\begin{figure}[htbp!]
  \centering
  \includegraphics[width=0.6\textwidth]{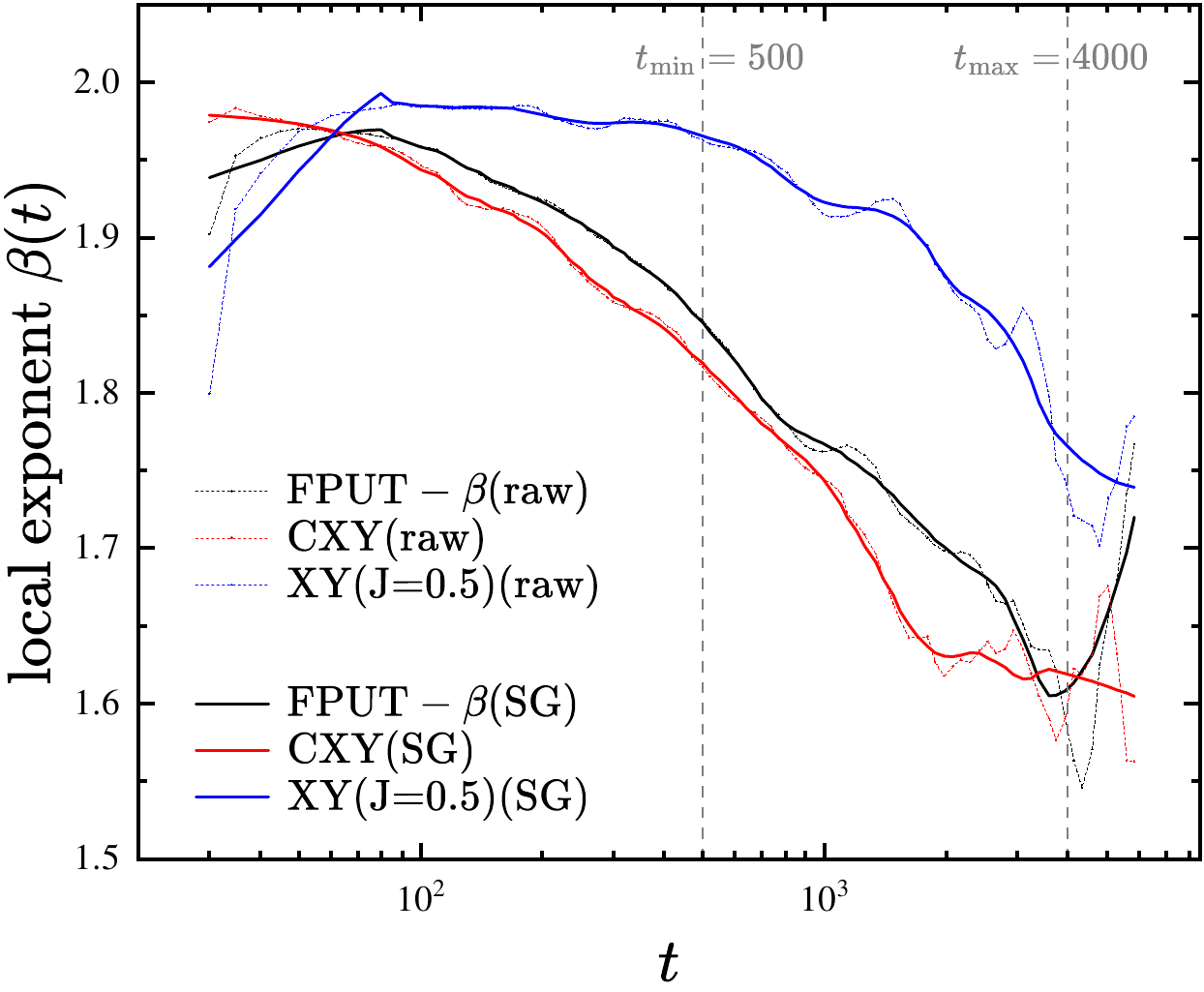}
  \caption{\label{figS:lowT_localslope}
  Local slope $\beta(t)$ at $T=0.025$: raw centred-difference (faint) and Savitzky--Golay
  smoothed ($W=11$, bold). Dashed lines mark the window $[500,4000]$. All three $\beta(t)$ decline
  slowly rather than plateau, yet $\beta_E^{\text{CXY}}(t)<\beta_E^{\text{matched-FPUT}}(t)<\beta_E^{\text{matched-XY}}(t)$
  holds across the whole window. All exponents quoted in this work are obtained by OLS or WLS
  regression on the unsmoothed data; the smoothed curve is drawn for display only, and its bias
  on the window mean is $\le0.003$ (Table~\ref{tabS:dataproc}).}
\end{figure}

\begin{figure}[htbp!]
  \centering
  \includegraphics[width=1.0\textwidth]{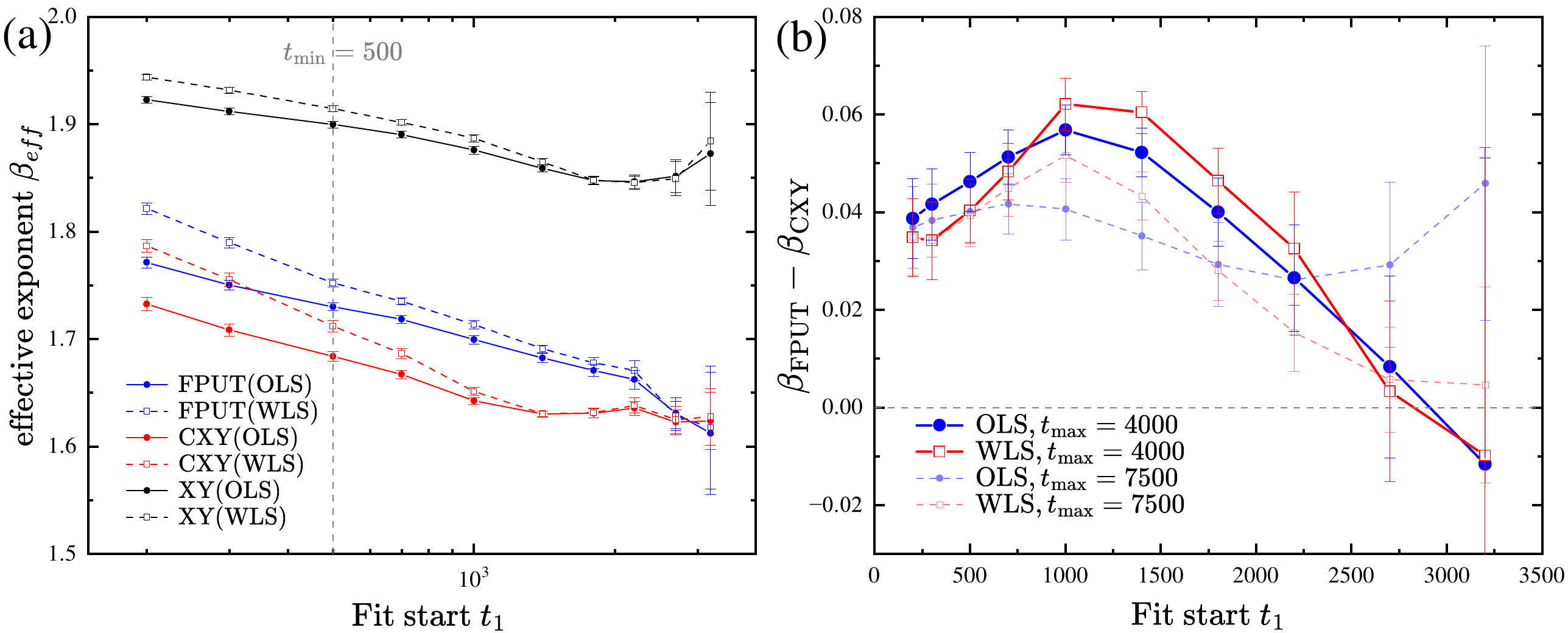}
  \caption{\label{figS:lowT_fitstart}
  (a)~Effective exponent $\beta_{\text{eff}}$ vs.\ fit-start $t_1$ (fixed $t_{\max}=4000$), OLS
  (solid) and WLS (dashed). The absolute exponents drift monotonically with $t_1$ (the projection
  of the $\beta(t)$ decline). (b)~$95\%$ CI of $\Delta\beta$, four curves (OLS/WLS $\times\,t_{\max}=4000/7500$).
  $\Delta\beta>0$ throughout the reliable range; for $t_1\gtrsim2700$ the CI diverges from data scarcity.}
\end{figure}

The local-slope $\beta(t)=\mathrm d[\log\mathrm{MSD}]/\mathrm d[\log t]$ shows the slow monotonic
decline characteristic of one-dimensional anomalous transport rather than a flat plateau
(Fig.~\ref{figS:lowT_localslope}). Across the entire window, for all fit-start points
and both weighting schemes (Fig.~\ref{figS:lowT_fitstart}), the hierarchy
$\beta_E^{\text{CXY}}<\beta_E^{\text{matched-FPUT}}<\beta_E^{\text{matched-XY}}$ and the positive gap $\Delta\beta>0$ are
preserved (Table~\ref{tabS:lowT}). The two $t_{\max}$ choices in Fig.~\ref{figS:lowT_fitstart}(b)
give opposite trends for the absolute drift of $\Delta\beta$, so we make no claim about its
asymptotic \emph{magnitude}; only its \emph{sign} is robust.

\begin{table}[htbp!]
  \centering
  \caption{\label{tabS:lowT}
  Effective energy-diffusion exponents at $T=0.025$ ($N=12001$). Direct finite-time measurements are
  separated from the asymptotic, model-dependent extrapolation. Errors are $95\%$ CIs.}
  \begin{ruledtabular}
  \begin{tabular}{lcccc}
  Estimator \& window & $\beta_E^{\text{matched-FPUT}}$ & $\beta_E^{\text{CXY}}$ & $\beta_E^{\text{matched-XY}}$ & $\Delta\beta$ \\
  \hline
  \multicolumn{5}{l}{\textit{Direct (effective $\beta$, finite-time)}}\\
  OLS $[500,4000]$\,$^{a}$  & $1.730\pm0.004$ & $1.684\pm0.005$ & $1.900\pm0.003$ & $+0.046\pm0.006$ \\
  OLS $[1000,4000]$         & $1.699\pm0.004$ & $1.642\pm0.003$ & $1.876\pm0.004$ & $+0.057\pm0.005$ \\
  OLS $[1400,4000]$         & $1.682\pm0.004$ & $1.630\pm0.003$ & $1.859\pm0.003$ & $+0.052\pm0.005$ \\
  WLS $[1000,4000]$\,$^{b}$ & $1.714\pm0.004$ & $1.651\pm0.004$ & $1.887\pm0.004$ & $+0.062\pm0.005$ \\
  $\langle\beta_{\text{raw}}(t)\rangle$ $[1000,4000]$\,$^{c}$ & $1.697\pm0.049$ & $1.649\pm0.048$ & $1.869\pm0.043$ & $+0.048\pm0.069$ \\
  \hline
  \multicolumn{5}{l}{\textit{Autocorrelation-consistent $95\%$ CIs of the reference OLS fit $[500,4000]$}}\\
  Newey--West HAC\,$^{d}$   & $\pm0.010$ & $\pm0.012$ & $\pm0.008$ & $\pm0.016$ \\
  Block bootstrap\,$^{e}$   & $\pm0.013$ & $\pm0.017$ & $\pm0.011$ & $\pm0.021$ \\
  \hline
  \multicolumn{5}{l}{\textit{Asymptotic (model-dependent)}}\\
  $1/\sqrt{t}$ extrap.\ $[500,2500]$\,$^{f}$ & $1.566\pm0.012$ & $1.438\pm0.023$ & $1.790\pm0.020$ & $+0.128\pm0.026$ \\
  \end{tabular}
  \end{ruledtabular}
  \begin{flushleft}\footnotesize
  $^{a}$Main-text effective values; all OLS fits give $R^2>0.9997$, CIs from regression standard errors.\\
  $^{b}$Weighted least squares, weights $\propto\mathrm{SNR}^2(t)$; agreement with OLS within mutual CIs.\\
  $^{c}$Arithmetic mean of raw (unsmoothed) local slopes; CIs from non-overlapping block means (block size $8$),
  wider than the regression CIs but enveloping the OLS/WLS central values.\\
  $^{d}$Newey--West HAC standard error of the reference OLS fit (Bartlett kernel, automatic lag
  $L=\lfloor4(n/100)^{2/9}\rfloor=4$), the interval used for $\gamma$ in Sec.~\ref{sm:gamma}.\\
  $^{e}$Block bootstrap of the same fit: $12$ contiguous blocks in $\log t$, $8000$ resamples of the
  fit residuals with the design held fixed. Gap CIs in the last column are combined in quadrature
  from the two channels, as in Table~\ref{tabS:gamma}.\\
  $^{f}$Extrapolation assuming $\beta(t)\simeq\beta_\infty+A/\sqrt{t}$; alternative forms give a form-dependent
  spread (Table~\ref{tabS:extrap}); used only as a sign check.
  \end{flushleft}
\end{table}

\emph{Autocorrelation-consistent uncertainties.}---The output grid is dense compared with the
correlation time of the residuals: it adds resolution but no new independent trajectories, so
successive residuals of the log--log fit are correlated and the regression CI is optimistic, exactly
as for the peak-height decay exponent (Sec.~\ref{sm:gamma}). We therefore recomputed the reference
fit with the two intervals used there, a Newey--West HAC standard error and a block bootstrap
(last two rows of Table~\ref{tabS:lowT}), which are $2.6$--$2.7\times$ and $3.5$--$3.6\times$ wider
than the regression CI. The suppression gap survives both, $\Delta\beta=+0.046\pm0.016$ (HAC) and
$\pm0.021$ (bootstrap), i.e.\ positive at $5.7\sigma$ and $4.2\sigma$, and the widest interval also
separates the remaining pair of the ordering
($\beta_E^{\text{matched-XY}}-\beta_E^{\text{matched-FPUT}}=+0.170\pm0.017$). Every significance statement about $\beta$
is taken from the widest of the three intervals. The $\langle\beta_{\text{raw}}\rangle$ row of
Table~\ref{tabS:lowT} is wider still because it estimates a different quantity, the window mean of a
centred finite-difference local slope, whose point-to-point variance the differencing inflates; it is
kept as the smoothing-free consistency check and not as the interval on the regression estimator.

\begin{figure}[htbp!]
  \centering
  \includegraphics[width=0.6\textwidth]{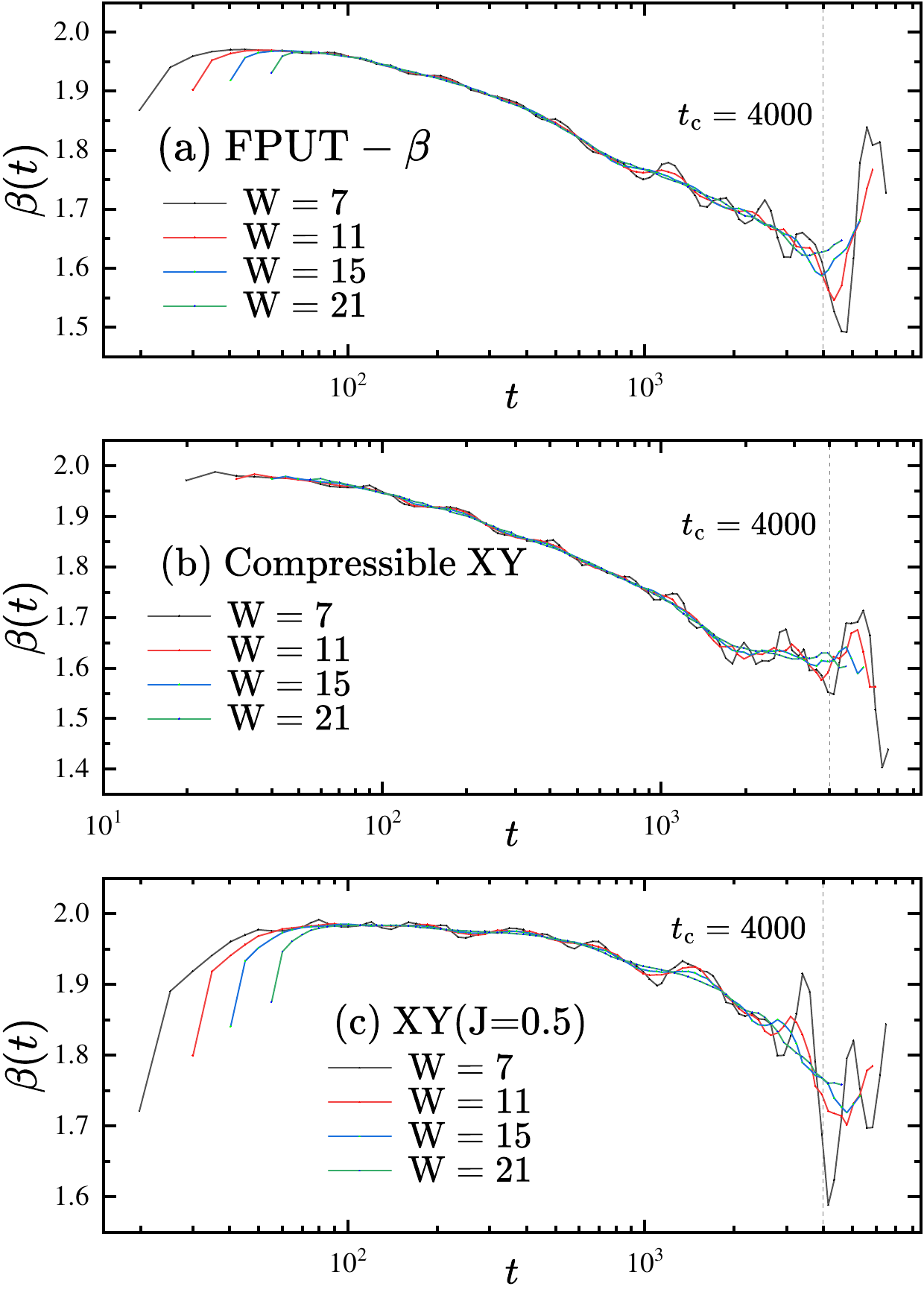}
  \caption{\label{figS:lowT_W}
  Low-$T$ local slope $\beta(t)$ for finite-difference widths $W=7,11,15,21$ (top to bottom:
  FPUT-$\beta$, CXY, XY). Window width does not alter the trend or the window mean
  (spread $\le0.007$ on $[1000,4000]$).}
\end{figure}

\begin{figure}[htbp!]
  \centering
  \includegraphics[width=1.0\textwidth]{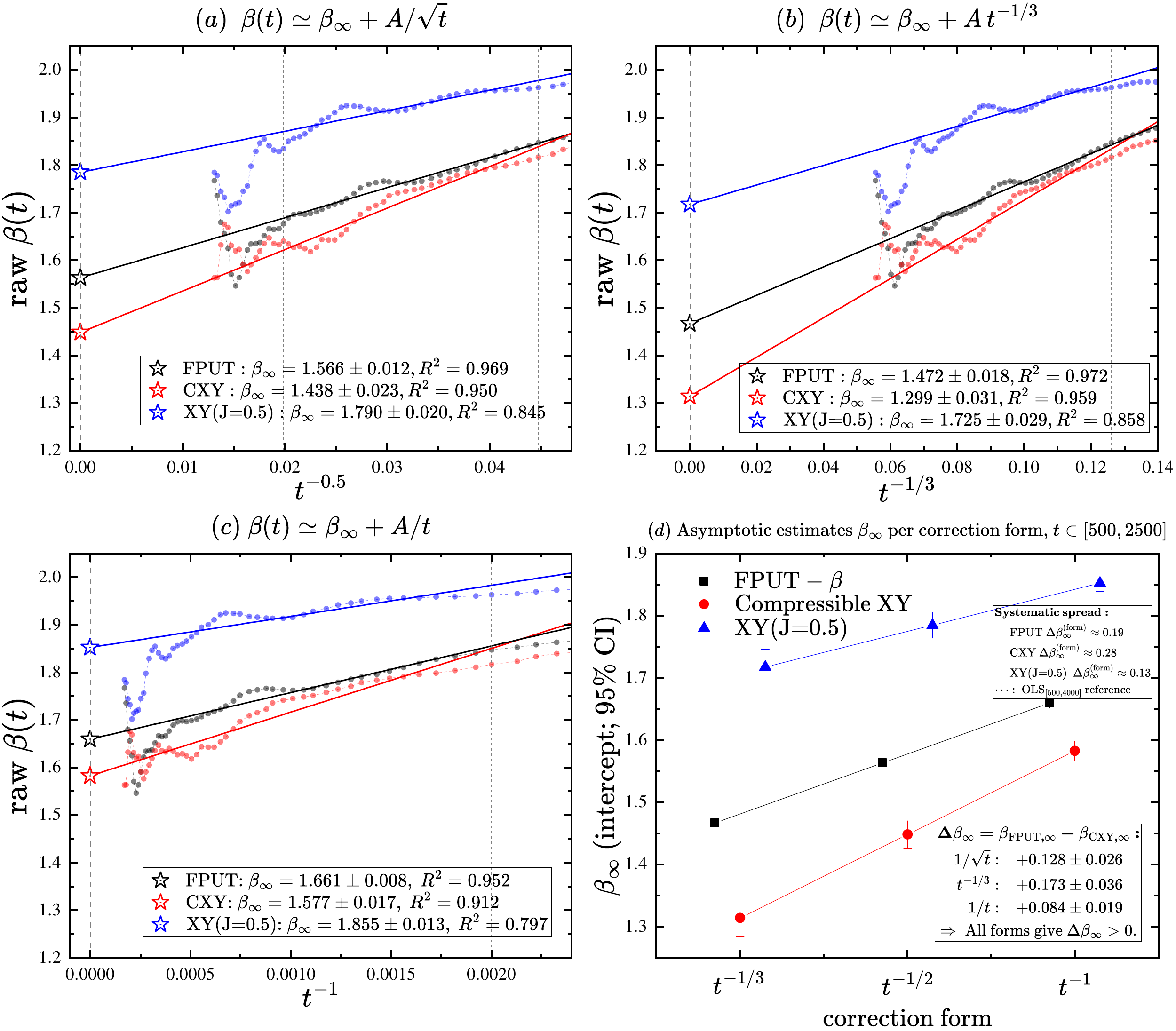}
  \caption{\label{figS:lowT_extrap}
  Low-$T$ asymptotic extrapolation and its systematic uncertainty. (a)--(c)~Regression of
  $\beta(t)$ on $t^{-1/2}$, $t^{-1/3}$, $t^{-1}$; intercepts give $\beta_\infty$.
  (d)~All forms give $\Delta\beta_\infty>0$ but with a $\approx0.13$--$0.28$ spread, so the
  extrapolation serves only as a sign check.}
\end{figure}

\paragraph{Data-processing robustness.}
Varying the Savitzky--Golay width or the finite-difference window changes the exponents by
$\le0.007$, far below the statistical CIs (Fig.~\ref{figS:lowT_W}, Table~\ref{tabS:dataproc}).
The asymptotic intercept from three correction forms ($1/\sqrt{t}$, $t^{-1/3}$, $1/t$) gives a
positive gap in all cases but with a form-dependent spread of $\approx0.13$--$0.28$ in the
absolute value (Fig.~\ref{figS:lowT_extrap}, Table~\ref{tabS:extrap}); this is exactly why we
treat the extrapolation as a sign check only.

\begin{table}[htbp!]
  \centering
  \caption{\label{tabS:dataproc}
  Smoothing and finite-difference robustness of the low-$T$ window-mean local slope
  $\langle\beta\rangle$ over $t\in[1000,4000]$. \emph{Top:} raw vs.\ Savitzky--Golay ($W=11$),
  bias $\le0.003$. \emph{Bottom:} finite-difference window $W=7,11,15,21$, spread $\le0.007$.}
  \begin{ruledtabular}
  \begin{tabular}{lcccc}
  Quantity & FPUT & CXY & XY & \\
  \hline
  $\langle\beta_{\text{raw}}\rangle$ & $1.6972$ & $1.6493$ & $1.8688$ & \\
  $\langle\beta_{\text{SG}}\rangle$  & $1.6942$ & $1.6513$ & $1.8673$ & \\
  $\langle\beta_{\text{SG}}\rangle-\langle\beta_{\text{raw}}\rangle$ & $-0.0030$ & $+0.0020$ & $-0.0015$ & \\
  \hline
  Model & $W=7$ & $W=11$ & $W=15$ & $W=21$ \\
  \hline
  FPUT & $1.6996$ & $1.6972$ & $1.6948$ & $1.6955$ \\
  CXY  & $1.6494$ & $1.6493$ & $1.6511$ & $1.6536$ \\
  XY   & $1.8720$ & $1.8688$ & $1.8673$ & $1.8656$ \\
  \end{tabular}
  \end{ruledtabular}
\end{table}

\begin{table}[htbp!]
  \centering
  \caption{\label{tabS:extrap}
  Systematic uncertainty of the low-$T$ asymptotic extrapolation ($t\in[500,2500]$). All three
  correction forms give $\Delta\beta_\infty>0$; the absolute intercepts differ by $\approx0.13$--$0.28$,
  so the extrapolation serves only as a sign-consistency check.}
  \begin{ruledtabular}
  \begin{tabular}{lccccc}
  Correction form & $\beta_{\text{FPUT},\infty}$ & $\beta_{\text{CXY},\infty}$ & $\beta_{\text{XY},\infty}$ & $\Delta\beta_\infty$ & $\langle R^2\rangle$ \\
  \hline
  $1/\sqrt{t}$ & $1.566\pm0.012$ & $1.438\pm0.023$ & $1.790\pm0.020$ & $+0.128\pm0.026$ & $0.92$ \\
  $t^{-1/3}$   & $1.472\pm0.018$ & $1.299\pm0.031$ & $1.725\pm0.029$ & $+0.173\pm0.036$ & $0.93$ \\
  $1/t$        & $1.661\pm0.008$ & $1.577\pm0.017$ & $1.855\pm0.013$ & $+0.084\pm0.019$ & $0.89$ \\
  OLS $[500,4000]$ (ref.) & $1.730\pm0.004$ & $1.684\pm0.005$ & $1.900\pm0.003$ & $+0.046\pm0.006$ & $>0.9997$ \\
  \end{tabular}
  \end{ruledtabular}
\end{table}

\subsection{High temperature ($T=0.5$, $N=8001$ for FPUT-$\beta$ and CXY, $N=1501$ for pure XY)}
\label{sm:highT}

\begin{figure}[htbp!]
  \centering
  \includegraphics[width=0.65\textwidth]{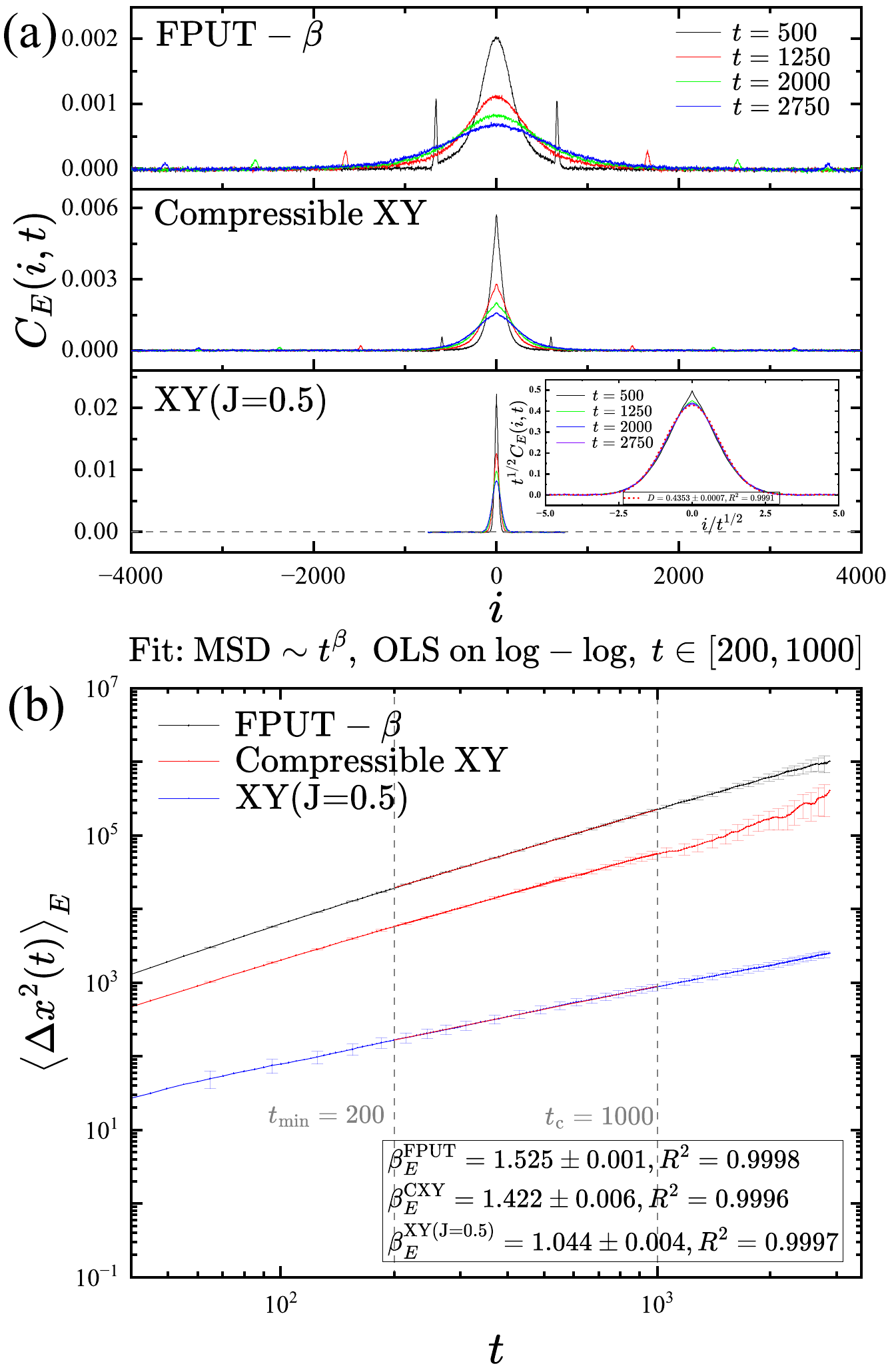}
  \caption{\label{figS:highT_msd}
  (a)~Long-time energy diffusion at $T=0.5$: spatiotemporal profiles $C_E(i,t)$ for FPUT-$\beta$ and CXY ($N=8001$) and for pure XY ($N=1501$) up to $t=2750$; the dashed line in the lower panel marks $C_E=0$ outside the XY cell. Inset (pure XY): the rescaled distribution
  $t^{1/2}C_E(i,t)$ vs.\ $i/t^{1/2}$ collapses onto a Gaussian master curve at late times
  ($t\ge1250$), with $D=0.4353\pm0.0007$ ($R^2=0.9991$); the early-time deviation ($t=500$)
  is the transient sub-diffusive crossover. (b)~MSD on log--log axes; OLS over $t\in[200,1000]$. Error bars are $95\%$ confidence intervals obtained from the trajectory ensemble; for legibility one bar is drawn at every fifth point.}
\end{figure}

\begin{figure}[htbp!]
  \centering
  \includegraphics[width=0.6\textwidth]{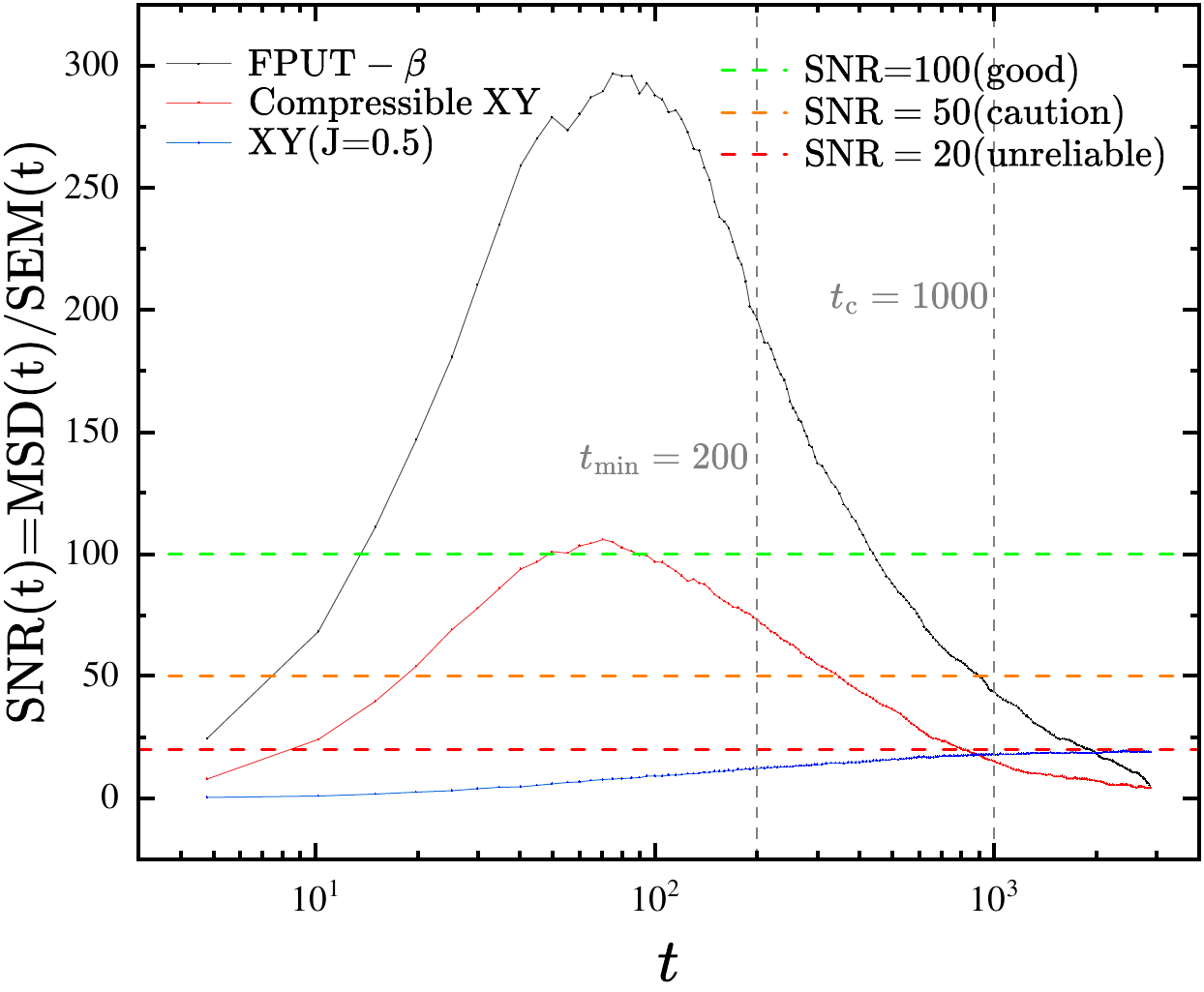}
  \caption{\label{figS:highT_snr}
  High-$T$ SNR diagnostic with reference lines at $100,50,20$ and markers at $t_{\min}=200$,
  $t_c=1000$. The channels are anti-aligned in SNR; since no common $\mathrm{SNR}\ge50$ window
  exists, the fitting window is set instead by the reliability of the CXY local slope.}
\end{figure}

\emph{(i)~Why there is no common SNR threshold here.}---The high-temperature channels are
\emph{anti-aligned} in SNR: the superdiffusive channels (FPUT, CXY) peak early ($t\approx70$) and
then decay as their near-ballistic fronts disperse, while the diffusive pure-XY channel maintains
a persistently low, broad SNR ($\lesssim19$) because its energy spreads slowly and the
$i^2$-weighted MSD amplifies the noisy tails
(Figs.~\ref{figS:highT_msd},~\ref{figS:highT_snr}). No common $\mathrm{SNR}\ge50$ window
therefore exists across all three models, and the low-temperature gate cannot simply be carried
over. We keep the same SNR reference thresholds for cross-temperature consistency, but they are
not what binds here.

\begin{figure}[htbp!]
  \centering
  \includegraphics[width=0.6\textwidth]{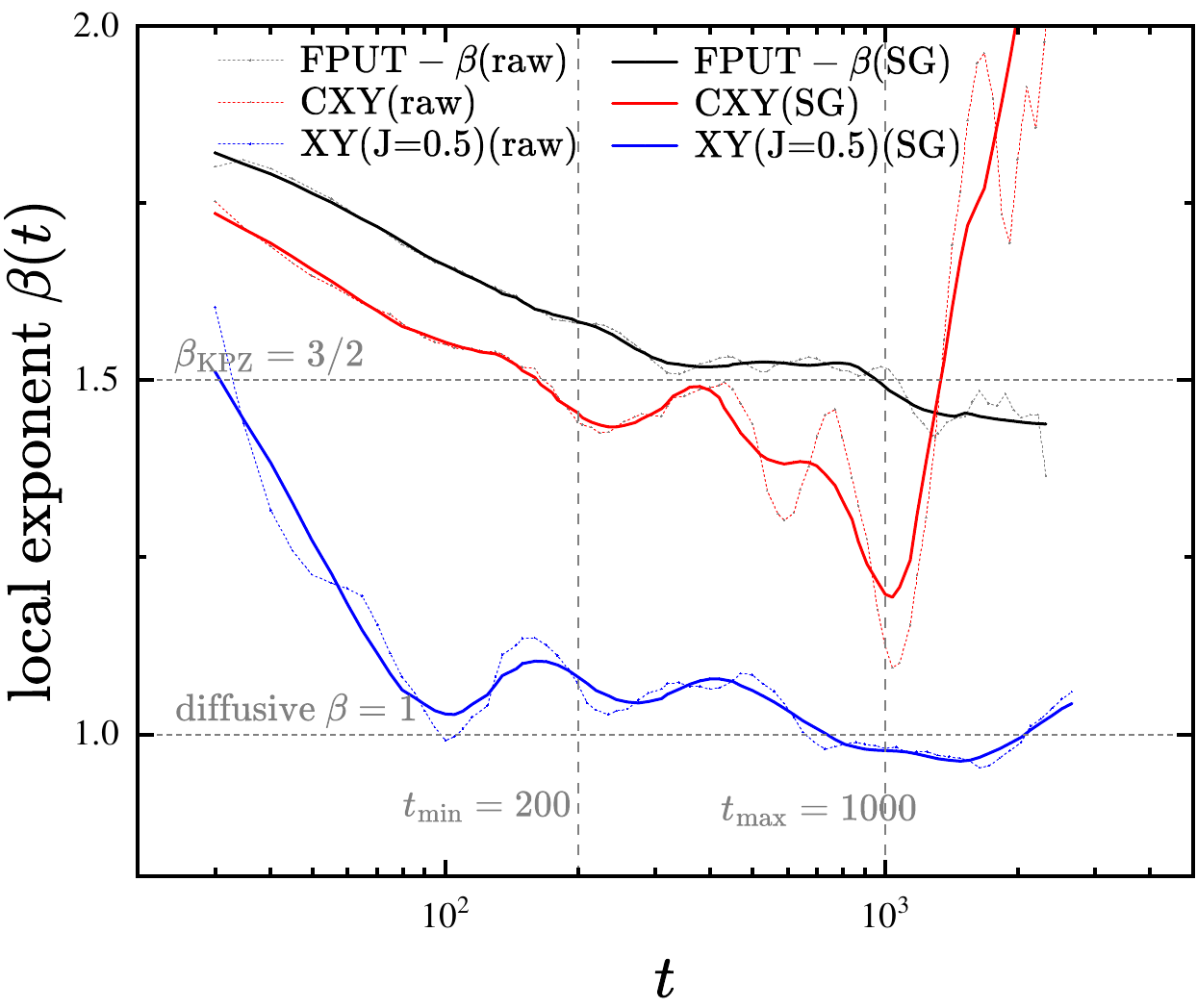}
  \caption{\label{figS:highT_localslope}
  High-$T$ local slope $\beta(t)$ ($N=8001$ for FPUT-$\beta$ and CXY, $N=1501$ for pure XY): raw centred-difference (faint) and Savitzky--Golay
  smoothed ($W=11$, bold). Dotted horizontal lines: $3/2$ (the MSD exponent of the even-potential,
  zero-pressure class, to which the FPUT-$\beta$ reference belongs; the generic class gives $4/3$)
  and the diffusive limit $1$. Dashed verticals: the window $[200,1000]$. FPUT forms an extended
  quasi-plateau near $1.5$ over $t\approx300$--$1000$; CXY is stable until $t\approx1000$, after
  which the differenced slope is no longer resolved, which fixes the upper limit; XY sits near the diffusive value $1$. The
  plateau is visible in the raw centred difference as well as in the smoothed curve; all
  exponents quoted in this work are obtained by OLS or WLS regression on the unsmoothed data,
  and the smoothed curve is drawn for display only (Table~\ref{tabS:dataproc}).}
\end{figure}

\emph{(ii)~What sets the upper edge instead.}---The binding constraint is the statistical
reliability of the CXY local slope: $\beta_E^{\text{CXY}}(t)$ is stable until $t\approx1000$,
after which the differenced slope loses resolution
(Figs.~\ref{figS:highT_localslope},~\ref{figS:highT_W}). This is a property of the
\emph{differenced} estimator and not a loss of reliability of the MSD itself. At later times the
wave packet has broadened over an increasing number of sites, the $i^{2}$ weight in the second
moment amplifies the noise they carry, and the signal-to-noise ratio of the MSD falls; the local
slope, being a differenced quantity, is the most noise-sensitive estimator used here, so the
upturn of $\beta(t)$ beyond $t\approx1100$ signals degraded data quality at those times rather
than a feature of the dynamics. The integrated fits over the same range, which average over the
window instead of differencing across it, remain smooth.

\emph{(iii)~Boundary check.}---The window sits safely inside the finite-size boundary:
$v_{\text{FPUT}}\approx1.31$ with half-system $N/2=4000$ places boundary reflections at
$t\gtrsim3050$ for the two ballistic models, and at $t=1100$ the fastest front has reached only
$v_{\text{FPUT}}t\approx1440$. The pure XY packet, being purely diffusive, never approaches the
boundary of its own $N=1501$ cell within the window. The upper edge is thus set by statistics and
broadening, not by the boundary.

\emph{(iv)~The window adopted.}---We use the primary window $t\in[200,1000]$, which clears the
ballistic transient ($t\gtrsim200$), truncates just before the CXY local slope ceases to be a
reliable diagnostic ($t\approx1100$), and is the most statistically well-conditioned candidate
($R^2=0.99955$ for CXY).

OLS over this window yields
\begin{align}
  &\beta_E^{\text{FPUT}}=1.525\pm0.001,\quad
   \beta_E^{\text{CXY}}=1.422\pm0.006,\notag\\
  &\beta_E^{\text{XY}}=1.044\pm0.004 \quad (R^2\ge0.9996),\\
  &\Delta\beta=\beta_E^{\text{FPUT}}-\beta_E^{\text{CXY}}=+0.103\pm0.007,\notag\\
  &\beta_E^{\text{CXY}}-\beta_E^{\text{XY}}=+0.378\pm0.008 .
\end{align}
The autocorrelation-consistent intervals defined at low temperature apply here unchanged (last two
rows of Table~\ref{tabS:highT}); they are $1.6$--$2.4\times$ (HAC) and $2.2$--$2.5\times$ (bootstrap)
wider than the regression CIs, and both gaps stay far from zero:
$\Delta\beta=+0.103\pm0.011$ (HAC) and $\pm0.016$ (bootstrap), i.e.\ $18.8\sigma$ and $12.6\sigma$,
and $\beta_E^{\text{CXY}}-\beta_E^{\text{XY}}=+0.378\pm0.019$ at worst. The gap is therefore not an
artifact of the optimistic regression interval at either temperature.

\begin{figure}[htbp!]
  \centering
  \includegraphics[width=1.0\textwidth]{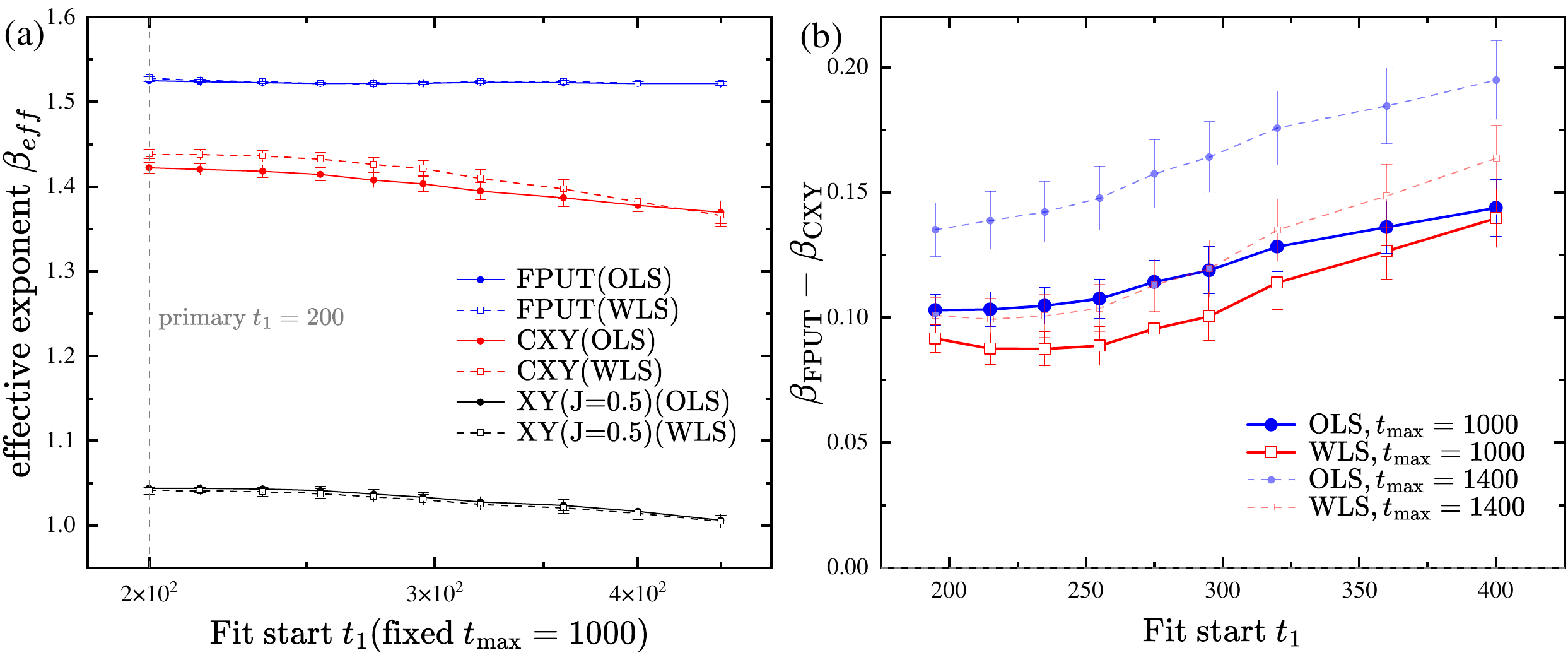}
  \caption{\label{figS:highT_fitstart}
  (a)~Effective exponent $\beta_{\text{eff}}$ vs.\ fit-start $t_1$ (fixed $t_{\max}=1000$), OLS and
  WLS. The components lock at $\beta_E^{\text{FPUT}}\approx1.525$, $\beta_E^{\text{CXY}}\approx1.42$,
  $\beta_E^{\text{XY}}\approx1.04$. (b)~Suppression gap $\Delta\beta$ vs.\ $t_1$ across four schemes;
  $\Delta\beta>0$ throughout, and the more aggressive $t_{\max}=1400$ widens the gap.}
\end{figure}

\begin{figure}[htbp!]
  \centering
  \includegraphics[width=0.48\textwidth]{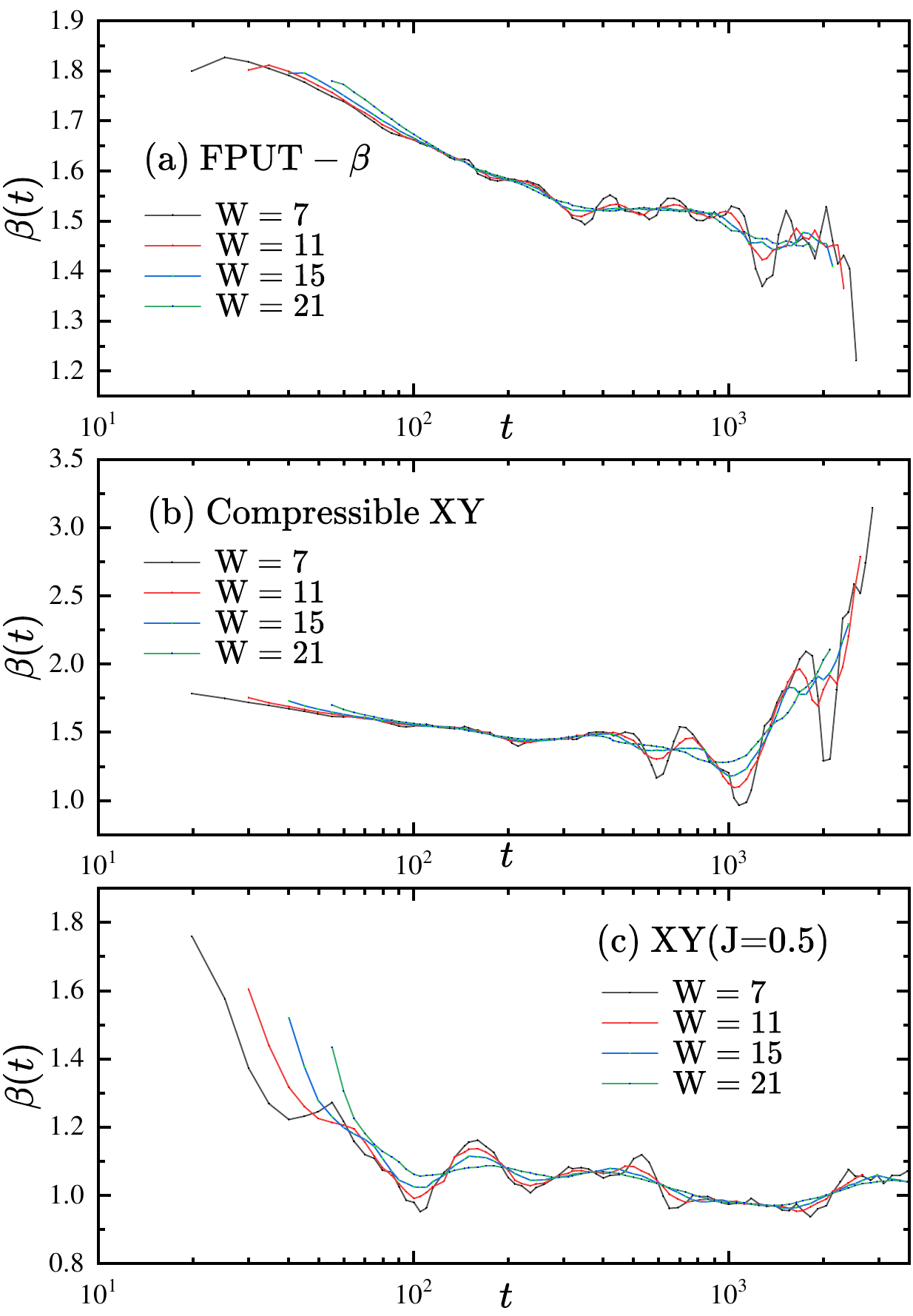}
  \caption{\label{figS:highT_W}
  High-$T$ local slopes $\beta(t)$ for $W=7,11,15,21$ (top to bottom: FPUT-$\beta$, CXY, XY).
  Within the $[200,1000]$ window the four curves are virtually indistinguishable; the CXY
  divergence begins exactly at the upper window edge, independently corroborating the chosen cutoff.}
\end{figure}

We read the local-slope diagnostic as positive evidence: the FPUT $\beta(t)$ stabilizes on an
extended quasi-plateau near $1.5$ over $t\approx300$--$1000$ before its slow late-stage decline
(Fig.~\ref{figS:highT_localslope}). The plateau sits at the prediction of the class to which the
reference chain belongs, an even-potential chain at zero pressure, for which nonlinear fluctuating
hydrodynamics gives $\beta=3/2$ and $\alpha=1/2$; the class assignment and the two scaling
relations behind it are set out once in Sec.~IV\,A of the main
text. We describe the slow late drift as a pre-asymptotic quasi-plateau
and avoid the term ``metastable.'' Across all fit-start points and
both estimators (Fig.~\ref{figS:highT_fitstart}), the hierarchy
$\beta_E^{\text{XY}}<\beta_E^{\text{CXY}}<\beta_E^{\text{FPUT}}$ and a strictly positive gap are
preserved (Table~\ref{tabS:highT}); the more aggressive windows make the gap
\emph{larger}, not smaller ($t_{\max}=1200$ and $1500$ in Table~\ref{tabS:highT},
$t_{\max}=1400$ in Fig.~\ref{figS:highT_fitstart}).

\begin{table}[htbp!]
  \centering
  \caption{\label{tabS:highT}
  Effective energy-diffusion exponents at $T=0.5$ ($N=8001$ for FPUT-$\beta$ and CXY, $N=1501$ for pure XY). The hierarchy
  $\beta_E^{\text{XY}}<\beta_E^{\text{CXY}}<\beta_E^{\text{FPUT}}$ and a strictly positive gap hold for
  every estimator and window tested. Errors are $95\%$ CIs. The last two rows give the
  autocorrelation-consistent intervals of the reference OLS fit, obtained with the protocol of
  Table~\ref{tabS:lowT} (Newey--West HAC, Bartlett kernel, automatic lag $L=3$ here; block bootstrap
  with $12$ contiguous blocks in $\log t$ and $8000$ resamples; gap CIs in quadrature).}
  \begin{ruledtabular}
  \begin{tabular}{lcccc}
  Estimator / window & $\beta_E^{\text{FPUT}}$ & $\beta_E^{\text{CXY}}$ & $\beta_E^{\text{XY}}$ & $\Delta\beta$ \\
  \hline
  OLS $[200,1000]$ (main)         & $1.525\pm0.001$ & $1.422\pm0.006$ & $1.044\pm0.004$ & $+0.103\pm0.007$ \\
  OLS $[200,800]$ (conservative)  & $1.527\pm0.002$ & $1.434\pm0.008$ & $1.055\pm0.004$ & $+0.093\pm0.008$ \\
  OLS $[200,1200]$                & $1.524\pm0.001$ & $1.400\pm0.010$ & $1.037\pm0.004$ & $+0.124\pm0.010$ \\
  OLS $[200,1500]$                & $1.515\pm0.003$ & $1.380\pm0.010$ & $1.028\pm0.004$ & $+0.135\pm0.010$ \\
  WLS $[200,1000]$ ($\propto\mathrm{SNR}^2$) & $1.528\pm0.002$ & $1.439\pm0.006$ & $1.041\pm0.004$ & $+0.089\pm0.006$ \\
  \hline
  \multicolumn{5}{l}{\textit{Autocorrelation-consistent $95\%$ CIs of the reference OLS fit $[200,1000]$}}\\
  Newey--West HAC  & $\pm0.003$ & $\pm0.010$ & $\pm0.007$ & $\pm0.011$ \\
  Block bootstrap  & $\pm0.003$ & $\pm0.016$ & $\pm0.010$ & $\pm0.016$ \\
  \end{tabular}
  \end{ruledtabular}
\end{table}

The CXY channel remains non-diffusive ($\beta_E^{\text{CXY}}\approx1.42$, gap
$\beta_E^{\text{CXY}}-\beta_E^{\text{XY}}\approx+0.38$) across every window. A smaller cell ($N=1501$), with the correspondingly shorter
window it admits, gives $\beta_E^{\text{FPUT}}\approx1.47$,
$\beta_E^{\text{CXY}}\approx1.40$ and $\beta_E^{\text{XY}}\approx0.99$: the ordering is
the same, but the two sets are not a controlled size comparison, since the larger
cell also lengthens the usable window. For the pure XY chain the box is unchanged
at $N=1501$, its diffusive packet never reaching the boundary, so for that
chain the difference between the two sets comes from the fitting window alone.

\clearpage % ==============================================
\section{Wavefront peak-height decay and the channel gaps}
\label{sm:gamma}
% =====================================================================

\begin{figure}[htbp!]
  \centering
  \includegraphics[width=0.6\textwidth]{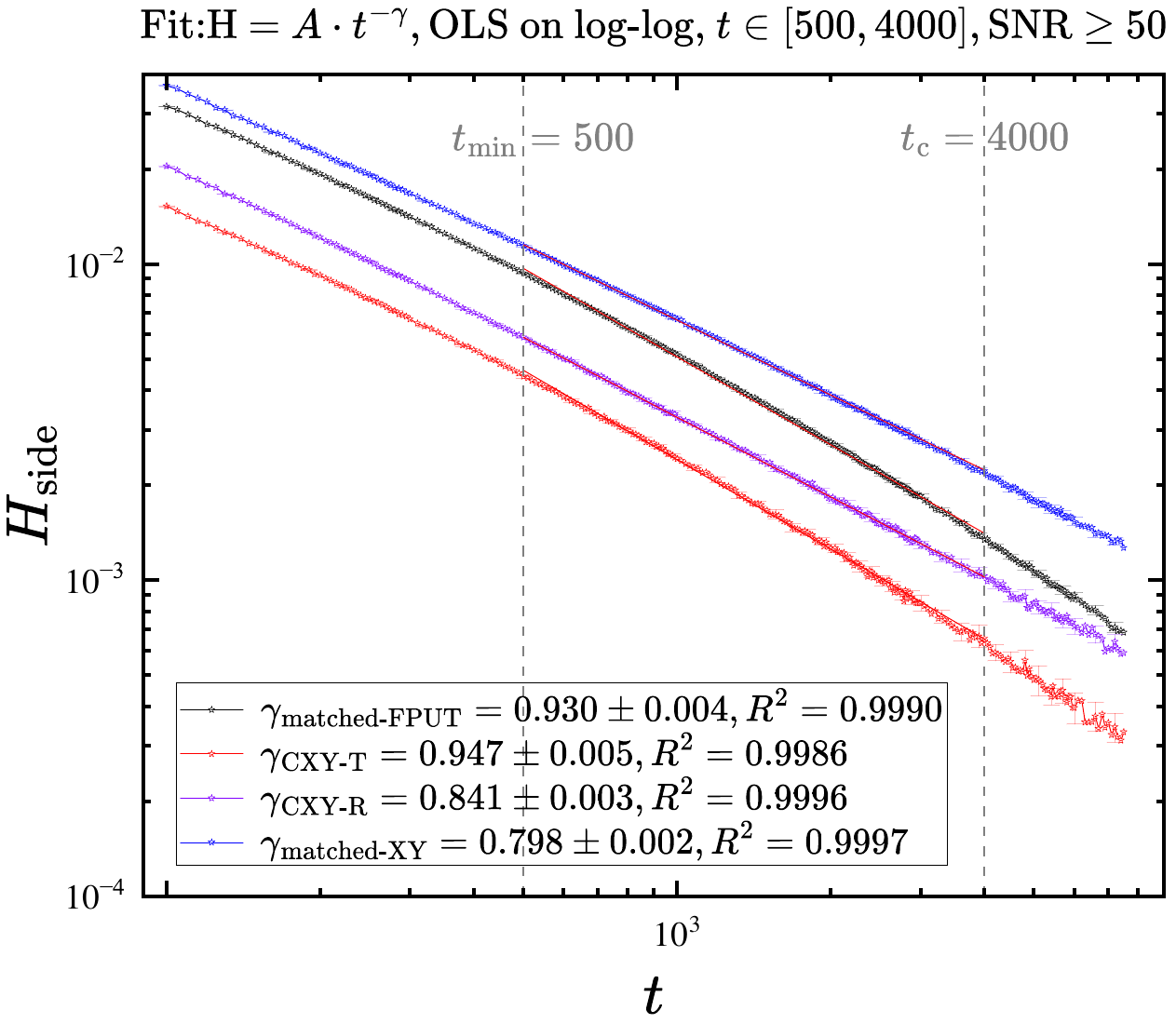}
  \caption{\label{figS:gamma}
  Wavefront peak-height decay $H_{\text{side}}(t)\sim t^{-\gamma}$ on log--log axes for the four
  channels on their common dense time grid (OLS over $t\in[500,4000]$, the SNR-gated window of
  Sec.~\ref{sm:exponents}; data averaged over the left and right fronts, $350$ trajectories per
  model). Both sectors of the coupled system decay faster than their matched parents,
  $\gamma_{\text{CXY-T}}=0.947\pm0.005$ vs $\gamma_{\text{matched-FPUT}}=0.930\pm0.004$ and
  $\gamma_{\text{CXY-R}}=0.841\pm0.003$ vs $\gamma_{\text{matched-XY}}=0.798\pm0.002$ ($95\%$
  regression CIs; Table~\ref{tabS:gamma} lists the autocorrelation-consistent intervals). Error bars are $95\%$ confidence intervals obtained from the trajectory ensemble; for legibility one bar is drawn at every fifth point.}
\end{figure}

To separate direct measurement from interpretation we introduce a second, independent dynamical
observable: the wavefront peak-height decay $H_{\text{side}}(t)\sim t^{-\gamma}$, analyzed with the
\emph{same} protocol as $\beta$ ($T=0.025$, $N=12001$, the SNR-gated window $t\in[500,4000]$ of
Sec.~\ref{sm:exponents}, symmetric averaging of the two fronts, full fit-window and estimator
sensitivity). Whereas $\beta$ quantifies the overall spreading rate, $\gamma$ characterizes the
effective scattering strength of the propagating carriers; the two probe distinct features of the
correlation function. The extracted values are listed in Table~\ref{tabS:gamma}
(Fig.~\ref{figS:gamma}).

\emph{Common dense time grid.}---The ensemble, the point-error definition and the three
interval estimators are those of Sec.~\ref{sm:exponents}; the one departure is the output grid.
All four channels are recorded on a single common, dense time grid ($305$ output times, $171$ of
them inside the fitting window). This matters for the gaps rather than for the individual
exponents. Because a gap is a difference of
two fitted exponents, unequal time sampling of the two channels would give the reference exponent an
uneven leverage in $\log t$ and place its fitting nodes off those of CXY; every gap quoted below is a
difference of two fits performed over exactly the same set of times. The peak-height signal-to-noise ratio $H/\mathrm{SEM}$ inside the window is
$\ge82$ (matched-FPUT), $\ge24$ (CXY-T), $\ge41$ (CXY-R) and $\ge54$ (matched-XY), with medians
$244$, $76$, $104$ and $186$.

\begin{table}[htbp!]
  \centering
  \caption{\label{tabS:gamma}
  Wavefront peak-height decay exponent $\gamma$ at $T=0.025$ ($N=12001$, common dense time grid,
  $171$ points in the window $t\in[500,4000]$, $350$ trajectories per model). OLS is the reference
  estimator; WLS uses weights $\propto\mathrm{SNR}^2$. Three $95\%$ CIs are quoted: from the
  regression standard error (the convention used elsewhere in this work), from a Newey--West HAC
  standard error (Bartlett kernel, automatic lag $L=4$), and from a block bootstrap ($12$ contiguous
  blocks in $\log t$, $8000$ resamples). The last two account for the autocorrelation of the
  residuals on the dense grid. In both sectors the coupled CXY front decays faster than its
  frozen-degree-of-freedom (stiffness-matched) parent. The two gaps are differences of the
  coupled and the matched channel, $\Delta\gamma_T\equiv\gamma_{\text{CXY-T}}-
  \gamma_{\text{matched-FPUT}}$ and $\Delta\gamma_R\equiv\gamma_{\text{CXY-R}}-
  \gamma_{\text{matched-XY}}$; the high-temperature tables
  (Table~\ref{sm:tab:S8_gamma}) use the opposite order, parent minus coupled, because the shift
  itself reverses direction (Sec.~IV\,B of the main text).}
  \begin{ruledtabular}
  \begin{tabular}{lcccccc}
  Channel & $\gamma_{\text{OLS}}$ & CI$_{\text{reg}}$ & CI$_{\text{HAC}}$ & CI$_{\text{blk}}$ & $R^2$ & $\gamma_{\text{WLS}}$ \\
  \hline
  matched-FPUT (translational reference)     & $0.930$  & $\pm0.004$ & $\pm0.012$ & $\pm0.024$ & $0.9990$ & $0.907$  \\
  CXY translational front                    & $0.947$  & $\pm0.005$ & $\pm0.012$ & $\pm0.024$ & $0.9986$ & $0.918$  \\
  CXY rotational front                       & $0.841$  & $\pm0.003$ & $\pm0.004$ & $\pm0.005$ & $0.9996$ & $0.836$  \\
  matched-XY (rotational reference)          & $0.798$  & $\pm0.002$ & $\pm0.004$ & $\pm0.009$ & $0.9997$ & $0.789$  \\
  \hline
  $\Delta\gamma_T$ (CXY-T $-$ matched-FPUT)  & $+0.017$ & $\pm0.007$ & $\pm0.017$ & $\pm0.034$ &          & $+0.011$ \\
  $\Delta\gamma_R$ (CXY-R $-$ matched-XY)    & $+0.044$ & $\pm0.003$ & $\pm0.006$ & $\pm0.010$ &          & $+0.047$ \\
  \end{tabular}
  \end{ruledtabular}
\end{table}

\emph{Uncertainties.}---The dense grid adds resolution but no new independent trajectories, so
successive residuals of the log--log fit are strongly autocorrelated and the regression CI is
optimistic. The two autocorrelation-consistent intervals of Table~\ref{tabS:gamma} are $3$--$6\times$ wider than the regression CI in the two translational channels, where $\gamma(t)$ is still drifting upward inside the window, and only $1.3$--$2.2\times$ wider in the two rotational channels. All
significance statements below use the wider intervals. The same two intervals are reported for
$\beta$ in Tables~\ref{tabS:lowT} and~\ref{tabS:highT}, where they leave both gaps significant; here
they leave $\Delta\gamma_T$ marginal, and we say so.

\begin{figure}[htbp!]
  \centering
  \includegraphics[width=0.6\textwidth]{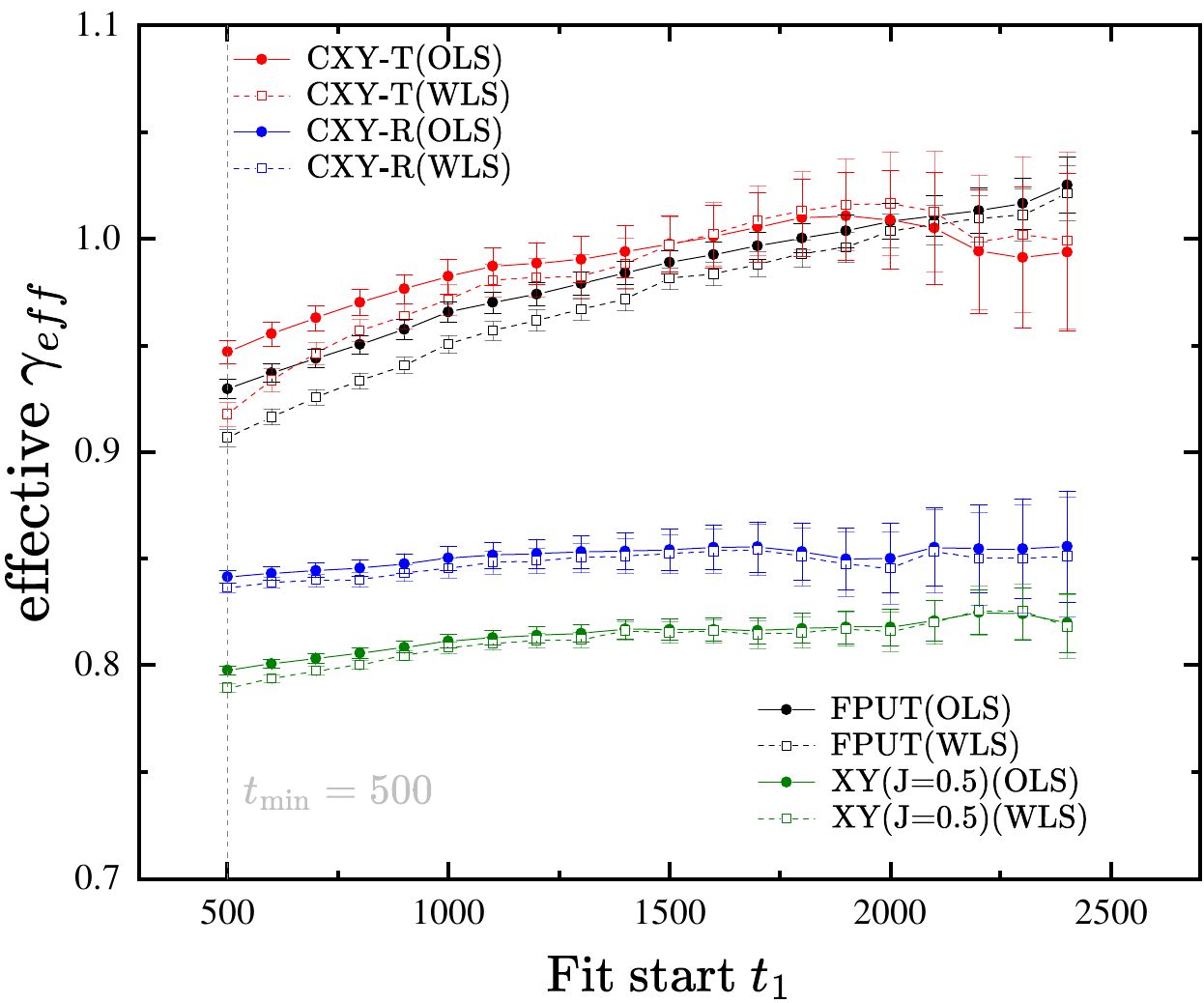}
  \caption{\label{figS:gamma_fitstart}
  Effective decay exponent $\gamma_{\text{eff}}$ vs.\ fit-start $t_1$ at fixed $t_{\max}=4000$, OLS
  and WLS, with $t_1$ scanned in steps of $100$ from $500$ to $2400$. All four exponents drift upward with $t_1$, the projection of the slow relaxation characteristic of one-dimensional anomalous transport, so no claim rests on a single fitted value. CXY-T lies just above
  matched-FPUT and CXY-R consistently above matched-XY, an ordering preserved across the scan.}
\end{figure}

\begin{figure}[htbp!]
  \centering
  \includegraphics[width=1.0\textwidth]{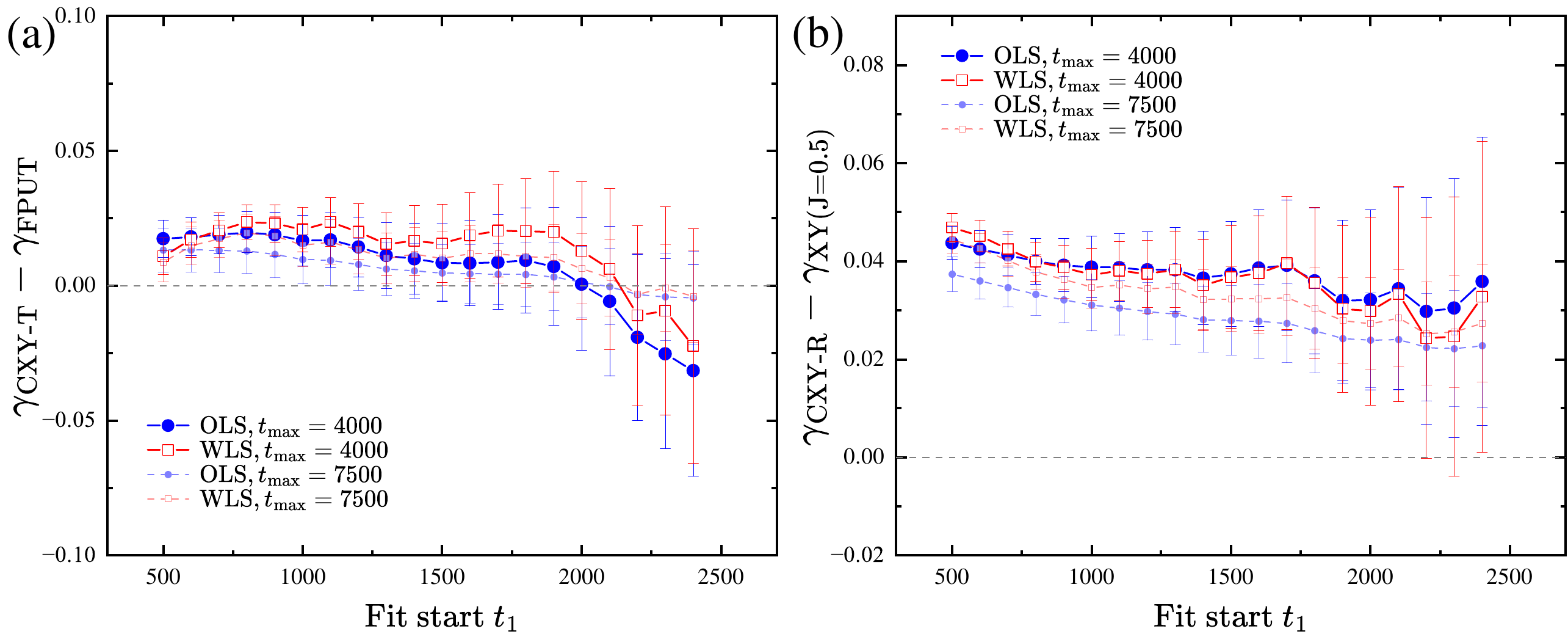}
  \caption{\label{figS:gamma_gap}
  Channel gaps for the decay exponent vs.\ fit-start $t_1$ (OLS and WLS, $t_{\max}=4000$ and
  $7500$). (a)~The translational gap $\gamma_{\text{CXY-T}}-\gamma_{\text{matched-FPUT}}$ is positive
  at every $t_1\lesssim2000$ ($+0.001$ to $+0.024$) but small compared with the
  autocorrelation-consistent uncertainty ($1$--$2\sigma$; Table~\ref{tabS:gamma}). (b)~The rotational
  gap $\gamma_{\text{CXY-R}}-\gamma_{\text{matched-XY}}$ is clearly positive at every fit-start and
  in all four schemes ($+0.022$ to $+0.047$). Error bars are $95\%$ regression CIs and widen as
  $t_1\to t_{\max}$ from data scarcity.}
\end{figure}

The decay exponent rises in both channels while the total-energy spreading exponent falls
($\Delta\gamma_R=\gamma_{\text{CXY-R}}-\gamma_{\text{matched-XY}}=+0.044$,
$\Delta\gamma_T=\gamma_{\text{CXY-T}}-\gamma_{\text{matched-FPUT}}=+0.017$), the real-space
counterpart of the resonant cross-scattering seen in the frequency domain. Why the same
additional scattering raises $\gamma$ here and lowers $\gamma_P$ at $T=0.5$ is a question of
peak bookkeeping and is answered in Sec.~IV\,B of the main text; this section reports only
whether the result is robust to the window, the estimator and the treatment of autocorrelation.
Both gaps are positive in
every one of the twelve window--estimator combinations tested (six windows from $[500,2500]$ to
$[1000,7500]$, OLS and $\mathrm{SNR}^2$-weighted least squares, $R^2\ge0.9977$ throughout), with
$\Delta\gamma_T\in[+0.009,+0.024]$ and $\Delta\gamma_R\in[+0.031,+0.050]$. We present the statistical
limits transparently (Figs.~\ref{figS:gamma_fitstart},~\ref{figS:gamma_gap}): the rotational-channel gap $\Delta\gamma_R$ is robustly positive: strictly positive in all $80$
fit-start$\,\times\,t_{\max}\,\times\,$estimator combinations of the scan, and significant at
$8\sigma$ (block bootstrap) to $15\sigma$ (HAC) on the primary window, whereas the translational-channel gap $\Delta\gamma_T$ remains statistically narrow: positive at every fit-start
$t_1\lesssim2000$ ($+0.001$ to $+0.024$) but only $1$--$2\sigma$ once the residual autocorrelation is
accounted for, its uncertainty dominated by the slow upward drift of both translational exponents
rather than by the sampling of either one. The denser sampling has therefore sharpened the central
values without altering this asymmetry, and we continue to rest the formal conclusion on the robust
rotational-channel gap together with the strict sign consistency across both channels, without
overstating the significance of the translational gap alone. The measured exponents ($0.80$--$0.95$)
all lie significantly above the idealized pure-harmonic Airy value $\gamma=2/3$, by $\approx20$--$42\%$, through the same mechanism that places the MSD exponent below its ballistic value
(Appendix~A of the main text).

Two checks accompany this analysis. (i)~The same dense peak-position record gives front
velocities $v_{\text{matched-FPUT}}=0.7507\pm0.0001$, $v_{\text{CXY-T}}=0.7661\pm0.0001$,
$v_{\text{CXY-R}}=0.4962\pm0.0001$ and $v_{\text{matched-XY}}=0.4855\pm0.0001$ ($95\%$ CIs,
$R^2\ge0.999999$; ratios $1.0205$ and $1.0220$), reproducing the values of Fig.~2(c) of the main text
to the last quoted digit, so the mean-field velocity statement rests on two independent extractions.
(ii)~At low temperature a local slope $\gamma(t)$ is \emph{not} a usable diagnostic, in contrast to
the high-temperature channel (Fig.~\ref{sm:fig:S8_gammalocalslope}): the wavefront peak height carries
the Bessel-type interference fringes of the near-ballistic profile (Appendix~A of the main text), and a
centred log--log derivative fluctuates over a range of order unity even after Savitzky--Golay
smoothing. The window-averaged fits and the fit-start scan are therefore the appropriate diagnostics
in this regime.

\clearpage % ==============================================
\section{Independent extraction of the sound velocity and the velocity-deficit law}
\label{sm:comb}
% =====================================================================

On a periodic chain of $N$ sites the translational acoustic branch is discretely sampled at
$k_n=2\pi n/N$, producing an acoustic comb at $\omega_n=2v_{\text{trans}}|\sin(\pi n/N)|\approx
(2\pi v_{\text{trans}}/N)\,n$. The comb \emph{spacing} is fixed by the sound velocity alone, so a
linear fit through the origin to the $7$--$8$ resolved $P_{TT}$ peaks at each $J$ yields a strict
equilibrium-fluctuation measurement $v_{\text{comb}}$ of the thermally renormalized (mean-field) sound velocity, without
any macroscopic wavefront or transport coefficient. Three independent routes, namely (i) the spatiotemporal wavefront slope ($v_{\text{Trans}}=1.18295$ at $J=0.5$), (ii) the thermodynamic
mean-field prediction $v_{\text{mf}}=\sqrt{\langle f\rangle}\,v_{\text{FPUT}}$, and (iii) the
equilibrium comb ($v_{\text{comb}}=1.1843$ at $J=0.5$), agree to within $0.1$--$2.3\%$
(Table~\ref{tabS:comb}).

\begin{figure}[htbp!]
  \centering
  \includegraphics[width=0.6\textwidth]{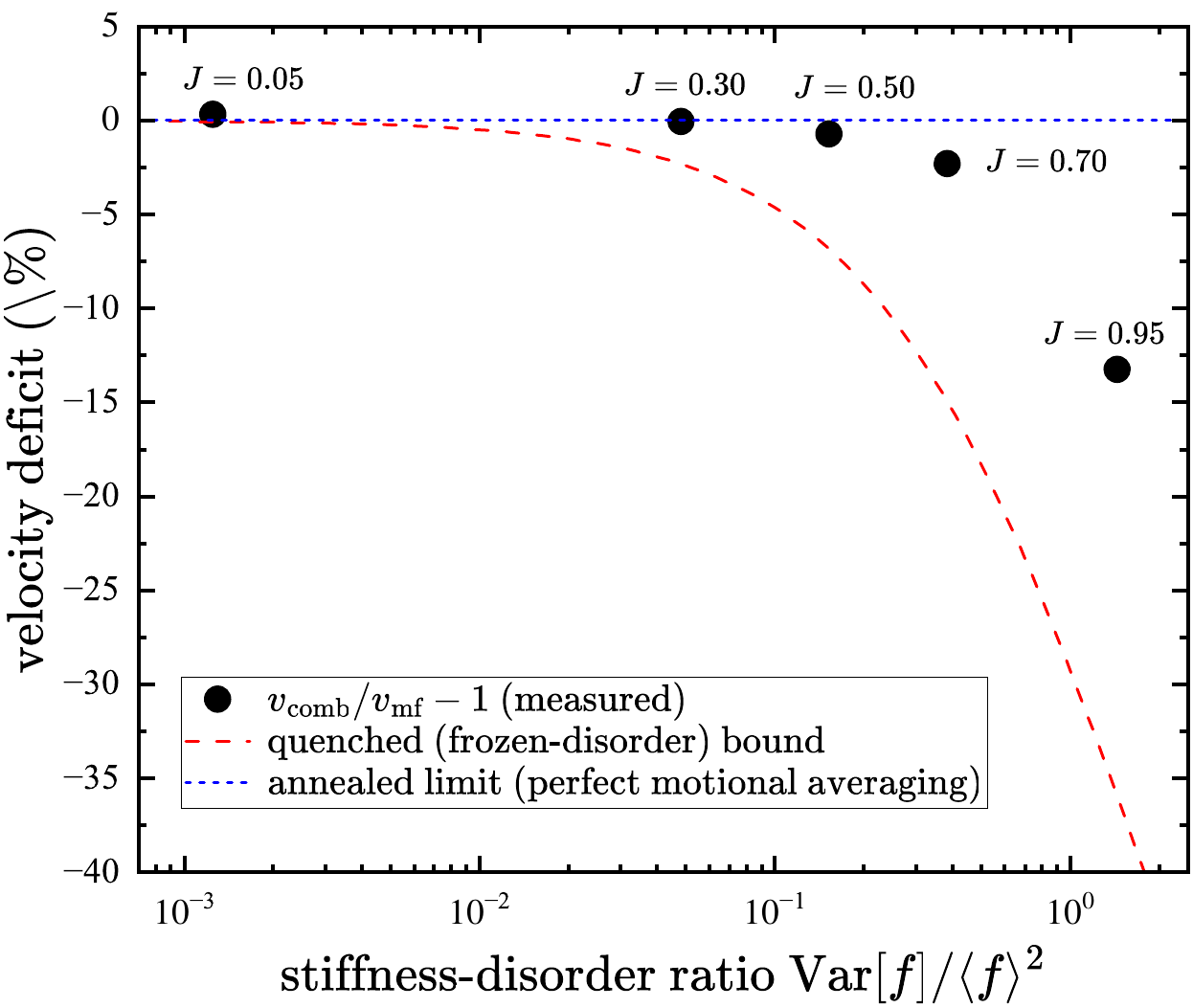}
  \caption{\label{figS:deficit}
  Measured residual velocity deficit $v_{\text{comb}}/v_{\text{mf}}-1$ vs.\ the relative
  stiffness-noise variance $x=\mathrm{Var}[f]/\langle f\rangle^2$. The dashed curve is the quenched
  (frozen-disorder) bound; the dotted line is the annealed (perfect motional-averaging) limit. The
  data hug the annealed limit, detaching only as $J\to1$.}
\end{figure}

The small, systematic velocity shortfall $v_{\text{comb}}/v_{\text{mf}}-1$ scales with the single
controlling variable $x\equiv\mathrm{Var}[f]/\langle f\rangle^2$ and is bracketed by two limiting cases that differ in the timescale of the stiffness fluctuations relative to the phonon period:
\begin{itemize}
\item \emph{Quenched (frozen-disorder) bound.} If the stiffness pattern were static on the phonon
timescale, the long-wavelength sound speed would be governed by the harmonic-mean stiffness
$\langle f^{-1}\rangle^{-1}$. To second order in the fluctuation, $\langle f^{-1}\rangle^{-1}/\langle f\rangle\simeq(1+x)^{-1}$,
so $v_q/v_{\text{mf}}\simeq(1+x)^{-1/2}$, a maximum deficit of $(1+x)^{-1/2}-1$ (dashed curve in Fig.~\ref{figS:deficit}).
The expansion presumes $x\ll1$ and is used quantitatively only where that holds; the two largest-$J$
entries of Table~\ref{tabS:comb} ($x=0.382$ and $x=1.440$) lie outside its controlled range and are
read as a trend only.
\item \emph{Annealed (motional-averaging) limit.} If the stiffness fluctuates fast compared to the
local phonon period, the wave samples the arithmetic mean $\langle f\rangle$ and the deficit is $0$
(dotted line).
\end{itemize}
The measured deficits account for only $3\%$ to $37\%$ of the quenched bound across the entire scan
(Table~\ref{tabS:comb}, Fig.~\ref{figS:deficit}), hugging the annealed limit and detaching from it
only gradually as $J\to1$, where the rotor dynamics slow. At the baseline $J=0.5$ the ratio is
$0.11$, with $x=0.153$; the two largest-$J$ entries carry $x=\mathcal{O}(1)$, where the
second-order expansion behind the bound is no longer controlled, so there the ratio indicates a
trend rather than a clean timescale ratio. This provides a direct, quantitative
measure of the timescale separation: the rotor-induced stiffness fluctuations are fast compared
with the long-wavelength translational phonons and are therefore almost entirely motionally
averaged on the phonon timescale.

\begin{table}[htbp!]
  \centering
  \caption{\label{tabS:comb}
  Equilibrium acoustic-comb sound velocity and velocity-deficit law along the $J$-scan
  ($T=0.5$; here $v_{\text{mf}}=\sqrt{\langle f\rangle}\,v_{\text{FPUT}}$). The measured deficit is a
  small fraction of the quenched bound, consistent with near-annealed (motionally averaged)
  behavior. The quenched bound is a second-order expansion in $x=\mathrm{Var}[f]/\langle f\rangle^2$
  and is quantitatively controlled only for $x\ll1$; the last two rows ($x=0.382$ and $x=1.440$,
  marked $^{\dagger}$) lie outside that range and their deficit/bound entries are reported as a
  trend rather than as a calibrated timescale ratio.}
  \begin{ruledtabular}
  \begin{tabular}{ccccccc}
  $J$ & $\langle f\rangle$ & $v_{\text{comb}}$ & $v_{\text{comb}}/v_{\text{mf}}$ & $x=\mathrm{Var}[f]/\langle f\rangle^2$ & quenched bound & deficit/bound \\
  \hline
  $0.05$ & $0.997$ & $1.3120$ & $1.0032$ & $0.0013$ & $-0.06\%$ & --- \\
  $0.30$ & $0.941$ & $1.2668$ & $0.9993$ & $0.048$  & $-2.3\%$  & $0.03$ \\
  $0.50$ & $0.831$ & $1.1843$ & $0.9926$ & $0.153$  & $-6.9\%$  & $0.11$ \\
  $0.70$ & $0.676$ & $1.0516$ & $0.9770$ & $0.382^{\dagger}$  & $-14.9\%$ & $0.15^{\dagger}$ \\
  $0.95$ & $0.397$ & $0.7155$ & $0.8673$ & $1.440^{\dagger}$  & $-36.0\%$ & $0.37^{\dagger}$ \\
  \end{tabular}
  \end{ruledtabular}
  \begin{flushleft}\footnotesize
  $^{\dagger}$~$x$ is not small; the second-order quenched bound is outside its controlled range
  at these two couplings.
  \end{flushleft}
\end{table}

\emph{Self-consistent-phonon (SCP) closure for the differential hardening.}---The residual
plotted in Figs.~9(b,c) of the main text contains, besides this deficit, a positive contribution
from the differential finite-amplitude (quartic) hardening: the coupled chain is softer
($\langle f\rangle<1$), so at the same temperature its bond amplitude
$\langle\Delta x^{2}\rangle$ exceeds that of the FPUT reference and the quartic term stiffens it
more. That contribution is fixed without free parameters at Gaussian (self-consistent-phonon)
level. For a bond potential $V=\tfrac12\langle f\rangle\Delta x^{2}+\tfrac14\langle f\rangle\Delta x^{4}$,
the Gaussian decoupling $\langle\Delta x^{4}\rangle=3\langle\Delta x^{2}\rangle^{2}$ gives the
self-consistent stiffness $k_{\text{eff}}=\langle f\rangle+3A$ with $A\equiv\langle f\,\Delta x^{2}\rangle$;
imposing equipartition $k_{\text{eff}}\langle\Delta x^{2}\rangle=T$, i.e.\ $A=\langle f\rangle T/k_{\text{eff}}$,
closes the system,
\begin{equation}
  A+\frac{3A^{2}}{\langle f\rangle}=T .
  \label{eq:scp_closure}
\end{equation}
The curve shown in Figs.~9(b,c) is the ratio $\sqrt{k_{\text{eff}}^{\text{CXY}}/k_{\text{eff}}^{\text{FPUT}}}$,
i.e.\ the same closure applied to both chains, so that only the \emph{differential} hardening
survives. Along the $J$-scan at $T=0.5$ this reduces the deviation from the bare mean-field law
$\sqrt{\langle f\rangle}$ to $|\mathrm{dev}|\le1.2\%$ for all $J\le0.8$. Residuals of $-2.7\%$ and
$-5.2\%$ remain at $J=0.9$ and $0.95$, where $x=\mathcal{O}(1)$ and the Gaussian closure behind
Eq.~(\ref{eq:scp_closure}) is at the edge of its validity; we state that limitation rather than
extending the closure past it.

\clearpage % ==============================================
\section{Phase statistics of the cross-spectrum}
\label{sm:phase}
% =====================================================================

\begin{figure}[htbp!]
  \centering
  \includegraphics[width=1.0\textwidth]{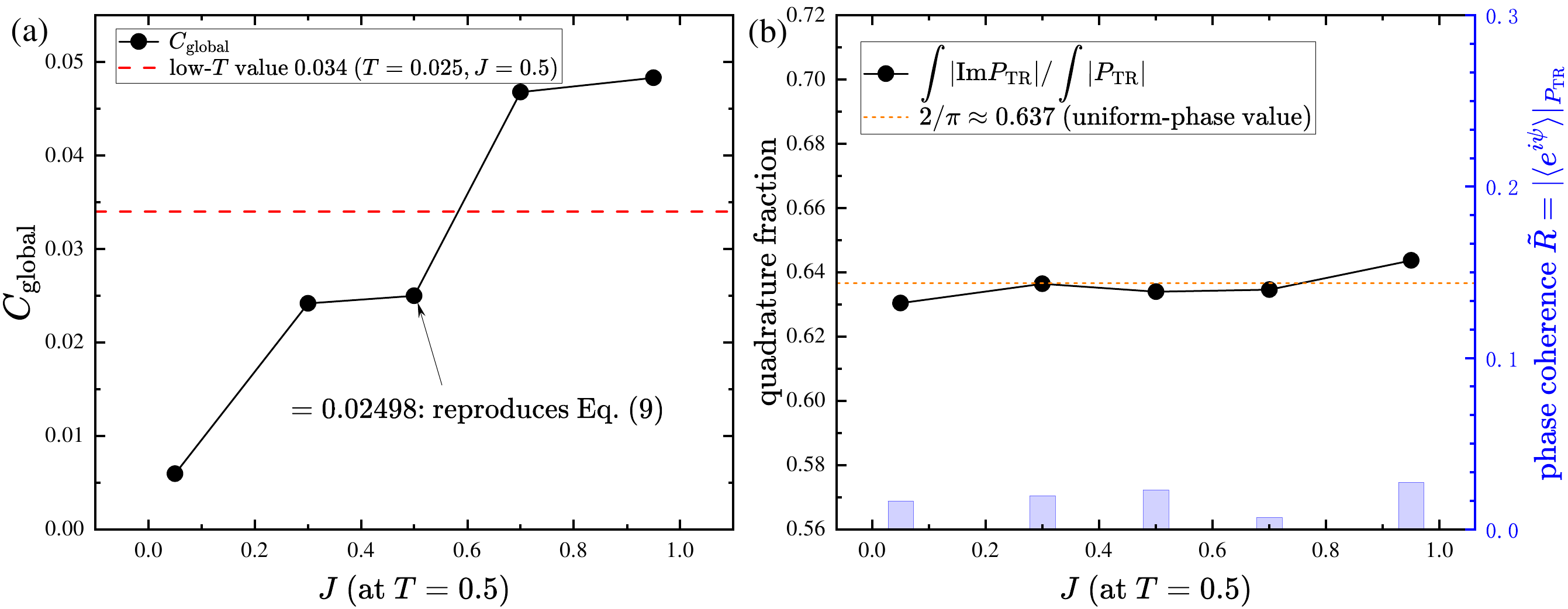}
  \caption{\label{figS:phase}
  Coupling strength and phase statistics at $T=0.5$. (a)~Normalized global coupling
  $C_{\text{global}}(J)$; the dashed line marks the low-$T$ reference value $0.034$ ($T=0.025$,
  $J=0.5$) quoted in Sec.~III\,B of the main text, while the high-$T$ point at $J=0.5$ reproduces
  the value $0.02498$ of Eq.~(12) of the main text. (b)~Phase statistics of $P_{TR}(\omega)$: the integrated
  quadrature fraction (left axis) tightly hugs the random-phase baseline $2/\pi\approx0.637$, while
  the amplitude-weighted phase coherence $\bar R$ (right axis) approaches zero.}
\end{figure}

We evaluated the full phase statistics of the cross-spectrum along the $J$-scan
(Fig.~\ref{figS:phase}). The integrated quadrature fraction
$\int|\mathrm{Im}\,P_{TR}|\,d\omega/\int|P_{TR}|\,d\omega$ yields $0.631$--$0.644$ for all tested
$J$, statistically indistinguishable from $2/\pi\approx0.6366$, the expectation value for a
uniformly random relative phase ($\langle|\sin\varphi|\rangle=\tfrac{1}{2\pi}\int_0^{2\pi}|\sin\varphi|\,d\varphi=2/\pi$).
The amplitude-weighted phase coherence $\bar R=|\langle e^{i\phi(\omega)}\rangle|_{|P_{TR}|}$ is
merely $0.007$--$0.027$ (statistically consistent with zero), and the per-tooth phases scatter
randomly across all four quadrants. The integrated imaginary fraction therefore has \emph{no}
discriminating power, and we report it only against its random-phase baseline $2/\pi$, with the
discriminating statement carried by $\bar R\approx0$ (which rules out coherent quadrature, ``$\pi/2$,''
energy exchange). Any out-of-phase statement is restricted to the level of the individual acoustic
resonances, where $|\mathrm{Im}\,P_{TR}|\sim|\mathrm{Re}\,P_{TR}|$ remains locked to the
$P_{TT}/P_{RR}$ peak positions.

What does remain quantitative is the cross-spectral \emph{magnitude}: the normalized global coupling
$C_{\text{global}}=\int|P_{TR}|\,d\omega/\sqrt{\int P_{TT}\,d\omega\int P_{RR}\,d\omega}$ rises
monotonically from $0.0059$ to $0.0483$ along the scan while satisfying $C_{\text{global}}\ll1$, and
at $J=0.5$ reproduces the main-text value $0.02498$. The per-branch equipartition
$\int P_{TT}\,d\omega=\int P_{RR}\,d\omega=T$ (with $m=I=1$) holds for all $J$ as an internal check.

\clearpage % ==============================================
\section{Generality of the spectral asymmetry across the stiffness reversal}
\label{sm:stiffness}
% =====================================================================

A conclusion drawn at a single parameter point could be an artifact of the baseline stiffness
ordering (at $T=0.5$, $J=0.5$ the rotational sector is the softer one). We therefore swept $J$
across both the bare and the effective stiffness reversals; the stiffness ledger is given in
Table~\ref{tabS:ledger}. The bare ordering ($k_T=1-J$ vs.\ $k_R=V_0J$) reverses at $J=2/3$; the
effective (measured) ordering ($k_{T,\text{mf}}=\langle f\rangle$ vs.\ $k_{R,\text{mf}}=J\langle U\rangle$)
reverses at $J^*_{\text{eff}}\approx0.73$. The scan thus brackets both orderings.

\begin{figure}[htbp!]
  \centering
  \includegraphics[width=0.7\textwidth]{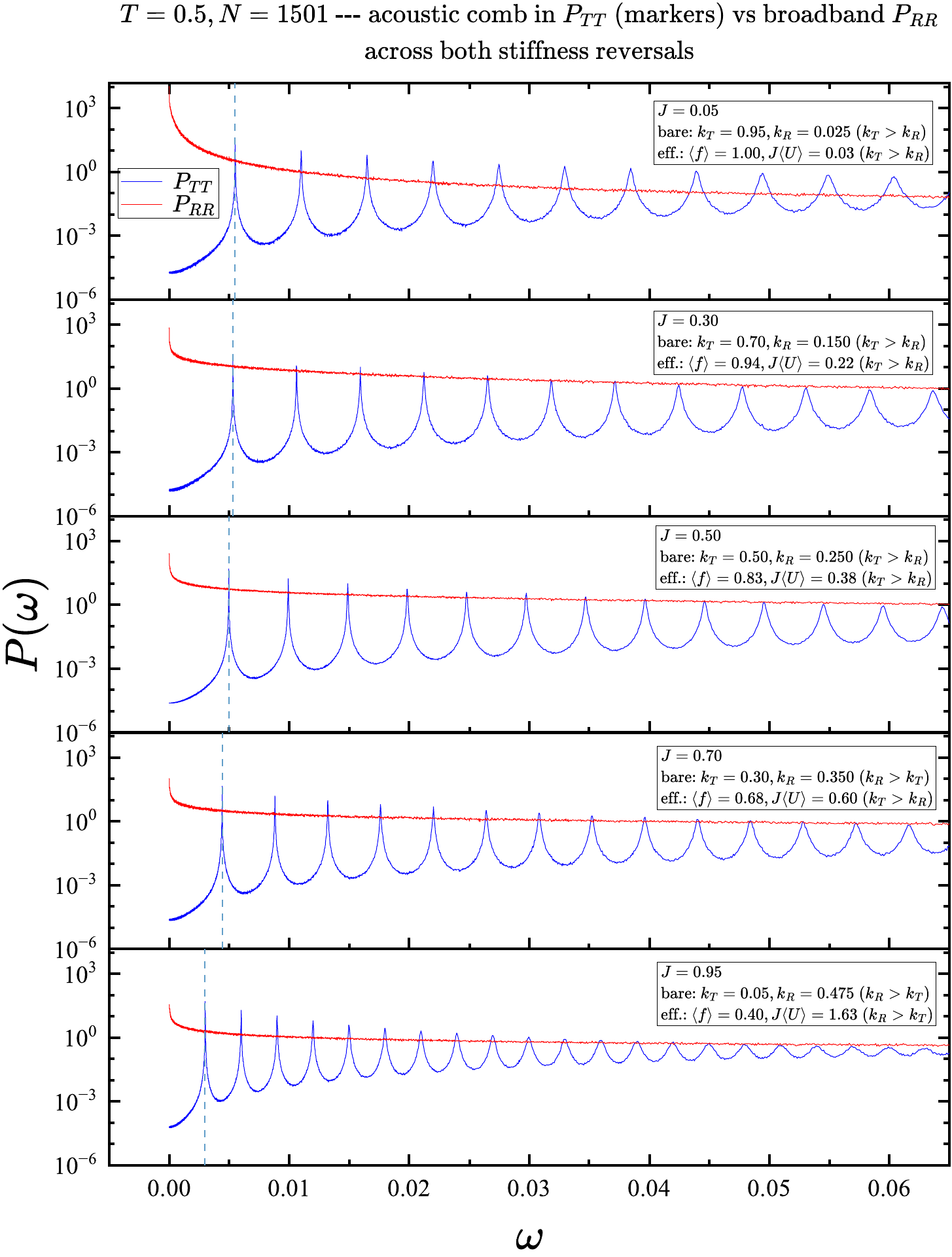}
  \caption{\label{figS:Jspectra}
  Velocity power spectra at $T=0.5$, $N=1501$ for $J=0.05,0.30,0.50,0.70,0.95$ (top to bottom,
  across both stiffness reversals). $P_{TT}$ (blue) keeps a resolved acoustic comb at every $J$;
  $P_{RR}$ (red) stays broadband and non-propagating at every $J$. Inset boxes list the bare
  ($k_T,k_R$) and effective ($\langle f\rangle,J\langle U\rangle$) stiffnesses; the dashed line marks
  the first comb mode $\omega_1=2v_{\text{trans}}\sin(\pi/N)$, drifting to lower $\omega$ as $J$ grows.}
\end{figure}

\begin{table}[htbp!]
  \centering
  \caption{\label{tabS:ledger}
  Stiffness ledger at $T=0.5$ (bare: $k_T=1-J$, $k_R=V_0J$; effective: $k_T=\langle f\rangle$,
  $k_R=J\langle U\rangle$, measured). The bare ordering reverses at $J=2/3$, the effective ordering
  at $J^*_{\text{eff}}\approx0.73$.}
  \begin{ruledtabular}
  \begin{tabular}{ccccccc}
  $J$ & bare $k_T$ & bare $k_R$ & bare order & eff.\ $k_T$ & eff.\ $k_R$ & eff.\ order \\
  \hline
  $0.05$ & $0.95$ & $0.025$ & $k_T\gg k_R$ & $1.00$ & $0.03$ & $k_T\gg k_R$ \\
  $0.30$ & $0.70$ & $0.150$ & $k_T> k_R$   & $0.94$ & $0.22$ & $k_T> k_R$ \\
  $0.50$ & $0.50$ & $0.250$ & $k_T> k_R$   & $0.83$ & $0.38$ & $k_T> k_R$ \\
  $0.70$ & $0.30$ & $0.350$ & $k_R> k_T$   & $0.68$ & $0.60$ & $k_T\gtrsim k_R$ \\
  $0.95$ & $0.05$ & $0.475$ & $k_R\gg k_T$ & $0.40$ & $1.63$ & $k_R\gg k_T$ \\
  \end{tabular}
  \end{ruledtabular}
\end{table}

The velocity power spectra at all five $J$ (Fig.~\ref{figS:Jspectra}) give an unambiguous answer:
$P_{TT}(\omega)$ retains a resolved acoustic comb ($7$--$8$ equally spaced teeth) at every $J$, including $J=0.95$, where the rotational sector is $\approx4\times$ stiffer (effective), so the translational channel remains a propagating, coherent acoustic channel regardless of which sector is
stiffer. $P_{RR}(\omega)$ remains broadband and non-propagating at every $J$, showing only a weak
entrained ripple at the comb positions (a passive imprint of the acoustic field through the coupling,
never an autonomous rotational comb). The comb spacing shifts with $J$ exactly as the mean-field
velocity. The qualitative asymmetry, a propagating coherent translational channel versus a non-propagating diffusive rotational background, therefore does not follow the stiffness ordering: it survives both reversals unchanged, tracking instead the orientational coherence of the
rotor phase space (a rotor in a disordered background has no long-lived acoustic eigenmode,
irrespective of its stiffness).

\clearpage % ==============================================
\section{Two-sector velocities along the coupling scan}
\label{sm:Jscan}
% =====================================================================

\begin{figure}[htbp!]
  \centering
  \includegraphics[width=0.65\textwidth]{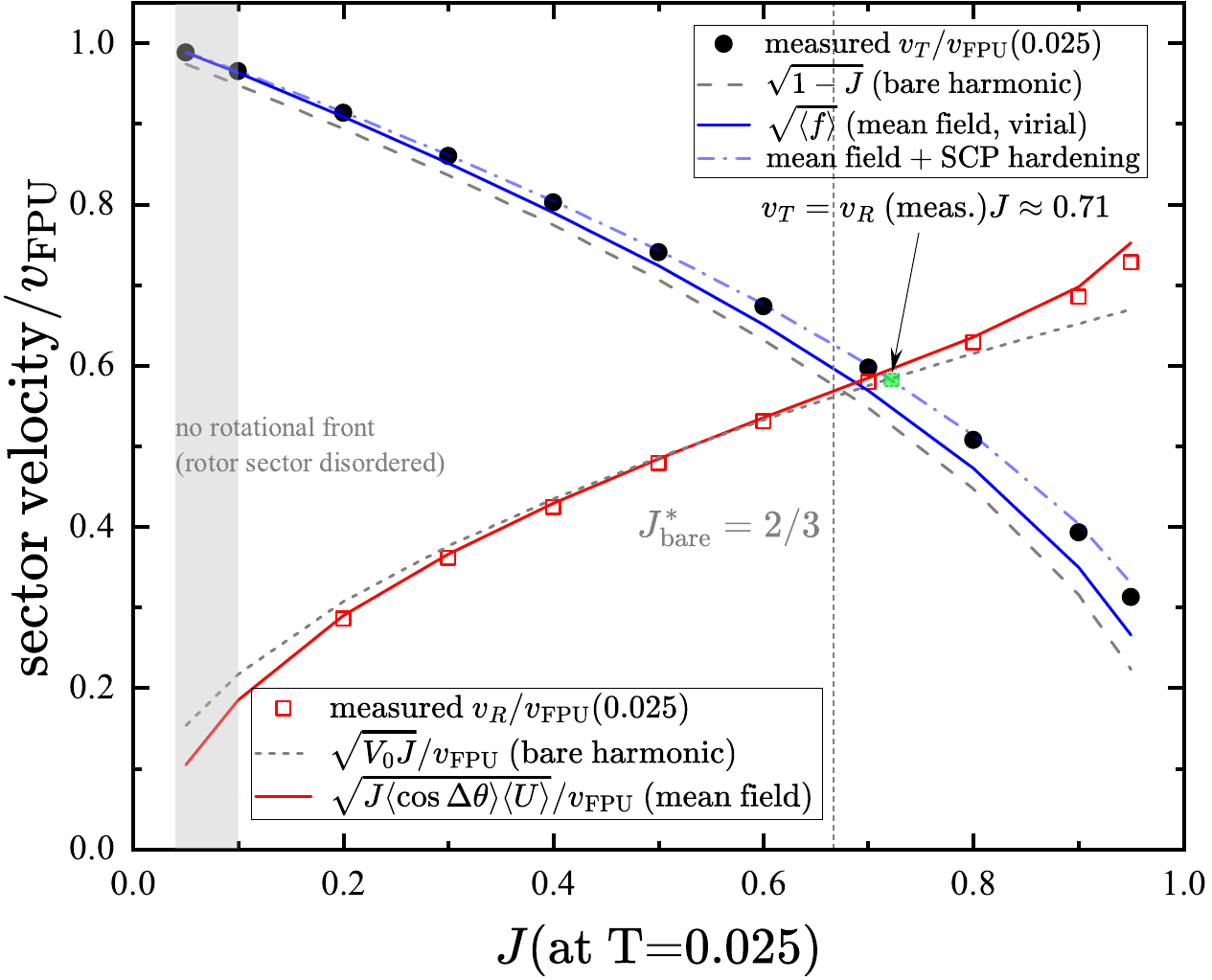}
  \caption{\label{figS:Jvel}
  Two-sector front velocities (normalized to $v_{\text{FPUT}}$) vs.\ $J$ at $T=0.025$.
  Translational: measured (symbols), bare harmonic $\sqrt{1-J}$ (grey dashed), mean field
  $\sqrt{\langle f\rangle}$ (blue), mean field $+$ SCP hardening (blue dash-dot). Rotational:
  measured (red squares), bare harmonic $\sqrt{V_0J}$ (grey dashed, S-shaped deviation), mean field
  $\sqrt{J\langle\cos\Delta\theta\rangle\langle U\rangle}$ (red). Vertical dotted line: bare crossing
  $2/3$; measured crossing $J\approx0.71$. Shaded band ($J\le0.10$): rotational front absent.}
\end{figure}

At $T=0.025$ the energy correlation displays two fronts, both mean-field (Fig.~\ref{figS:Jvel}). The
translational front follows $\sqrt{\langle f\rangle}$ (with the self-consistent-phonon correction at
large $J$). The rotational front follows the mean-field rotor stiffness \emph{including} the
orientational-order factor, $v_{\text{rot}}=\sqrt{J\langle\cos\Delta\theta\rangle\langle U\rangle/I}$,
to within $1.8\%$ up to $J=0.9$, whereas the purely harmonic estimate $\sqrt{V_0J}$ shows a
systematic S-shaped deviation of up to $\pm9\%$. The two sector velocities cross at $J\approx0.71$,
close to but distinguishable from the bare $2/3$, confirming that the dynamics follow the
renormalized (thermal) stiffness rather than the zero-temperature bare stiffness. This velocity
crossing should not be confused with the effective stiffness reversal $J^*_{\text{eff}}\approx0.73$
of Sec.~\ref{sm:stiffness}: the latter is measured at $T=0.5$ and compares $\langle f\rangle$ with $J\langle
U\rangle$, whereas the crossing here is at $T=0.025$ and involves the additional
orientational-order factor $\langle\cos\Delta\theta\rangle$ carried by the rotational speed. The
two numbers are close by coincidence of the parameters, not because they measure the same
reversal.

\begin{figure}[htbp!]
  \centering
  \includegraphics[width=1.0\textwidth]{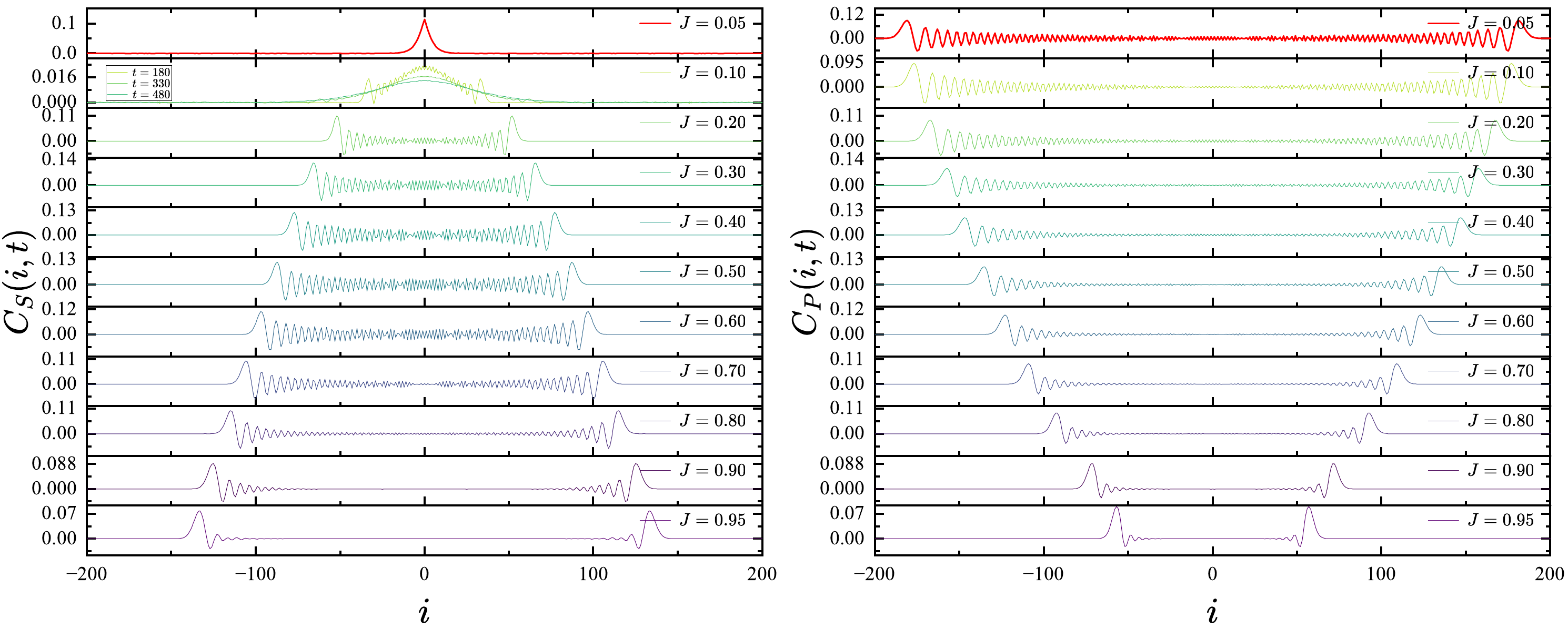}
  \caption{\label{figS:Jcross}
  Spatiotemporal cross-sections of momentum diffusion $C_P(i,t)$ (right) and spin diffusion
  $C_S(i,t)$ (left) along the $J$-scan. The translational sector keeps a coherent acoustic front at
  all $J$; the rotational sector loses its front for $J\le0.10$ ($\kappa\lesssim2$), where
  orientational disorder dissolves the transient front into a diffusive peak.}
\end{figure}

For $J\le0.10$ no rotational front is resolved (shaded band in Fig.~\ref{figS:Jvel}). The microscopic
origin is shown in Fig.~\ref{figS:Jcross}: for $J\ge0.20$ the rotational sector supports a coherent
acoustic front, but as the coupling drops into the extreme-weak corner ($\kappa=J\langle U\rangle/T\lesssim2$
even at $T=0.025$) the local orientational order is destroyed by thermal phase slips, the elastic
restoring force needed to sustain a rotational sound wave is cut off, and the transient front
dissolves into a diffusive peak. The translational sector remains coherent throughout. This shows
that the low-$J$, low-$T$ corner connects continuously to the high-temperature phenomenology, where
the same orientational incoherence governs the rotational channel. The same criterion delimits the
low-temperature law $\mathrm{Var}[f]=2T^2$ of the main text: that result follows from a
small-libration expansion and therefore presumes $\kappa\gg1$, i.e.\ $J\gg T/V_0$, which fails
precisely in the shaded corner $J\lesssim0.1$ where the rotational front is lost. Its
$J$-independence is a statement about the librational regime, not about the whole interval
$0<J<1$.

%======================================================================
%  Time-domain heat-current autocorrelations at low temperature (T = 0.025)
%======================================================================
\clearpage % ==============================================
\section{Time-domain heat-current autocorrelations at low temperature}
\label{sec:hcacf-lowT}

This section supplies the heat-current autocorrelation (HCACF) analysis
referenced in Sec.~III\,C of the main text, at the low-temperature anchor
$T=0.025$. We use the equilibrium NVE protocol of Sec.~II\,B, with the total
heat current decomposed into its translational and rotational parts,
$J=J_T+J_R$ [Eq.~(8)], and the total HCACF resolved as
$C_{\mathrm{tot}}(\tau)=C_{TT}(\tau)+C_{RR}(\tau)+2\,C_{\mathrm{cross}}(\tau)$,
with $C_{\alpha\gamma}(\tau)=\langle J_\alpha(t+\tau)J_\gamma(t)\rangle$ and, in the stationary
equilibrium state, $C_{\mathrm{cross}}(\tau)=C_{TR}(\tau)=C_{RT}(\tau)$ [cf.~Eq.~(9)]. Ensemble, point errors and fitting follow the common protocol of
Sec.~\ref{sm:exponents}. In the ordered phase the
parent chains are quasi-integrable, so, in sharp contrast to the monotonic, near-featureless power-law decay at $T=0.5$ (Fig.~8 of the main text), every channel is a long-lived, weakly damped oscillation
[Fig.~\ref{fig:hcacf-lowT}]. The three panels below establish, in turn, that
(i)~the translational current tracks the mean-field sound velocity,
(ii)~the only imprint of the coupling on the auto-correlations is a weak,
sector-asymmetric extra damping fixed by $\mathrm{Var}[f]=2T^2$, and
(iii)~the cross term is a reactive, resonantly beating quantity whose lead and
lag cancel over a beat period, so that it carries no secular one-way flux on
that timescale.

\subsection{Coherent oscillations and mean-field velocity tracking}

At $T=0.025$ both diagonal correlators are underdamped: $C_{TT}(\tau)$ and
$C_{RR}(\tau)$ ring at the translational and rotational band frequencies for
tens of characteristic periods before their envelopes relax
[Fig.~\ref{fig:hcacf-lowT}(a)]. The zero-lag amplitude obeys the sum rule
$\langle J_\alpha(0)J_\alpha(0)\rangle\propto v_\alpha^2$, so the coupled
translational value $C_{TT}(0)$ is reduced from the pure-FPUT value
$C_{\mathrm{FPUT}}(0)$ by the same mean-field factor that sets the sound
speed. The ringing frequency, the zero-lag amplitude, and the macroscopic
wavefront velocity therefore move together,
\begin{equation}
\frac{\omega_T}{\omega_{\mathrm{FPUT}}}
\;\simeq\;
\sqrt{\frac{C_{TT}(0)}{C_{\mathrm{FPUT}}(0)}}
\;\simeq\;
\frac{v_{\mathrm{trans}}}{v_{\mathrm{FPUT}}}
\;\simeq\;
\sqrt{\langle f\rangle},
\label{eq:vel-track-lowT}
\end{equation}
with $\langle f\rangle=1-J\langle\cos\Delta\theta\rangle=0.525$
($\langle\cos\Delta\theta\rangle=0.95$), giving $\sqrt{\langle f\rangle}=0.725$
against the measured ratio $v_{\mathrm{trans}}/v_{\mathrm{FPUT}}\approx0.738$
(agreement $\approx1.8\%$). The redshift of the ringing frequency is thus a purely reactive, mean-field effect, exactly the softening obtained by replacing the rotors with their static average, and carries no dynamical information about the coupling, consistent with the equilibrium-fluctuation
velocity extractions of Secs.~\ref{sm:comb} and~\ref{sm:Jscan}.

\subsection{The stiffness-fluctuation signature: asymmetric envelope damping}

The genuine dynamical effect of the coupling is isolated by comparing each
coupled channel against its \emph{stiffness-matched} frozen-degree-of-freedom reference: matched-FPUT, $\Phi_{\mathrm{ref}}=(1-J)\,U$ with $k_T=1-J=0.5$,
and matched-XY, $\Phi_{\mathrm{ref}}=V_0(1-J\cos\Delta\theta)$ with
$k_R=V_0J=0.25$ (which coincides with the pure XY rotor chain at $J=0.5$). By
construction these references share the coupled harmonic stiffness, and hence the same ringing frequency and zero-lag amplitude, but have $\mathrm{Var}[f]\equiv0$. Relative to them the coupled envelopes are nearly
unchanged, differing only by a weak additional damping
[Figs.~\ref{fig:hcacf-lowT}(c,d)]. This residual is the time-domain
fingerprint of the parametric spring-constant modulation
$\mathrm{Var}[f]=\tfrac14J^2\,\mathrm{Var}[\Delta\theta^2]=T^2/(2V_0^2)=2T^2=1.25\times10^{-3}$ at $T=0.025$, in quantitative agreement with the measured $1.22\times10^{-3}$
[Eq.~(10)]. The damping is sector-asymmetric: it is weak in
the translational channel [Fig.~\ref{fig:hcacf-lowT}(c)], where the coupled
$C_{TT}$ envelope nearly overlays matched-FPUT, and appreciably stronger in
the rotational channel [Fig.~\ref{fig:hcacf-lowT}(d)], where the coupled
$C_{RR}$ envelope decays visibly faster than matched-XY. This is the
conserved-current, real-space counterpart of the peak-height--decay asymmetry
established in Sec.~\ref{sm:gamma}, $\Delta\gamma_R\approx+0.044>\Delta\gamma_T\approx+0.017$:
the same weak, resonant scattering that lowers the transport exponent damps
the rotational current more than the translational one. It is the
low-temperature precursor of the pronounced rotational de-trapping documented
at $T=0.5$ (main text, Sec.~IV\,B).

\subsection{Cross-correlation and the resonant phase structure}

\begin{figure}[t]
\centering
\includegraphics[width=0.6\linewidth]{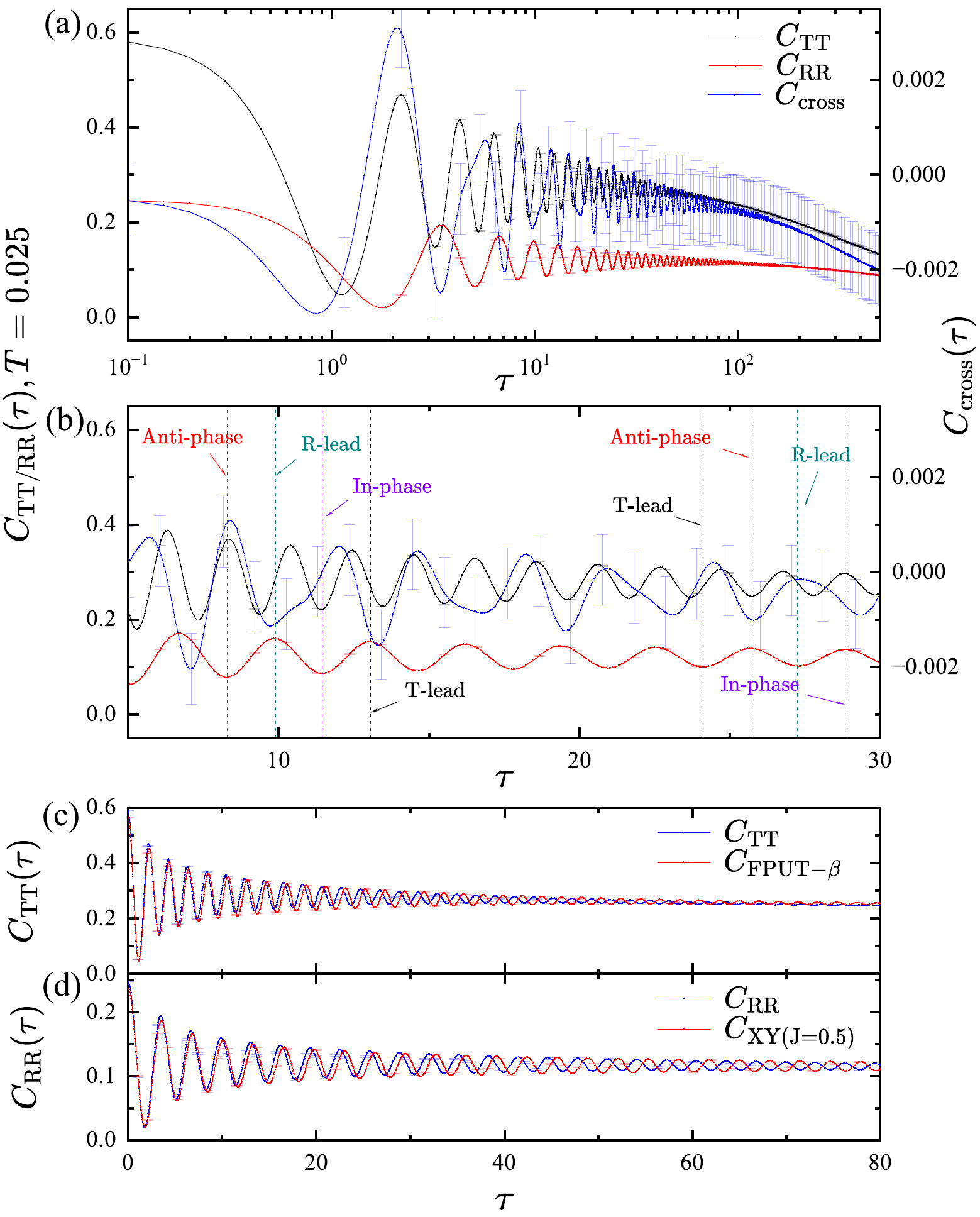}
\caption{\label{fig:hcacf-lowT}
    Time-domain heat-current autocorrelations at the low-temperature anchor
    $T=0.025$ ($N=10^4$), the companion to the $T=0.5$ analysis of Fig.~8 of
    the main text. (a)~Diagonal translational $C_{TT}(\tau)$ (black) and
    rotational $C_{RR}(\tau)$ (red) autocorrelations (left axis) and the
    cross-correlation $C_{\mathrm{cross}}(\tau)$ (blue, right axis) versus lag
    on a $\log\tau$ scale; in the quasi-integrable ordered phase every channel
    is a long-lived, weakly damped oscillation (inset: magnified ringing).
    (b)~Magnification of the resonant beating region: the relative phase of
    the currents cycles through in-phase, $T$-lead, anti-phase, and $R$-lead
    over one beat period $\sim2\pi/|\omega_T-\omega_R|$ (dashed markers), the
    time-domain image of the peak-locked
    $|\mathrm{Im}\,P_{TR}|\sim|\mathrm{Re}\,P_{TR}|$ (Fig.~3 of the main text).
    (c)~Coupled translational $C_{TT}$ (blue) versus its stiffness-matched
    frozen-rotor reference matched-FPUT [$\Phi_{\mathrm{ref}}=(1-J)U$,
    $k_T=1-J=0.5$; red] and (d)~coupled rotational $C_{RR}$ (blue) versus its
    matched reference matched-XY
    [$\Phi_{\mathrm{ref}}=V_0(1-J\cos\Delta\theta)$, $k_R=V_0J=0.25$,
    coinciding with pure XY at $J=0.5$; red], over $\tau\in[0,80]$. Coupling
    leaves the ringing frequency and zero-lag amplitude fixed at their
    mean-field (matched) values and adds only a weak envelope damping, the time-domain fingerprint of $\mathrm{Var}[f]=2T^2$, that is weak in the
    translational sector (c) and appreciably stronger in the rotational sector
    (d), the conserved-current counterpart of the peak-decay asymmetry
    $\Delta\gamma_R\approx+0.044>\Delta\gamma_T\approx+0.017$ (Sec.~\ref{sm:gamma}). Error
    bars are $95\%$ confidence intervals obtained from the trajectory ensemble, plotted every
    $20$th data point (versus every $10$th at $T=0.5$, Fig.~8) to reduce
    clutter.}
\end{figure}

The cross term $C_{\mathrm{cross}}(\tau)$ is much smaller than the diagonal
correlators [right axis of Fig.~\ref{fig:hcacf-lowT}(a,b)], consistent with
the weak normalized coupling $C_{\mathrm{global}}\approx0.034$ at this
temperature (Sec.~\ref{sm:phase}). It is not, however, structureless: it oscillates about
zero with a well-defined phase relationship to the diagonal channels,
resolved in the magnified window of Fig.~\ref{fig:hcacf-lowT}(b). Because the
translational and rotational bands overlap in the resonant region
($\omega_T\approx\omega_R$; Sec.~III\,B and Fig.~3 of the main text), the two
diagonal correlators beat against one another, and the relative phase of the
currents cycles through the sequence in-phase $\to$ $T$-lead $\to$ anti-phase
$\to$ $R$-lead $\to$ in-phase over one beat period
$\sim2\pi/|\omega_T-\omega_R|$ (dashed markers). This is the time-domain image
of the peak-locked cross-spectrum
$|\mathrm{Im}\,P_{TR}|\sim|\mathrm{Re}\,P_{TR}|$ at the shared resonances. The
phase sequence is \emph{reactive} in the following sense: over a full beat the
lead and lag cancel, so the cross term carries no secular one-way flux on the
beat timescale. Consistently, the amplitude-weighted phase coherence vanishes,
$\bar{R}\approx0$, along the coupling scan (Sec.~\ref{sm:phase}), which
excludes a globally preferred phase direction. We claim no more than these two
statements from the phase statistics. The beating persists over many periods in
the quasi-integrable phase but remains bounded and non-secular; together with
the small $C_{\mathrm{global}}$ and the weak envelope damping of
Figs.~\ref{fig:hcacf-lowT}(c,d), this is the low-temperature, time-domain
expression of the weak-coupling, decoupled-evolution picture that the main
text develops at $T=0.5$.

\clearpage % ==============================================
\section{Momentum and spin diffusion: companion data and robustness of Fig.~6}
\label{sm:sec:S8}

This section collects the material supporting Fig.~6 of the main text:
(\ref{sm:sec:S8A})~the low-temperature companion of the momentum and
spin cross-sections; (\ref{sm:sec:S8B})~the full window and estimator
robustness of the first-order observables that carry the dynamical
fingerprint of the coupling, namely the sound velocities and the peak-height
decay exponents $\gamma_P$, $\gamma_S$; (\ref{sm:sec:S8C})~the momentum
and spin MSD exponents $\beta_P$, $\beta_S$, shown to be kinematically
pinned at the ballistic and diffusive endpoints and therefore
non-discriminating; and (\ref{sm:sec:S8D})~the quantitative
Gaussian-collapse analysis of the spin packet. Throughout, the main
text reports the \emph{snapshot-level contrast} (the two decay
exponents, the two diffusion constants, and the two rescaling insets of
Fig.~6); this section supplies the \emph{window, estimator, and
long-time robustness} behind that contrast, so that the two do not
overlap.

\emph{Data set and departures from the common protocol.}---All high-temperature
data in this section are obtained at $T=0.5$ under the common protocol of
Sec.~\ref{sm:exponents} (equilibrium NVE, $350$ independent trajectories per
model, leave-one-trajectory-out point errors, OLS over the primary window
$t\in[200,1000]$ as the reference estimator, WLS and the alternative windows as
robustness checks). Three items are specific to this section. First, the box
size is set per model by the fastest propagating mode: $N=8001$ for the
FPUT-$\beta$ and CXY chains, which carry ballistic sound fronts, and $N=1501$
for the pure XY chain, whose purely diffusive spin packet stays within
$|i|\lesssim350$ even at the longest time reached ($t=14900$), i.e.\ well inside
$N/2=750$. Second, correlation profiles are baseline subtracted and second
moments are accumulated inside an adaptive window of radius
$\max(|x_L|,|x_R|)+[60+0.02\,t]$ that automatically envelops the detected sound
peaks, with only rows flagged \texttt{valid} (window inside the box, sufficient
baseline region) entering any fit. Third, the uncertainties quoted in this
section are $95\%$ confidence intervals from the regression standard errors, the
values printed in the Fig.~6 caption of the main text. Boundary control: the two FPUT
sound fronts meet at $t^{*}\simeq N/(2v_{\text{FPUT}})\approx 3051$; the
FPUT momentum \texttt{valid} flag closes at $t=2880$ (where the adaptive
window plus its baseline strip first reaches the box edge), which is
what caps the late fitting windows at $2880$, while the CXY channels
remain valid to $t=3000$. The pure XY spin channel
carries no ballistic front and is therefore boundary-safe in the smaller
$N=1501$ cell; it is followed to $t=14900$, at which time the packet still
occupies only $|i|\lesssim350$.

% ---------------------------------------------------------------------
\subsection{Low-temperature companion ($T=0.025$, $N=1501$)}
\label{sm:sec:S8A}

\begin{figure}[htbp!]
\centering
\includegraphics[width=1.0\textwidth]{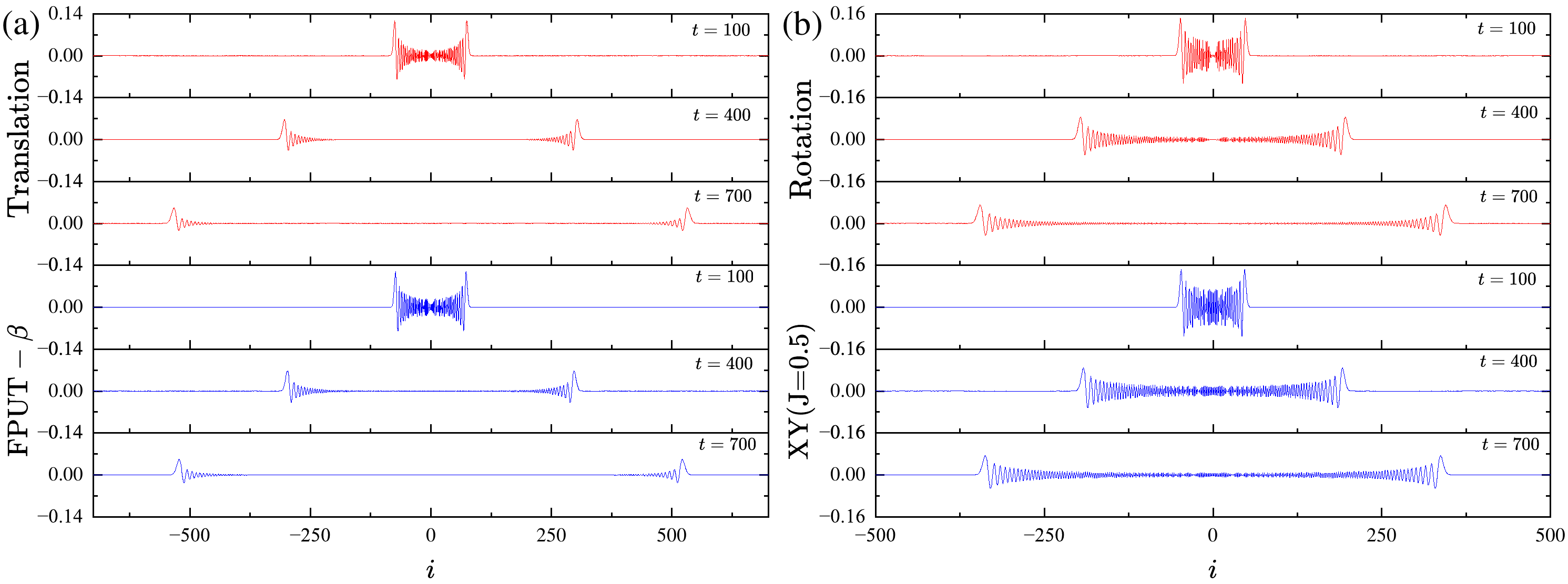}
\caption{\label{sm:fig:S8_lowT}%
Low-temperature momentum and spin diffusion ($T=0.025$, $N=1501$), the companion to Fig.~6 of the main text. (a)~Translational momentum
correlation $C_P(i,t)$ for the compressible XY model (top three rows)
and its bare-stiffness-matched reference (bottom three rows),
$k_T=1-J=0.5$. (b)~Rotational spin correlation $C_S(i,t)$ for the
compressible XY model (top three rows) and its matched reference,
$k_R=V_0J=0.25$. Snapshots $t=100,400,700$. Coupling leaves the front
speeds at their mean-field values and damps the oscillatory fine
structure, weakly in the translational sector and strongly in the
rotational one.}
\end{figure}

Figure~\ref{sm:fig:S8_lowT} shows the momentum and spin correlations
$C_P(i,t)$ and $C_S(i,t)$ at the low-temperature anchor, recorded at
snapshots $t=100,400,700$ with all fronts well inside $N/2=750$ (fastest
front $|i|\approx v_T t\approx 530$ at $t=700$). The reference models
are the bare-stiffness-matched (frozen-degree-of-freedom) references of
the main text: matched-FPUT, $\Phi_{\rm ref}=(1-J)\bigl(\tfrac12\Delta
x^{2}+\tfrac14\Delta x^{4}+V_0\bigr)$ with $k_T=1-J=0.5$, for the
momentum channel, and matched-XY, $\Phi_{\rm
ref}=V_0(1-J\cos\Delta\theta)$ with $k_R=V_0J=0.25$, for the spin
channel. Both coupled fronts (translational $v_T\approx0.766$,
rotational $v_R\approx0.496$) propagate at essentially the speeds of
their matched references ($\approx0.751$ and $\approx0.486$), and the
correlations relax cleanly to zero between the fronts, confirming that
the $+1/(N-1)$ counterterm in the $C_P$ definition behaves properly in
the ordered phase. Coupling preserves the propagation but damps the
oscillatory fine structure of the packets; the damping is weak in the
translational sector and pronounced in the rotational one, the real-space, conserved-field counterpart of the low-temperature
peak-decay asymmetry $\Delta\gamma_R\approx+0.044$ vs
$\Delta\gamma_T\approx+0.017$ (Sec.~\ref{sm:gamma}). We do not extract separate
scaling exponents from these $N=1501$ cross-sections: the near-ballistic
fronts reach the boundary by $t\approx980$, leaving under a decade of
clean propagation, which is precisely the under-resolved regime excluded
by the protocol of Sec.~\ref{sm:exponents}; the converged low-temperature exponents are
those of the $N=12001$ energy-channel analysis.

% ---------------------------------------------------------------------
\subsection{First-order observables: sound velocities and peak-height
decay exponents}
\label{sm:sec:S8B}

\emph{Sound velocities.}---Table~\ref{sm:tab:S8_v} compares the $N=8001$
wavefront velocities (linear fits of the side-peak position $x_R(t)$
over $t\in[200,1000]$; OLS and $\mathrm{SNR}^2$-weighted WLS agree to
the fourth decimal) with the $N=1501$ wavefront values and the
independent equilibrium acoustic-comb extraction (Sec.~\ref{sm:comb}). The three routes agree to $\lesssim0.1\%$, directly
demonstrating that the front velocity is a fast-converging ballistic
observable; the measured ratio ($0.9027$ window-matched; $0.9016$ over
the full record, quoted as $0.902$ in the main text) sits
$1.0$--$1.1\%$ below the mean-field law $\sqrt{\langle
f\rangle}=0.912$, the same small, negative dynamical residual
documented along the temperature scan [main text, Sec.~V] and
bracketed by the velocity-deficit law of Sec.~\ref{sm:comb}. The panel-(c) inset of
Fig.~6 displays the full-record fits ($t\in[200,3000]$:
$v_{\text{FPUT}}=1.3131\pm0.0001$, $v_{\text{trans}}=1.1839\pm0.0001$,
printed as $1.313$ and $1.184$); these differ from the window-matched
values of Table~\ref{sm:tab:S8_v} by at most $0.14\%$ (FPUT) and
$0.02\%$ (CXY-T), a small, fully resolved late-time steepening of the
FPUT front, immaterial to every conclusion drawn from the velocities.

\begin{table}[t]
\caption{\label{sm:tab:S8_v}%
Sound velocities at $T=0.5$ from three independent routes. Wavefront
values are slopes of the side-peak position over $t\in[200,1000]$
($95\%$ CI); the acoustic comb is the equilibrium-fluctuation
extraction at $N=1501$ ($J=0.5$).}
\begin{ruledtabular}
\begin{tabular}{lcccc}
Quantity & $N=8001$ front & $N=1501$ front & Acoustic comb & Mean field $\sqrt{\langle f\rangle}$ \\
\hline
$v_{\text{FPUT}}$                  & $1.3113\pm0.0003$ & $1.31$    & ---      & --- \\
$v_{\text{trans}}$                 & $1.1837\pm0.0002$ & $1.18295$ & $1.1843$ & --- \\
$v_{\text{trans}}/v_{\text{FPUT}}$ & $0.9027$          & $0.901$   & ---      & $0.912$ \\
\end{tabular}
\end{ruledtabular}
\end{table}

\begin{figure}[t]
\centering
\includegraphics[width=0.6\linewidth]{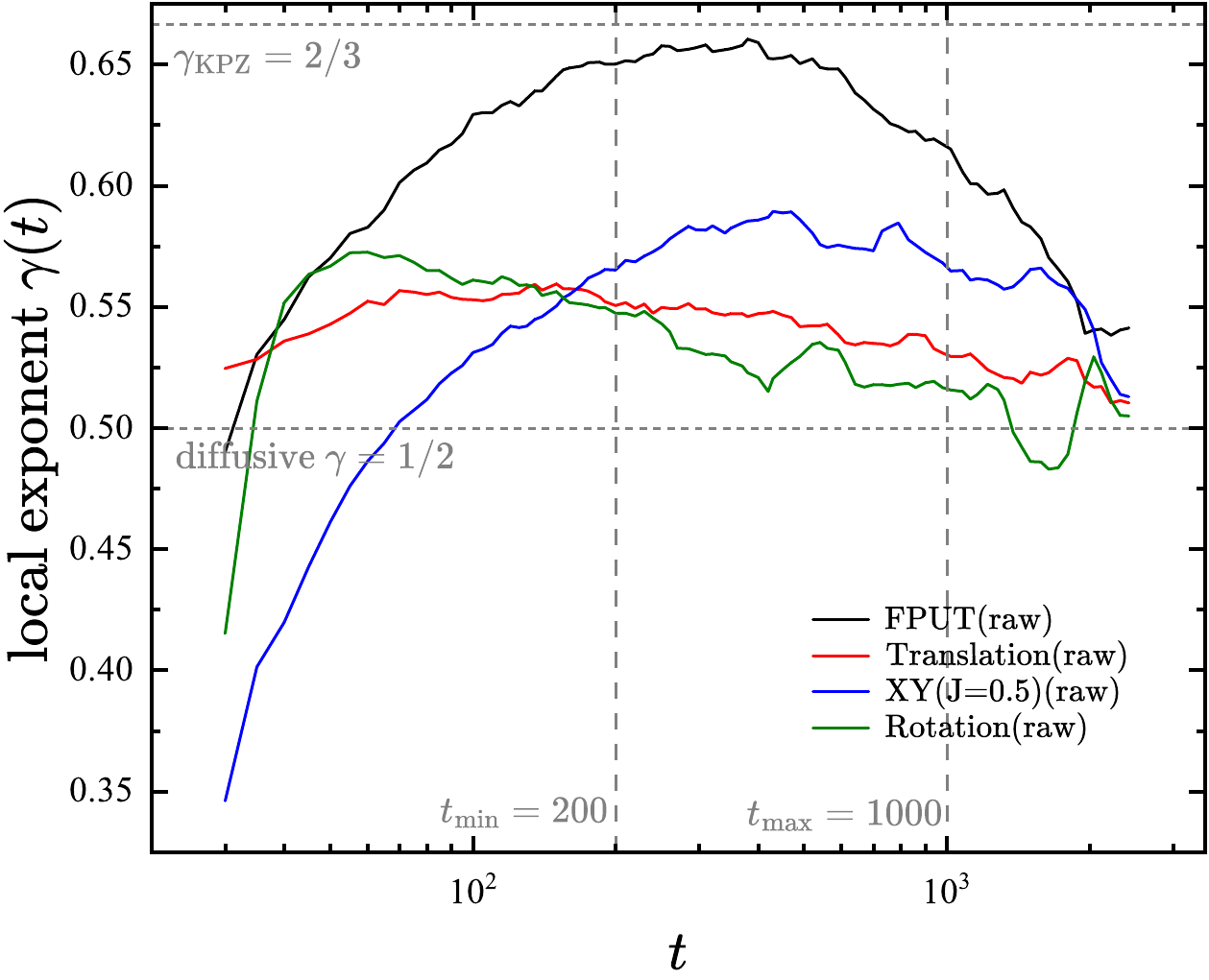}
\caption{\label{sm:fig:S8_gammalocalslope}%
Local exponent $\gamma(t)$ of the peak-height decay at $T=0.5$ ($N=8001$ for FPUT-$\beta$ and CXY, $N=1501$ for pure XY),
shown as the raw centred-difference derivative without smoothing; no exponent quoted in this work is read off this figure.
The four curves correspond to the FPUT momentum channel (black), the CXY-T translational channel (red), the pure XY spin channel (blue), and the CXY-R rotational channel (green). 
Horizontal dashed lines mark the two reference values: $\gamma = 2/3$ (superdiffusive side-peak broadening) and $\gamma = 1/2$ (diffusive broadening, which is the asymptotic sound-mode prediction for an even potential at zero pressure and also the central-peak decay exponent for normal diffusion in the XY model). 
Vertical dashed lines delineate the primary fitting window $t \in [200, 1000]$, which identically matches the reference OLS regression window used in the manuscript and Table~\ref{sm:tab:S8_gamma}. 
The local slopes directly visualize the suppression of the decay exponents under coupling, $\gamma_P^{\text{CXY-T}} < \gamma_P^{\text{FPUT}}$ and $\gamma_S^{\text{CXY-R}} < \gamma_S^{\text{XY}}$, within the reliable timescale before noise dominates at late times.}
\end{figure}

\begin{figure}[t]
\centering
\includegraphics[width=0.91\linewidth]{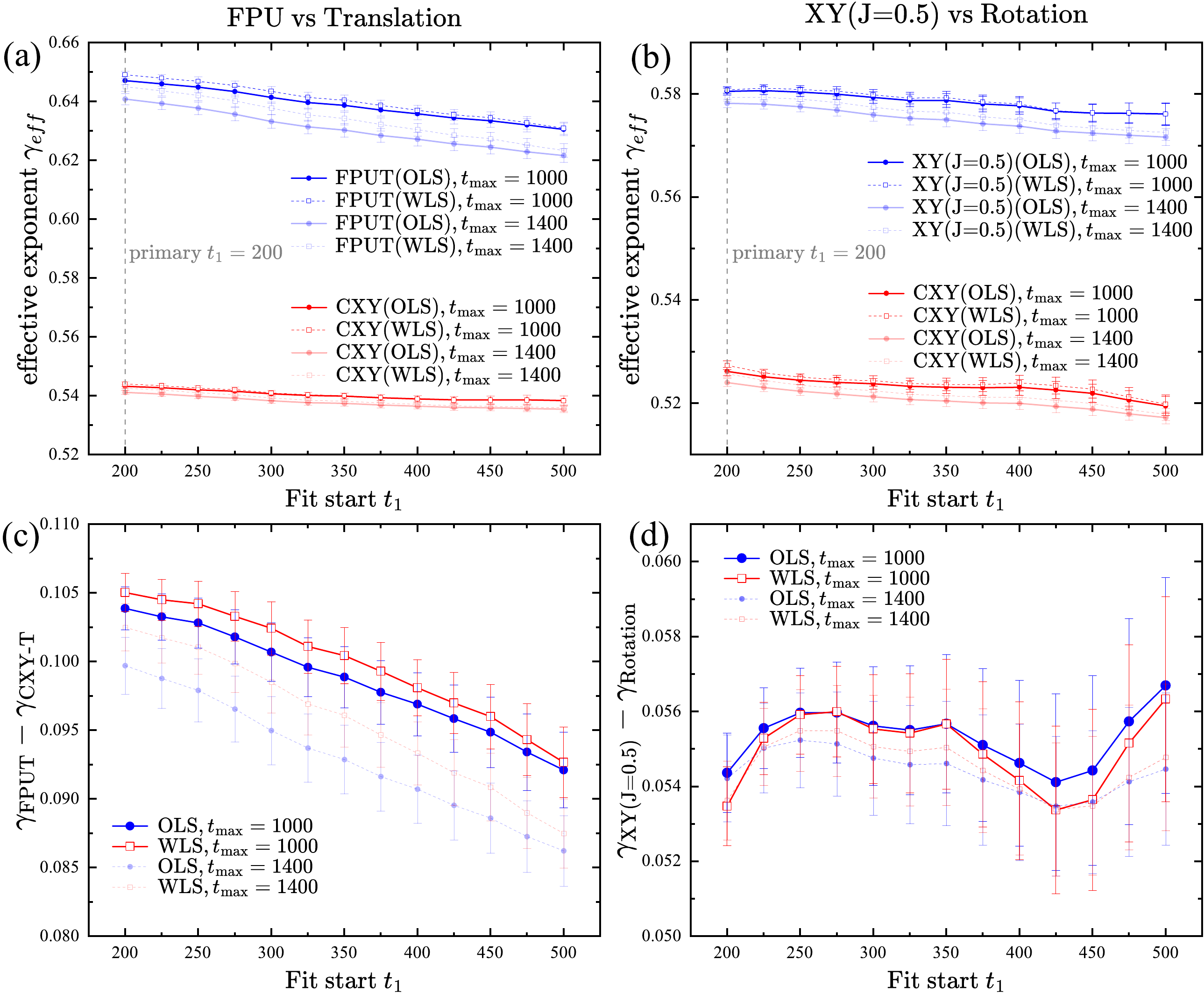}
\caption{\label{sm:fig:S8_gammascan}%
Fit-start sensitivity of the peak-decay exponents at $T=0.5$, $N=8001$ for FPUT-$\beta$ and CXY, $N=1501$ for pure XY,
the high-temperature counterpart of the low-temperature
Figs.~\ref{figS:gamma_fitstart} and~\ref{figS:gamma_gap}. (a)~Effective exponent $\gamma_{\rm eff}(t_1)$ for the translational
momentum channels ($\gamma_P^{\text{FPUT}}$ and $\gamma_P^{\text{CXY-T}}$) and (b)~the rotational
spin channels ($\gamma_S^{\text{XY}}$ and $\gamma_S^{\text{CXY-R}}$) versus the fit-start
time $t_1$. Both panels show results for $t_{\max}=1000, 1400$ using OLS (solid) and WLS
(dashed, weights $\propto\mathrm{SNR}^2$); the exponents drift smoothly and the two
estimators track each other to within the symbol size. (c)~The momentum gap
$\Delta\gamma_P=\gamma_P^{\text{FPUT}}-\gamma_P^{\text{CXY-T}}$ and (d)~the spin gap
$\Delta\gamma_S=\gamma_S^{\text{XY}}-\gamma_S^{\text{CXY-R}}$ versus $t_1$ for
$t_{\max}=1000,1400$ and both estimators (parent minus coupled here, the opposite order to the
low-temperature Fig.~\ref{figS:gamma_gap}): both gaps remain strictly
positive across the entire scan, establishing that the ordering, not merely a single fitted value, is window-independent.}
\end{figure}

\emph{Peak-height decay exponents.}---Table~\ref{sm:tab:S8_gamma}
reports $\gamma_P$ (side peak) and $\gamma_S$ (central peak) for all
four channels across five fitting windows and both estimators. The bold
row is the reference OLS fit over the primary window $t\in[200,1000]$
whose values ($\gamma_P^{\text{FPUT}}=0.6471$,
$\gamma_P^{\text{CXY-T}}=0.5432$, $\gamma_S^{\text{XY}}=0.5805$,
$\gamma_S^{\text{CXY-R}}=0.5262$) are those quoted in the Fig.~6
caption. As for every exponent in this work, the absolute values drift slowly downward with the fitting window, the familiar slow relaxation of one-dimensional anomalous transport, so we rest no claim on any single fitted value. The facts the conclusion rests on are:
(i)~the same-window gaps keep their sign,
$\Delta\gamma_P=\gamma_P^{\text{FPUT}}-\gamma_P^{\text{CXY-T}}>0$ and
$\Delta\gamma_S=\gamma_S^{\text{XY}}-\gamma_S^{\text{CXY-R}}>0$ in all
window--estimator combinations tested (ten per channel), with
reference-window values $\Delta\gamma_P=+0.1039\pm0.0015$ and
$\Delta\gamma_S=+0.0543\pm0.0009$ (OLS), and switching to WLS changes
these by less than $0.001$;
(ii)~in the late window $t\in[1000,2880]$ the coupled rotational channel
has already \emph{reached} the Gaussian endpoint,
$\gamma_S^{\text{CXY-R}}=0.502\pm0.002$, while the pure rotor packet is
still relaxing, $\gamma_S^{\text{XY}}=0.544\pm0.003$, the sharpest single quantitative expression of the coupling-accelerated approach to
Gaussian hydrodynamics. The OLS/WLS agreement to $\lesssim0.001$ in
every row confirms that the reported exponents are not artifacts of the
loss function; the corresponding local-slope diagnostic is
Fig.~\ref{sm:fig:S8_gammalocalslope}, from which no exponent is read off, and the full fit-start
($t_1$) scan is shown in
Fig.~\ref{sm:fig:S8_gammascan}. For the translational channel the FPUT
late windows should be read with the boundary caution above (fronts
collide at $t^{*}\approx3051$; the peak positions themselves remain
inside the box, $1.311\times2880\approx3776<4000$, but conservative
readers may prefer the $[1000,2200]$ row, where
$\Delta\gamma_P=+0.052\pm0.005$ remains positive at $>10\sigma$).

\begin{table*}[t]
\caption{\label{sm:tab:S8_gamma}%
Peak-height decay exponents at $T=0.5$, $N=8001$ for FPUT-$\beta$ and CXY, $N=1501$ for pure XY
($H\sim t^{-\gamma}$, $\log$--$\log$ regression, $95\%$ CIs). WLS
weights $\propto\mathrm{SNR}^2$. The gaps
$\Delta\gamma_P=\gamma_P^{\text{FPUT}}-\gamma_P^{\text{CXY-T}}$ and
$\Delta\gamma_S=\gamma_S^{\text{XY}}-\gamma_S^{\text{CXY-R}}$ are
computed from the unrounded fits, with uncertainties combined in
quadrature; the last digit can therefore differ by one unit from the
difference of the rounded entries. \emph{The bold row is the reference OLS
fit over the primary window and matches the Fig.~6(c,d) caption
number-for-number; all $R^2\ge0.9999$ in the primary window.}}
\begin{ruledtabular}
\begin{tabular}{llcccccc}
Window & Est. & $\gamma_P^{\text{FPUT}}$ & $\gamma_P^{\text{CXY-T}}$ & $\Delta\gamma_P$ & $\gamma_S^{\text{XY}}$ & $\gamma_S^{\text{CXY-R}}$ & $\Delta\gamma_S$ \\
\hline
$[200,800]$   & OLS & $0.6517\pm0.0011$ & $0.5443\pm0.0008$ & $+0.1074\pm0.0013$ & $0.5813\pm0.0008$ & $0.5276\pm0.0010$ & $+0.0536\pm0.0013$ \\
$[200,800]$   & WLS & $0.6530\pm0.0009$ & $0.5451\pm0.0008$ & $+0.1078\pm0.0012$ & $0.5814\pm0.0007$ & $0.5286\pm0.0010$ & $+0.0528\pm0.0013$ \\
$\mathbf{[200,1000]}$ & \textbf{OLS} & $\mathbf{0.6471\pm0.0014}$ & $\mathbf{0.5432\pm0.0006}$ & $\mathbf{+0.1039\pm0.0015}$ & $\mathbf{0.5805\pm0.0005}$ & $\mathbf{0.5262\pm0.0008}$ & $\mathbf{+0.0543\pm0.0009}$ \\
$[200,1000]$  & WLS & $0.6490\pm0.0012$ & $0.5440\pm0.0007$ & $+0.1050\pm0.0014$ & $0.5808\pm0.0006$ & $0.5273\pm0.0008$ & $+0.0535\pm0.0010$ \\
$[200,1400]$  & OLS & $0.6408\pm0.0019$ & $0.5411\pm0.0007$ & $+0.0997\pm0.0021$ & $0.5782\pm0.0008$ & $0.5240\pm0.0008$ & $+0.0542\pm0.0012$ \\
$[200,1400]$  & WLS & $0.6450\pm0.0016$ & $0.5425\pm0.0007$ & $+0.1025\pm0.0017$ & $0.5793\pm0.0007$ & $0.5257\pm0.0008$ & $+0.0536\pm0.0010$ \\
$[1000,2200]$ & OLS & $0.5748\pm0.0042$ & $0.5233\pm0.0016$ & $+0.0515\pm0.0045$ & $0.5602\pm0.0026$ & $0.5009\pm0.0029$ & $+0.0593\pm0.0039$ \\
$[1000,2200]$ & WLS & $0.5779\pm0.0040$ & $0.5241\pm0.0016$ & $+0.0538\pm0.0043$ & $0.5605\pm0.0025$ & $0.5010\pm0.0028$ & $+0.0595\pm0.0037$ \\
$[1000,2880]$ & OLS & $0.5607\pm0.0032$ & $0.5183\pm0.0013$ & $+0.0424\pm0.0034$ & $0.5443\pm0.0033$ & $0.5021\pm0.0021$ & $+0.0423\pm0.0039$ \\
$[1000,2880]$ & WLS & $0.5657\pm0.0033$ & $0.5199\pm0.0012$ & $+0.0458\pm0.0035$ & $0.5465\pm0.0030$ & $0.5021\pm0.0019$ & $+0.0445\pm0.0036$ \\
\end{tabular}
\end{ruledtabular}
\end{table*}

% ---------------------------------------------------------------------
\subsection{Kinematic pinning of the momentum and spin MSD exponents}
\label{sm:sec:S8C}

The main text states that the momentum and spin MSD exponents are
kinematically pinned and therefore carry no coupling information; this
subsection supplies the quantitative backing for that statement.

\emph{The structural argument.}---In the hydrodynamic picture the
momentum correlator is carried by the two ballistic sound peaks at
$\pm v_s t$, so the $i^2$-weighted second moment is dominated by the
peak \emph{positions}: $\langle\Delta x^2(t)\rangle_P \simeq (v_s t)^2$
to leading order, with the peak broadening ($\propto t^{2/3}$ in the superdiffusive
regime) entering only as a subleading correction. Hence $\beta_P\to2$ is
a kinematic identity for any chain with a propagating sound front, coupled or decoupled, and $\beta_P$ is structurally blind to
the coupling; the dynamical information resides in the peak shape and
height ($\gamma_P$), not in the peak position. This is not an
assumption: the measured ratio $\langle\Delta x^2(t)\rangle_P/(v_s t)^2$
equals $1.000$ (FPUT) and $0.995$ (CXY-T) on average over
$t\in[200,2600]$, with total variations of $7.7\%$ and $3.1\%$ respectively; the second moment is exhausted by the ballistic fronts
across more than a decade in time. For the spin field the packet is a
diffusive envelope and $\beta_S\to1$ holds for both models (verified
below). The energy channel discriminates precisely because $\beta_E$
lies strictly \emph{between} the two endpoints ($1<\beta_E<2$) and
therefore has dynamic range; the momentum and spin exponents sit
\emph{at} the endpoints and do not.

\emph{Momentum channel: the raw/normalized sign flip.}---%
Table~\ref{sm:tab:S8_betaP} gives $\beta_P$ over the primary window for
both normalization conventions ($\mathrm{MSD_{raw}}=\sum_i i^2(V_i-b)$
and $\mathrm{MSD_{norm}}=\mathrm{MSD_{raw}}/\mathrm{Area}$) and both
estimators. The decisive feature is that the sign of
$\Delta\beta_P=\beta_P^{\text{FPUT}}-\beta_P^{\text{CXY-T}}$
\emph{flips with the normalization convention}
($+0.012\ldots+0.014$ raw vs $-0.019\ldots-0.021$ normalized): the
raw/normalized split of $\approx0.04$ in $\beta_P^{\text{FPUT}}$,
traceable to the drift of the in-window area of the FPUT profile
($\mathrm{Area}$: $1.004\to1.067$ across $t\in[200,1000]$, versus
$0.989\to0.987$ for CXY-T), is the dominant systematic and exceeds any
FPUT--CXY difference. A quantity whose model contrast changes sign with
a bookkeeping convention carries no defensible signal. Late windows only
sharpen the verdict: there the FPUT value swings between $1.90$ and
$2.25$ depending on window, convention, and estimator (e.g.,
$[1000,2200]$: $1.899\pm0.008$ raw vs $2.245\pm0.022$ normalized;
$[1000,2880]$: $2.001\pm0.018$ raw vs $2.180\pm0.022$ normalized), the
$i^2$-amplified noise-tail artifact of the same family as the late-time
CXY upturn documented for the energy channel
(Figs.~\ref{figS:highT_localslope} and~\ref{figS:highT_W}), while CXY-T stays within $1.97$--$2.04$ throughout. The
honest quotation is therefore $\beta_P=2.00\pm0.02\,(\text{syst})$ for
coupled and decoupled chains alike, with
$|\Delta\beta_P|\lesssim0.02$ of convention-dependent sign, i.e.\ non-discriminating.

\begin{table}[t]
\caption{\label{sm:tab:S8_betaP}%
Momentum MSD exponent $\beta_P$ at $T=0.5$, $N=8001$, primary window
$t\in[200,1000]$ ($95\%$ CIs). The sign of $\Delta\beta_P$ flips between
the raw and area-normalized conventions; the raw/normalized split
($\approx0.04$ for FPUT) is driven by the in-window area drift (FPUT:
$1.004\to1.067$; CXY-T: $0.989\to0.987$).}
\begin{ruledtabular}
\begin{tabular}{llccc}
Convention & Est. & $\beta_P^{\text{FPUT}}$ & $\beta_P^{\text{CXY-T}}$ & $\Delta\beta_P$ \\
\hline
raw  & OLS & $2.0108\pm0.0006$ & $1.9973\pm0.0014$ & $+0.0135\pm0.0015$ \\
raw  & WLS & $2.0104\pm0.0006$ & $1.9989\pm0.0013$ & $+0.0115\pm0.0014$ \\
norm & OLS & $1.9702\pm0.0017$ & $1.9911\pm0.0010$ & $-0.0208\pm0.0020$ \\
norm & WLS & $1.9746\pm0.0017$ & $1.9934\pm0.0011$ & $-0.0189\pm0.0020$ \\
\end{tabular}
\end{ruledtabular}
\end{table}

\begin{figure}[htbp!]
\centering
\includegraphics[width=0.91\linewidth]{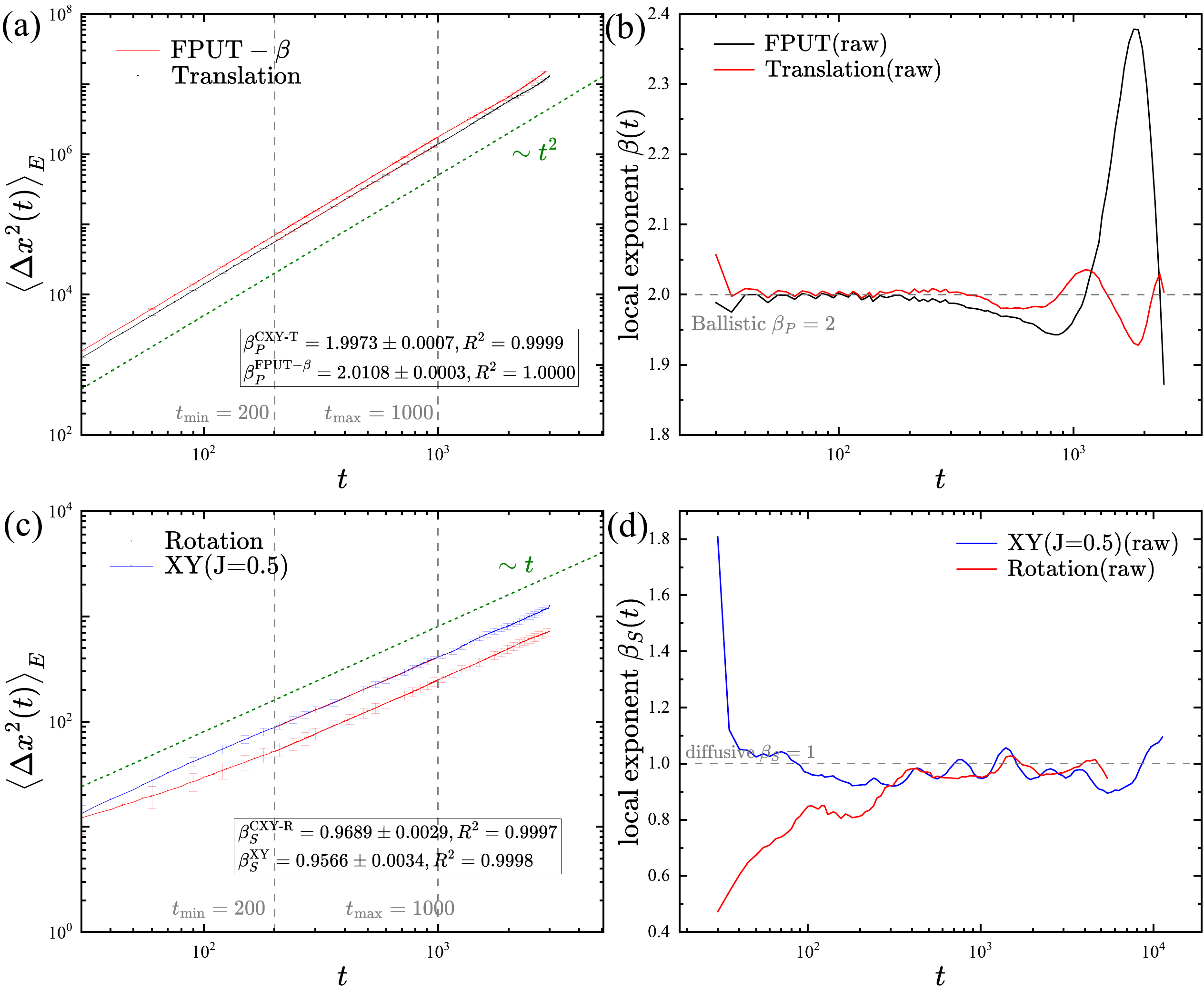}
  \caption{\label{sm:fig:S8_msd}%
  Kinematic pinning of the momentum and spin MSD exponents at $T=0.5$, $N=8001$ for FPUT-$\beta$ and CXY, $N=1501$ for pure XY. 
  (a)~Momentum MSD for FPUT and CXY-T on $\log$--$\log$ axes. The green dashed line indicates the ballistic scaling $\sim t^2$. OLS regression over the primary window $t \in [200, 1000]$ yields $\beta_P^{\text{FPUT}} = 2.0108 \pm 0.0006$ ($R^2 = 1.0000$) and $\beta_P^{\text{CXY-T}} = 1.9973 \pm 0.0014$ ($R^2 = 0.9999$; $95\%$ CIs, cf.\ Table~\ref{sm:tab:S8_betaP}). 
  (b)~Local exponent $\beta_P(t)=\mathrm{d}\ln\mathrm{MSD}/\mathrm{d}\ln t$, from a centred difference over a logarithmic window $W=11$ and shown without further smoothing. The values fluctuate closely around the ballistic kinematic limit $\beta_P=2$. 
  (c)~Spin MSD for pure XY and CXY-R with a normal diffusion guide $\sim t$. OLS regression over $t \in [200, 1000]$ yields $\beta_S^{\text{XY}} = 0.9566 \pm 0.0034$ ($R^2 = 0.9998$) and $\beta_S^{\text{CXY-R}} = 0.9689 \pm 0.0029$ ($R^2 = 0.9997$; $95\%$ CIs, cf.\ Table~\ref{sm:tab:S8_betaS}). 
  (d)~Local exponent $\beta_S(t)$, obtained in the same way; both channels asymptotically approach the normal diffusion limit $\beta_S=1$.}
\end{figure}

\emph{Spin channel: joint convergence to normal diffusion.}---%
Table~\ref{sm:tab:S8_betaS} shows that the pure XY and coupled CXY-R spin
exponents are indistinguishable in the primary window
($\Delta\beta_S=-0.0005\pm0.0043$ in the normalized convention) and that
the small residual differences again flip sign across conventions and
windows ($|\Delta\beta_S|\le0.013$). Both channels climb monotonically
toward $\beta_S=1$: by $t\in[500,3000]$ they reach $0.987/0.980$, and
the pure XY chain ($N=1501$), followed to $t=14900$, attains
$\beta_S^{\text{XY}}=1.009\pm0.013$ over $t\in[5000,14900]$ (the CXY runs end at
$t=3000$, a limit set by the translational front, not by the spin
dynamics). This exponent should not be conflated with the energy-channel value
$\beta_E^{\text{XY}}=1.044\pm0.004$ quoted in Sec.~IV\,A of the main text: the two are
different observables of the same chain, the MSD of the spin correlation $C_S$ and that of the
energy correlation $C_E$, measured over different windows, and both are finite-time effective
values drifting toward the diffusive limit $1$. At $N=1501$ and over the correspondingly shorter window the two chains
give $\beta_S\approx0.92$ and $0.98$; that contrast is thereby identified as a
finite-size/finite-time transient and is superseded: coupling does not
change the spin universality class, since both channels are asymptotically normal; it accelerates the decay of the pure rotor chain's anomalous
transient, in one-to-one correspondence with the energy-channel
transient of the pure XY model established for the energy channel
[Fig.~4 inset of the main text]. Figure~\ref{sm:fig:S8_msd} displays the
MSD curves and their local slopes for both channels.

\begin{table}[t]
\caption{\label{sm:tab:S8_betaS}%
Spin MSD exponent $\beta_S$ at $T=0.5$ ($N=1501$ for pure XY, $N=8001$ for CXY-R; $95\%$ CIs);
$\Delta\beta_S=\beta_S^{\text{XY}}-\beta_S^{\text{CXY-R}}$. The CXY runs
end at $t=3000$ (translational-front limit), the pure XY runs at
$t=14900$.}
\begin{ruledtabular}
\begin{tabular}{llccc}
Window & Conv./Est. & $\beta_S^{\text{XY}}$ & $\beta_S^{\text{CXY-R}}$ & $\Delta\beta_S$ \\
\hline
$[200,1000]$   & raw, OLS  & $0.9566\pm0.0034$ & $0.9689\pm0.0029$ & $-0.0123\pm0.0045$ \\
$[200,1000]$   & norm, OLS & $0.9630\pm0.0034$ & $0.9634\pm0.0027$ & $-0.0005\pm0.0043$ \\
$[200,1000]$   & norm, WLS & $0.9646\pm0.0035$ & $0.9654\pm0.0032$ & $-0.0008\pm0.0047$ \\
$[500,3000]$   & norm, OLS & $0.9870\pm0.0021$ & $0.9799\pm0.0021$ & $+0.0071\pm0.0030$ \\
$[1000,2880]$  & norm, OLS & $0.9874\pm0.0053$ & $0.9770\pm0.0042$ & $+0.0104\pm0.0068$ \\
$[5000,14900]$ & norm, WLS & $1.0089\pm0.0134$ & ---\footnotemark[1]  & --- \\
\end{tabular}
\end{ruledtabular}
\footnotetext[1]{Not available: the coupled runs terminate at $t=3000$,
the boundary-safety limit imposed by the coexisting ballistic
translational front ($t^{*}\approx3051$).}
\end{table}

% ---------------------------------------------------------------------
\subsection{Gaussian self-similarity of the spin packet}
\label{sm:sec:S8D}

The Fig.~6(b) insets display the $t=2600$ Gaussian rescaling of the
coupled and pure XY spin packets; this subsection provides the
time-resolved version of that comparison: the continuous approach to self-similarity, the diffusion constant by two independent estimators,
and the direction of its change under coupling.

\emph{Definitions.}---For each snapshot we form the rescaled profile
$\hat{Y}_t(X)=\sqrt{t}\,C_S(i,t)$ with $X=i/\sqrt{t}$ and compare it with
the latest-time master curve ($t=2600$). Two metrics are reported: the
\emph{peak drift}, the relative deviation of the rescaled peak height
from the master's, and the \emph{point-wise deviation},
$\max_X|\hat{Y}_t-\hat{Y}_{2600}|$ in units of the master peak. Because
$\sqrt{t}\,H^S_{\text{center}}\propto t^{1/2-\gamma_S}$, the peak drift
and the over-decay of $\gamma_S$ above $1/2$ are two readouts of the
same residual scaling; we therefore present the collapse analysis as a
corroboration of the $\gamma_S$ measurement, not as an independent line
of evidence.

\begin{table}[t]
\caption{\label{sm:tab:S8_collapse}%
Convergence of the rescaled spin profiles onto the $t=2600$ master curve
(percentages of the master peak height); pure XY at $N=1501$, coupled CXY-R at $N=8001$.}
\begin{ruledtabular}
\begin{tabular}{lcccc}
 & \multicolumn{2}{c}{pure XY} & \multicolumn{2}{c}{coupled CXY-R} \\
$t$ & peak drift & point-wise & peak drift & point-wise \\
\hline
$500$  & $+9.8\%$ & $9.0\%$ & $+1.2\%$ & $2.0\%$ \\
$1200$ & $+3.2\%$ & $3.0\%$ & $-0.6\%$ & $1.2\%$ \\
$1900$ & $+0.2\%$ & $0.6\%$ & $-0.4\%$ & $0.8\%$ \\
\end{tabular}
\end{ruledtabular}
\end{table}

\begin{figure}[t]
\centering
\includegraphics[width=0.6\linewidth]{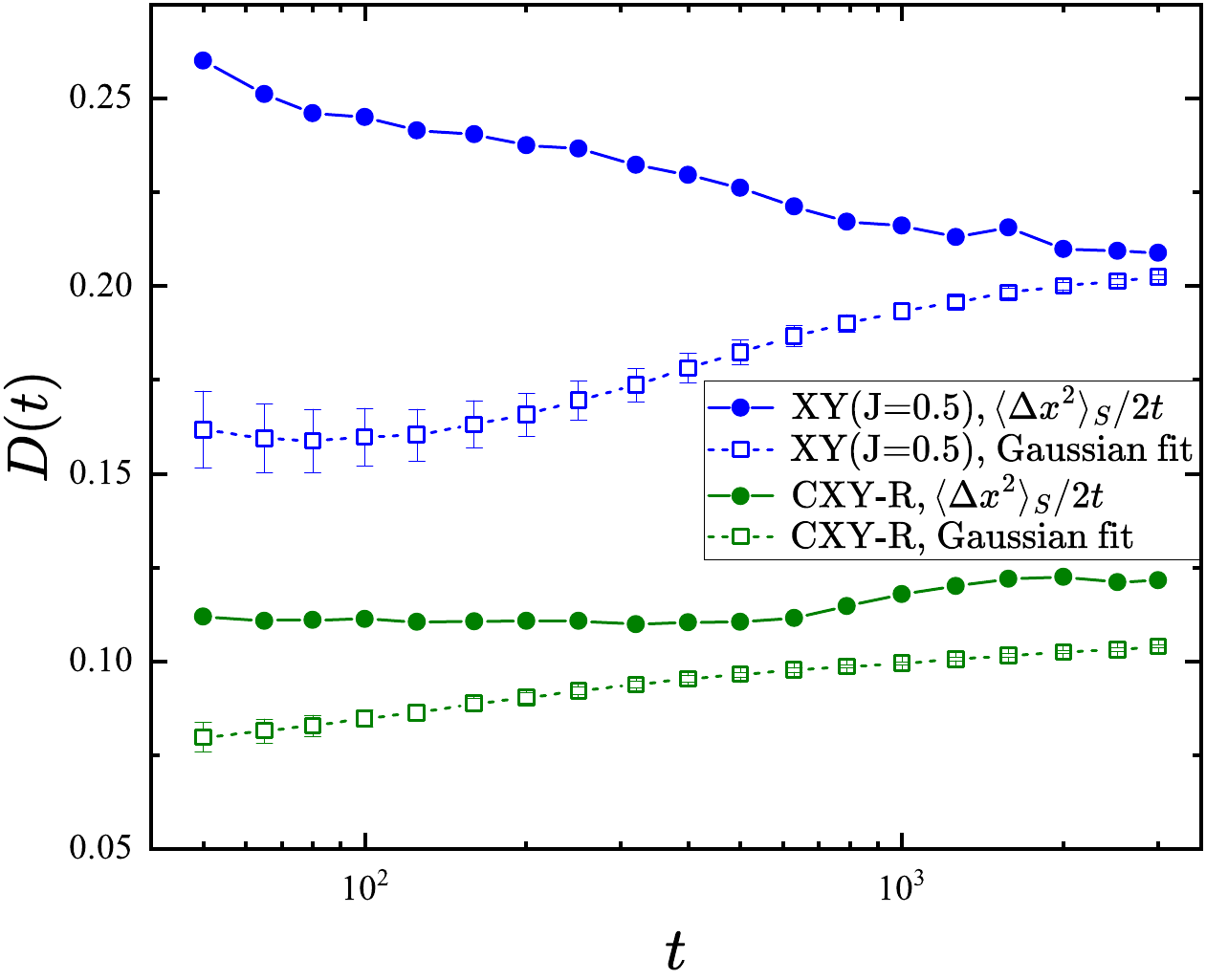}
\caption{\label{sm:fig:S8_collapse}
Effective spin-diffusion constant $D(t)=\langle\Delta x^2(t)\rangle_S/(2t)$
at $T=0.5$ for the pure XY ($N=1501$, blue) and coupled CXY-R ($N=8001$, green)
spin packets, resolved over $t\in[50,3000]$. Open symbols (solid lines):
the second-moment estimator, evaluated within $|i|\le4.5\,\sigma(t)$ to
suppress the $i^2$-amplified finite-sampling tail noise; filled symbols
(dashed lines): the per-snapshot Gaussian shape fit $D=\sigma^2/(2t)$.
Coupling roughly halves the spin-diffusion constant (from $0.20$ to $0.10$ for the shape fit and from $0.21$ to $0.12$ for the second moment) while accelerating the approach to
self-similarity: the shape-fit $D$ climbs toward its asymptote as the
packet Gaussianizes, and for pure XY the moment relaxes onto it from above
as the residual non-Gaussian tails decay, the fingerprint of noise-induced homogenization rather than barrier-activated
(mobility-raising) escape. The $t=2600$ Gaussian rescaling of both packets
is shown in the Fig.~6(b) insets of the main text.}
\end{figure}

\emph{Results.}---Table~\ref{sm:tab:S8_collapse} quantifies the rescaled-profile
collapse and Fig.~\ref{sm:fig:S8_collapse} the resulting time-resolved
diffusion-constant drift. The coupled packet
is self-similar from the earliest snapshot: its rescaled peak is
stationary to $\le1.2\%$ across $t=500$--$2600$, and a single
two-parameter Gaussian $A\exp[-X^2/(4D)]$ fitted jointly to all four
rescaled profiles yields $D=0.1012\pm0.0002$ with $R^2=0.994$; the
per-snapshot shape fits drift only from $0.097$ ($t=500$) to $0.103$
($t=2600$). The pure XY packet \emph{collapses only slowly}: its
rescaled peak lies $+9.8\%$ above the master at $t=500$ and decays
through $+3.2\%$ ($t=1200$) to $+0.2\%$ ($t=1900$); a Gaussian fitted
jointly to the three late profiles gives $D=0.199\pm0.001$ ($R^2=0.999$),
with the per-snapshot shape-$D$ climbing from $0.182$ ($t=500$) to
$0.201$ ($t=2600$). The measured drifts respect the fixed-exponent
estimate $(t_2/t_1)^{\gamma_S-1/2}-1$ evaluated with the primary-window
exponents ($+14\%$ for XY, $+4\%$ for CXY-R), which acts as an upper
bound since $\gamma_S$ itself relaxes downward within the window. The second-moment estimator $D(t)=\langle\Delta x^2(t)\rangle_S/(2t)$, evaluated within
$|i|\le4.5\,\sigma(t)$ so that the $i^2$-weighted sum is not overrun by
the finite-sampling tail noise (an unrestricted sum over the full cell
is dominated by that noise), corroborates this picture: for pure XY the
moment exceeds the shape value and relaxes onto it from above as the
residual non-Gaussian tails decay ($0.226\to0.209$ vs the shape climb
$0.182\to0.202$ over $t=500$--$3000$), while for coupled CXY-R the
moment ($\approx0.11$--$0.12$) sits only marginally above the shape
value (which climbs from $0.097$ to $0.104$), a separation at the level of the tail noise,
so that within resolution the coupled packet carries no non-Gaussian
excess and is Gaussian from the earliest snapshot.

\emph{A note on the $R^2$ of the two inset fits.}---In Fig.~6(b) the
coupled fit reports a lower $R^2$ ($0.9928$) than the pure XY fit
($0.9989$), which might be read as the coupled collapse being of poorer
quality. The opposite is true: the coupled packet is taller and sharper
(fitted amplitude $A\approx0.897$ vs $A\approx0.607$ for pure XY), so
under whole-profile weighting (the full periodic cell of each run) its near-peak residuals are
larger in absolute terms and depress $R^2$. Restricting both fits to the
common Gaussian core $|X|\le3$ removes this artifact and both return
$R^2=0.999$ (coupled $0.9992$, XY $0.9992$). The coupled collapse is, if
anything, the cleaner one, as the stationarity of its rescaled peak
($\le1.2\%$) already shows.

\emph{Physical reading.}---Two facts fix the mechanism. First, the
\emph{direction} of the change in $D$: coupling reduces the spin diffusion constant by roughly a factor of two (from $0.20$ to $0.10$ for the shape fit and from $0.21$ to $0.12$ for the second moment) while simultaneously accelerating the
Gaussianization. A barrier-activated escape would do the opposite, since enhanced escape over rotor barriers raises the mobility and hence $D$, so the data select noise-induced homogenization: the
frequent, weak parametric scattering supplied by the translational
strain field replaces the trap-and-free-flight motion of the pure rotor
chain, cutting the long correlated excursions that both inflate $D$ and
distort the packet shape. Second, the asymptotics: both channels are
normally diffusive ($\beta_S\to1$, Table~\ref{sm:tab:S8_betaS};
$\gamma_S\to1/2$, Table~\ref{sm:tab:S8_gamma}; Gaussian collapse,
Table~\ref{sm:tab:S8_collapse}), in parallel with the energy channel of
the pure XY chain [Fig.~4 inset of the main text,
$D_E=0.4353\pm0.0007$]. The coupling therefore leaves the diffusive
universality class of the rotors untouched and acts only on the
transient, shortening the anomalous finite-time regime of the pure XY chain, the channel-resolved counterpart of the finite-time framing
adopted throughout this work.

